%% file: main.tex
\documentclass[11pt,a4paper]{article}
\usepackage[a4paper,margin=20mm]{geometry}
\usepackage[T1]{fontenc}
\usepackage[utf8]{inputenc}
\usepackage{newtxtext,newtxmath}
\usepackage{graphicx}
\usepackage{booktabs}
\usepackage{array}
\usepackage{xcolor}
\usepackage[super,sort&compress,comma]{natbib}
\usepackage{lineno}
\usepackage[labelfont=bf,labelsep=space,font=small,justification=justified,singlelinecheck=false]{caption}
\usepackage[colorlinks=true,linkcolor=black,citecolor=black,urlcolor=blue]{hyperref}
\usepackage{xurl}
\usepackage{pdfpages}
\newcommand{\meVA}{meV\,\AA$^{-1}$}

\usepackage{needspace}
\newcommand{\sect}[1]{\par\needspace{3\baselineskip}\medskip\noindent\textbf{#1}\par\nobreak\smallskip}
\makeatletter
\newcommand{\defval}[2]{\expandafter\def\csname val@#1\endcsname{#2}}
\newcommand{\val}[1]{\ifcsname val@#1\endcsname\csname val@#1\endcsname\else\textbf{\textcolor{red}{??#1}}\fi}
\makeatother
\input{numbers}

\begin{document}

\begin{center}
{\Large\bfseries Machine-learned molecular dynamics on a photonic processor}\\[8pt]
Pascal Friederich$^{1,2,*}$\\[4pt]
{\small $^1$Institute of Nanotechnology, Karlsruhe Institute of Technology, Kaiserstr. 12, 76131 Karlsruhe, Germany.\\
$^2$Institute for Anthropomatics and Robotics, Karlsruhe Institute of Technology, Kaiserstr. 12, 76131 Karlsruhe, Germany.\\
$^*$e-mail: pascal.friederich@kit.edu}
\end{center}

\begin{abstract}
\noindent
Machine-learned interatomic potentials give near-quantum accuracy in molecular dynamics, but every femtosecond time
step requires a full network evaluation, which limits the accessible timescales. Photonic processors promise fast and
energy-efficient matrix products, yet it is unknown whether simulations, in which every output becomes the next input,
tolerate their analog errors, and what speed-up can potentially be expected. Here we run molecular dynamics with neural-network potentials evaluated on one of the
first commercially available photonic processors, for proton transfer in a water cluster, lithium diffusion in a solid
electrolyte and a ring-closing reaction. Networks distilled from foundation models into the operations of the photonic processor
reproduce the structure, dynamics and free energies of the same networks on a CPU, mostly within statistical noise. We show that
the precision of current photonic hardware meets the error tolerance of molecular dynamics, for a global descriptor once
the few products amplified by the chain rule stay on the CPU. The time per call of the photonic processor already meets
the requirement for a speed-up, and we determine the throughput at which future photonic processors that evaluate the
whole network would accelerate atomistic simulations, several-fold for single networks and by more than an order of
magnitude for committees of networks.
\end{abstract}

Molecular dynamics (MD) follows atoms in time steps of about one femtosecond. Machine-learned interatomic potentials
(MLIPs) have made such simulations nearly as accurate as the electronic-structure methods they are trained on, at a
fraction of the
cost\cite{behler2007,bartok2010,smith2017ani,chmiela2017,schutt2018,zhang2018deepmd,batzner2022,batatia2022mace,unke2021,friederich2021}. Thus, they have extended simulations of processes such as photoisomerization to nanoseconds\cite{li2021photodynamics}.
Foundation models trained on large quantum-chemical data sets now cover much of the periodic
table\cite{chen2022m3gnet,batatia2023foundation,levine2025omol,kaplan2025matpes}. Each time step, however, still requires
a full network evaluation, and on one current graphics processor an MLIP advances a system of about 1200 atoms by only
\val{lit.nsday.lo}--\val{lit.nsday.hi}\,ns per day with 1\,fs steps\cite{mliplib2025}. Nucleation, slow ion transport,
rare reactions and conformational changes often need 10--100\,ns or more.

Two complementary routes can close this gap. The first reduces the number of force evaluations per simulated time.
Multiple time stepping\cite{tuckerman1992} and hydrogen mass repartitioning\cite{feenstra1999} lengthen the time step
of classical MD, and learned models predict the state after strides far longer than a conventional time
step\cite{klein2023timewarp,bigi2025flashmd}. FlashMD, for example, predicts positions and momenta over strides one to
two orders of magnitude longer\cite{bigi2025flashmd}. The second route makes each evaluation cheaper on specialized
hardware. Special-purpose machines\cite{shaw2008anton,ohmura2014,shaw2021anton3} and graphics
processors\cite{stone2007,anderson2008,friedrichs2009} accelerated MD with classical force fields, and optimized and
compiled implementations on graphics processors and supercomputers now do the same for
MLIPs\cite{jia2020,musaelian2023,kozinsky2023,pelaez2024}.

Photonic processors compute matrix products with light and promise high throughput at low energy per
operation\cite{shen2017,feldmann2021,xu2021,wetzstein2020,shastri2021,mcmahon2023}. Photonic and optoelectronic systems
have run image classification\cite{lin2018,ashtiani2022,chen2023accel,xu2024taichi}, spiking neural
networks\cite{feldmann2019}, in situ training\cite{pai2023}, language models\cite{ahmed2025} and Ising
problems\cite{mcmahon2016,inagaki2016,hua2025}, and the first photonic processors are commercially
available\cite{qant2024}. Their calculations are analog: each product carries an error of the order of one
per cent, partly repeatable and partly random. In the benchmarks so far, each input passes through the network once,
so errors do not accumulate. However, MD simulations are different: MD runs in a closed loop in which the forces from one evaluation move the atoms
that form the input of the next, over $10^5$ to $10^9$ steps. Random force errors heat the system, and systematic errors
can bias the sampled ensemble or make the forces non-conservative. Photonic chips have predicted static molecular
properties\cite{zhang2023}, non-von Neumann and wafer-scale digital processors have run MD with learned and classical
potentials\cite{mo2022,santos2024cerebras}, and MD with noisy forces from stochastic electronic-structure
methods is well understood\cite{krajewski2006,attaccalite2008}. To our knowledge, however, no MD simulation has been driven by a
neural network evaluated on photonic or any other analog hardware. It is therefore open whether MD tolerates the error of
such hardware, which potentials suit it, and what the hardware must deliver to make simulations faster.

Here we answer these questions on one of the first commercially available, programmable photonic processors (Q.ANT
Native Processing Unit with one active multiply channel). For three systems that stress different aspects
of MD, we distilled foundation-model teachers into hardware-native student potentials, i.e. cosine-activated feed-forward neural networks built from the
two operations the photonic processor offers: matrix products and a periodic nonlinearity. With all matrix products of the
network on the photonic processor, MD reproduced the structure, dynamics and free energies of the same
student on a CPU, mostly within statistical noise, in runs of up to 8 hours and $\val{runs.steps.max}\times10^4$ steps.

\section*{Results}

\begin{figure}[p]
\centering
\includegraphics[width=\textwidth]{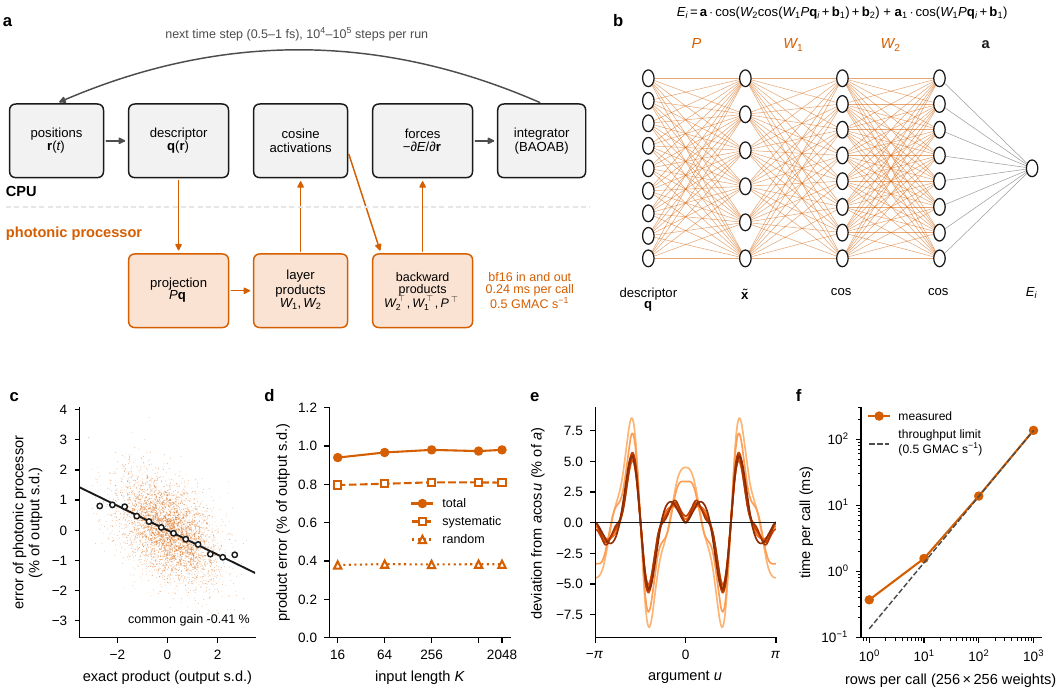}
\caption{\textbf{Machine-learned MD with the matrix products on a photonic processor.}
\textbf{a}, One MD step with full matrix offload: operations on the CPU (grey) and on the photonic processor (orange).
\textbf{b}, The two-layer cosine network (student) with its energy expression. Orange connections mark the matrix
products computed by the photonic processor.
\textbf{c}, Error of one matrix product of the photonic processor (mean of \val{hw.repeats} repeated calls) against the exact
product, $K=N=256$, \val{hw.inputs} random inputs, both in units of the standard deviation (s.d.) of the exact output.
Open circles, mean error in bins of 0.5\,s.d. of the exact product. Line, slope of the fitted common gain~$g$.
\textbf{d}, Error of one product against the input length $K$ ($N=256$): total (filled circles), systematic part without
the common gain (open squares) and random part (open triangles), in per cent of the output s.d. The common gain of
\textbf{c} makes up the rest of the total.
\textbf{e}, Deviation of the periodic nonlinearity from $a\cos u$ in \val{hw.fig1e.states} calibration states recorded
over \val{hw.drift.min}\,min (odd-harmonic fits, one line per state).
\textbf{f}, Time per call against the number of input rows for a $256\times256$ weight matrix resident on the photonic processor
(circles). Dashed line, throughput limit of $\val{hw.R}\times10^9$\,MAC\,s$^{-1}$.}
\label{fig:concept}
\end{figure}

\sect{Hardware-native potentials for a photonic processor}
The photonic processor multiplies an input matrix of bfloat16 numbers by a weight matrix stored on it and returns the
product in bfloat16 (Fig.~\ref{fig:concept}a). A second operation applies a periodic nonlinearity
elementwise. We characterized errors in both operations with random inputs. The error of one matrix product was about \val{hw.err.tot}\,\% of
the spread of the output, independent of the input length from \val{hw.K.lo} to \val{hw.K.hi}
(Fig.~\ref{fig:concept}c,d). It consisted of a common gain, a systematic part and a random part. The common gain
scaled all outputs of a product by the same factor $1+g$, with $g=\val{hw.gain}$\,\% (Fig.~\ref{fig:concept}c). The
systematic part (\val{hw.err.sys.ng}\,\% after removing the gain) was repeatable but dependent on the input in a
nonlinear way, and the random part was \val{hw.err.rnd}\,\%. Measured repeatedly during the
MD runs, the gain lay between
\val{runs.gain.hi} and \val{runs.gain.lo}\,\%. The error behaved like low-precision floating point: it scaled with the
norms of each input vector and each weight row, with no absolute noise floor (Supplementary Note~1). The periodic
nonlinearity is not designed as an exact cosine. It deviated from a cosine by odd harmonics of a few per cent, a
constant shape that could be included in the training of a network, but its shape changed at every automatic
recalibration of the photonic processor (Fig.~\ref{fig:concept}e). A call with few inputs took
\val{hw.call.lo}--\val{hw.call.hi}\,ms, and the throughput for large products was
$\val{hw.R}\times10^9$ multiply--accumulate operations (MAC) per second, each a multiplication and an addition
(Fig.~\ref{fig:concept}f). The photonic processor used a power of
\val{hw.P.lo}--\val{hw.P.hi}\,W almost independent of load.

The operations outlined above define which potentials can run on the photonic processor. We used cosine networks in which a fixed linear
projection maps a per-atom descriptor to the network input, and one or two layers of matrix products followed by cosine activation functions
give the atomic or molecular energy (Fig.~\ref{fig:concept}b). Such networks are random-feature models with trained
weights\cite{rahimi2007} and map directly onto the matrix product and the periodic nonlinearity. Forces require the
transposed products in reverse order. We compared two offload schemes (Table~\ref{tab:terms}). In network-only offload,
the photonic processor computes the weight products of the network. In full matrix offload, it also computes the descriptor
projection and its transpose, so every dense product runs on the photonic processor, while the descriptor, the cosines, a
short-range repulsion and the integrator stay on the CPU. The projection keeps the leading principal components of the descriptor
without rescaling them, which matters for full matrix offload: a whitened projection, which rescales all components to
unit variance, stretches directions of small variance and raised the force error added by the photonic processor
\val{st.whiten.ratio}-fold (Supplementary Note~2). Full matrix offload is the scheme that would profit most
from faster hardware, and we used it for all MD reported below unless stated otherwise. The CPU reference is the same
student evaluated in exact arithmetic.

We computed the cosines on the CPU, although the students were built for the periodic nonlinearity of the photonic
processor. Its constant deviation from a cosine could be learned, but its shape changes at every recalibration
(Fig.~\ref{fig:concept}e). For the two-layer cluster student, it raised the added force error from
\val{st.pc2L.cpu}\,\meVA\ with CPU cosines to \val{st.pc2L.B}\,\meVA, mostly systematic, and to
\val{st.pc2L.B6}\,\meVA\ when six phase-shifted copies were combined so that the harmonics cancel. An 8-hour MD run with the
averaged photonic nonlinearity stayed within the statistics of the CPU reference, but its \val{pcmd.2L.ps}\,ps allow only a
weak test (Supplementary Note~5). Each photonic nonlinearity needs a call of its own, and a call that switched the
photonic processor between products and the nonlinearity took \val{hw.switch.lo}--\val{hw.switch.hi}\,ms
(Supplementary Note~1). A cluster step with the averaged photonic nonlinearity therefore took \val{pcmd.2L.s}\,s
(\val{pcmd.2L.calls} calls) instead of \val{runs.cl.ms}\,s (\val{runs.cl.calls} calls), whereas the entire step of this student takes \val{cost.Tcpu.cl}\,ms on one CPU core. The cosine architecture therefore keeps the option to compute the nonlinearity on the
photonic processor once its shape is stable, and all results below use cosines computed on the CPU.

\begin{table}[t]
\caption{\textbf{Names used in this work.} The full list, including all error models, is in Supplementary Table~1.}
\label{tab:terms}
\small
\begin{tabular}{>{\raggedright\arraybackslash}p{0.24\textwidth}>{\raggedright\arraybackslash}p{0.70\textwidth}}
\toprule
Name & Meaning \\
\midrule
teacher & foundation model (fine-tuned for the reaction) that labels the training data \\
student & cosine network distilled from the teacher (descriptor $\rightarrow$ projection $\rightarrow$ one or two cosine layers $\rightarrow$ energy) \\
CPU reference & the same student evaluated in exact arithmetic on a CPU \\
network-only offload & weight products of the network on the photonic processor, and the projection, the cosines and the rest on the CPU \\
full matrix offload & all dense products, including the descriptor projection and its transpose, on the photonic processor \\
gain correction & every product divided by $1+g$, with the common gain $g$ of the photonic processor measured on the weight matrices every 15 minutes during each run \\
short-pair split & the rows and columns of the descriptor projection that belong to atom pairs shorter than 3.0\,\AA\ computed on the CPU \\
photonic nonlinearity & the periodic nonlinearity of the photonic processor as activation function instead of cosines on the CPU (Supplementary Note~5) \\
added force error & root-mean-square difference between the forces on the photonic processor and those of the CPU reference on held-out frames \\
\bottomrule
\end{tabular}
\end{table}

\begin{figure}[p]
\centering
\includegraphics[width=\textwidth]{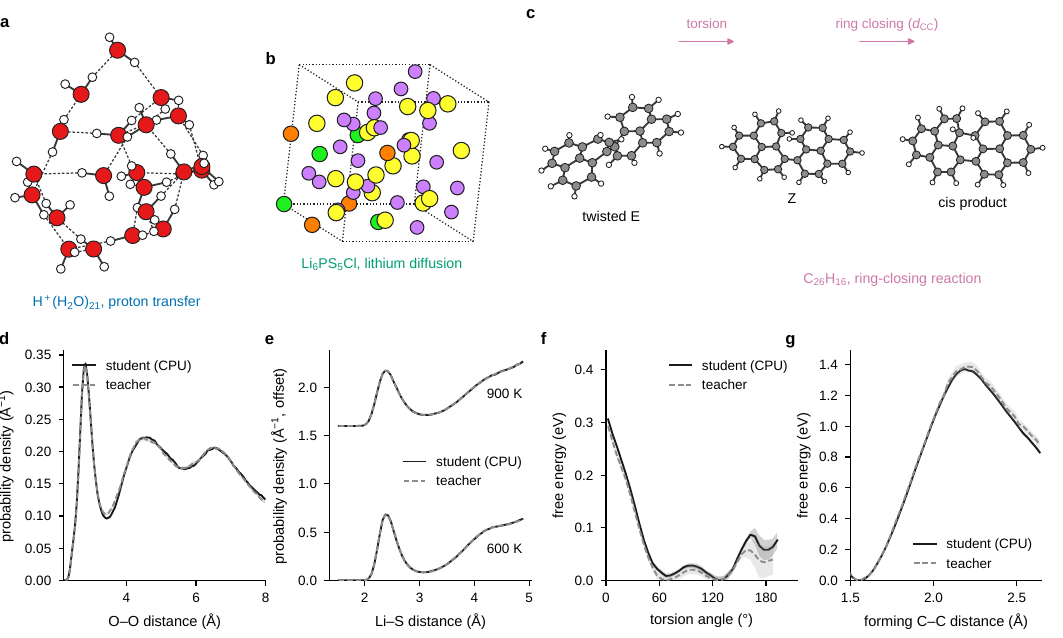}
\caption{\textbf{Test systems and validation of the students against their teachers on the CPU.}
\textbf{a}, Protonated water cluster H$^+$(H$_2$O)$_{21}$ (O red, H white). Solid lines, O--H bonds. Dashed lines,
hydrogen bonds along which protons are transferred.
\textbf{b}, Li$_6$PS$_5$Cl simulation cell (Li purple, P orange, S yellow, Cl green). Dotted lines, cell edges.
\textbf{c}, C$_{26}$H$_{16}$: twisted E isomer, Z isomer and cis-dihydroperopyrene (C grey, H white), with the two
reaction coordinates, the torsion and the forming C--C distance $d_{\mathrm{CC}}$.
\textbf{d}, O--O distance distribution of the cluster at 300\,K: student on the CPU (solid line, \val{cl.ncpu} runs of
50\,ps) and teacher (dashed line, \val{cl.ntea} runs of 50\,ps).
\textbf{e}, Li--S distance distribution at 600 and 900\,K (offset): student on the CPU (solid) and teacher (dashed),
8 runs of 100\,ps each.
\textbf{f}, \textbf{g}, Free-energy profiles at 500\,K along the torsion (\textbf{f}) and along the forming C--C
distance of the ring-closing reaction to cis-dihydroperopyrene (\textbf{g}): student on the CPU (solid,
\val{re.nseeds.cpu} independent runs per window pooled) and teacher (dashed, \val{re.nseeds.teacher} runs per torsion
window and one run per window along the forming bond).
Shading in \textbf{d}--\textbf{g}, $\pm1$ standard error (over runs in \textbf{d} and \textbf{e}, from the spread between
independent runs in \textbf{f} and \textbf{g}, block standard error for the single teacher run in \textbf{g}). In \textbf{d} and \textbf{e}, the shading is mostly narrower than the
lines.}
\label{fig:systems}
\end{figure}

\sect{Three test systems}
We chose three systems that stress different aspects of MD (Fig.~\ref{fig:systems}a--c and Table~\ref{tab:systems}).
The protonated water cluster H$^+$(H$_2$O)$_{21}$ (64 atoms) is a reactive system in which the excess proton hops
between water molecules\cite{marx1999}. Its teacher is MACE-OMOL-0\cite{levine2025omol}. The solid electrolyte
Li$_6$PS$_5$Cl\cite{deiseroth2008} (52 atoms per cell) tests lithium diffusion in a four-element material at 600 and
900\,K. Its teacher is MACE-MATPES-r2SCAN-0\cite{kaplan2025matpes}. Both students use a local descriptor, a per-atom
power spectrum\cite{bartok2013}. The third system is the thermal isomerization and ring-closing reaction of
1,1$'$-biphenalenylidene to dihydroperopyrene (C$_{26}$H$_{16}$, 42 atoms), described by a global descriptor, the
\val{re.npairs} inverse distances of all atom pairs. Its teacher is MACE-OMOL-0 fine-tuned to density functional theory
for the open-shell part of the reaction (see Methods). We computed free-energy profiles along the torsion and the forming
C--C bond by umbrella sampling of \val{re.us.nwin} molecules in parallel, one row of each matrix product per molecule.

The cluster and electrolyte students were distilled with active learning\cite{zhou2025pal}, in which students run MD,
the teacher labels configurations that they visit, and the students are retrained. The reaction students were trained
on configurations from teacher umbrella sampling (Methods). The two-layer students reached force errors of
\val{st.cl.student}, \val{st.ar.student} and \val{st.re.student}\,\meVA\ against their teachers
(Table~\ref{tab:systems}). Multilayer perceptrons on the same descriptors were more accurate for the cluster
(\val{tr.cl.mlp.lo}--\val{tr.cl.mlp.hi} against \val{tr.cl.cos.lo}--\val{tr.cl.cos.hi}\,\meVA\ on the validation
sets), equally accurate for the electrolyte and less accurate for the reaction (Supplementary Note~2). In MD on the CPU
the students reproduced the teachers' O--O distance distribution of the cluster,
the Li--S distribution and the lithium diffusion coefficient of the electrolyte, and the free-energy profiles of the
reaction to within \val{re.tea.tors.rms}\,meV (torsion) and \val{re.tea.ring.rms}\,meV (ring closure) root mean square
(Fig.~\ref{fig:systems}d--g and Supplementary Note~2). Beyond a torsion angle of 160\textdegree, single runs of
\val{re.us.ps}\,ps stayed in either a twisted or a planar form of the E isomer, which differ in the length of the central
carbon--carbon bond, so that the profile there differed by up to \val{re.tors.spread.cpu}\,meV between independent runs
of the student and by up to \val{re.tors.spread.teacher}\,meV between runs of the teacher. All reaction profiles
therefore pool independent runs per window, \val{re.nseeds.teacher} for the teacher and \val{re.nseeds.cpu} for the
student (Methods). The cluster
student hops protons at the rate of its teacher (\val{cl.hops.cpu} against \val{cl.hops.tea} hops per ps), because its
training set contains a round of active learning targeted at configurations in which the proton is shared between two
water molecules (Supplementary Note~2).

\begin{table}[t]
\caption{\textbf{Test systems, teachers and students.} Descriptor length, number of descriptor components per atom
(power spectrum) or per molecule (inverse distances). $K$, number of components after the fixed linear projection of
the descriptor, which is the input length of the first cosine layer. Force errors are root-mean-square differences of
the force components on held-out frames (\val{st.cl.nframes}, \val{st.ar.nframes} and \val{st.re.nframes} frames).}
\label{tab:systems}
\small\linespread{1}\selectfont
\renewcommand{\arraystretch}{1.45}
\begin{tabular}{>{\raggedright\arraybackslash}p{0.30\textwidth}>{\raggedright\arraybackslash}p{0.19\textwidth}>{\raggedright\arraybackslash}p{0.22\textwidth}>{\raggedright\arraybackslash}p{0.19\textwidth}}
\toprule
 & H$^+$(H$_2$O)$_{21}$ & Li$_6$PS$_5$Cl & C$_{26}$H$_{16}$ \\
\midrule
process & proton transfer & lithium diffusion & torsion and ring-closing reaction \\
atoms & 64 & 52 per cell & 42 \\
teacher & MACE-OMOL-0 & MACE-MATPES-r2SCAN-0 & MACE-OMOL-0, fine-tuned \\
descriptor & power spectrum & power spectrum & inverse distances \\
descriptor length & \val{tr.cl.D} per atom & \val{tr.ar.D} per atom & \val{re.npairs} per molecule \\
projected components $K$ & \val{tr.cl.K} & \val{tr.ar.K} & \val{tr.re.K} \\
cosine layers & 2 & 2 & 2 \\
cosines per layer & \val{tr.cl.h} & \val{tr.ar.h} & \val{tr.re.h} \\
sampling & MD & MD & umbrella sampling \\
temperature (K) & 300 & 600 and 900 & 500 \\
time step (fs) & 0.5 & 1 & 0.5 \\
force error of the student against the teacher (\meVA) & \val{st.cl.student} & \val{st.ar.student} & \val{st.re.student} \\
force error added by the photonic processor in the MD runs (\meVA) & \val{st.cl.H} & \val{st.ar.H} & \val{st.mit.split}\textsuperscript{a} \\
\bottomrule
\end{tabular}
\par\smallskip
\footnotesize{All MD with Langevin BAOAB. Photonic processor: full matrix offload with gain correction. \textsuperscript{a}With the
short-pair split.}
\end{table}

\begin{figure}[t]
\centering
\includegraphics[width=\textwidth]{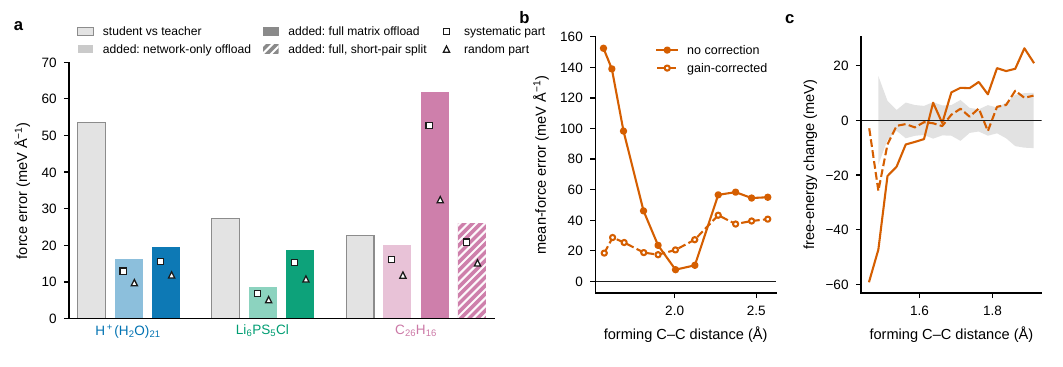}
\caption{\textbf{Static accuracy on the photonic processor.}
\textbf{a}, Force error added by the photonic processor to each student (coloured bars) with its systematic part (open
squares) and random part (open triangles), and the student's own error against its teacher (grey bars). Light bars,
network-only offload. Dark bars, full matrix offload. Hatched bars, full matrix offload with the short-pair split.
\textbf{b}, Mean-force error along the forming C--C distance for an earlier two-layer reaction student
(\val{tr.re3.2L.ntrain} training configurations) with full matrix offload, without (filled circles) and with gain
correction (open circles), from the stored forces of the umbrella sampling re-evaluated in exact arithmetic.
\textbf{c}, Change of the free-energy profile of the ring-closing reaction on the photonic processor relative to the CPU
reference for the same student (one run per window, same random numbers), without (solid line) and with gain
correction (dashed line). Grey band, combined block standard error.}
\label{fig:static}
\end{figure}

\sect{Static accuracy on the hardware}
Before running MD, we measured the force error that the photonic processor adds to each student on held-out frames
(Fig.~\ref{fig:static}a). With full matrix offload, the photonic processor added \val{st.cl.H}\,\meVA\ for the cluster and
\val{st.ar.H}\,\meVA\ for the electrolyte, mostly from its systematic error. In addition to the students' own errors
against the teachers, this raises the total error by \val{st.cl.quad} and \val{st.ar.quad}\,\% if the two errors are
independent. For the reaction, the photonic processor added \val{st.re.H}\,\meVA, almost three times the student's own error,
and almost all of it came from the transposed descriptor projection. We return to this case below.

The common gain $g$ rescales every product of the photonic processor by the same factor $1+g$ (Fig.~\ref{fig:concept}c).
It contributed little to the added force error, but it was the part that biased the reaction most, as we found with an
earlier reaction student (trained on \val{tr.re3.2L.ntrain} configurations, one run per window). Because the gain
scales all forces of the network together, it changed the mean force along the reaction coordinate smoothly, by up to
\val{re.gainbias.max}\,\meVA\ near the product (Fig.~\ref{fig:static}b). Uncorrected, it steepened the free-energy
profile of the ring-closing reaction by up to \val{re.nogc.ring.max}\,meV (root-mean-square (rms) difference \val{re.nogc.ring.rms}\,meV,
\val{re.nogc.ring.z} times the combined statistical error, Fig.~\ref{fig:static}c). Dividing every product by the gain
measured at the start of each run removed the large bias near the product. A mean-force error of
\val{re.gc.bias.lo}--\val{re.gc.bias.hi}\,\meVA\ remained in every window, which we attribute to the systematic error
of the transposed projection discussed below, and it integrates to a tilt of the profile of \val{re.gc.shift}\,meV
instead of \val{re.nogc.shift}\,meV. Within the block errors of single runs, the corrected profile agreed with the CPU
reference (rms \val{re.gc.ring.rms}\,meV, \val{re.gc.ring.z} standard errors). We applied this gain correction in all
subsequent runs.

\begin{figure}[p]
\centering
\includegraphics[width=\textwidth]{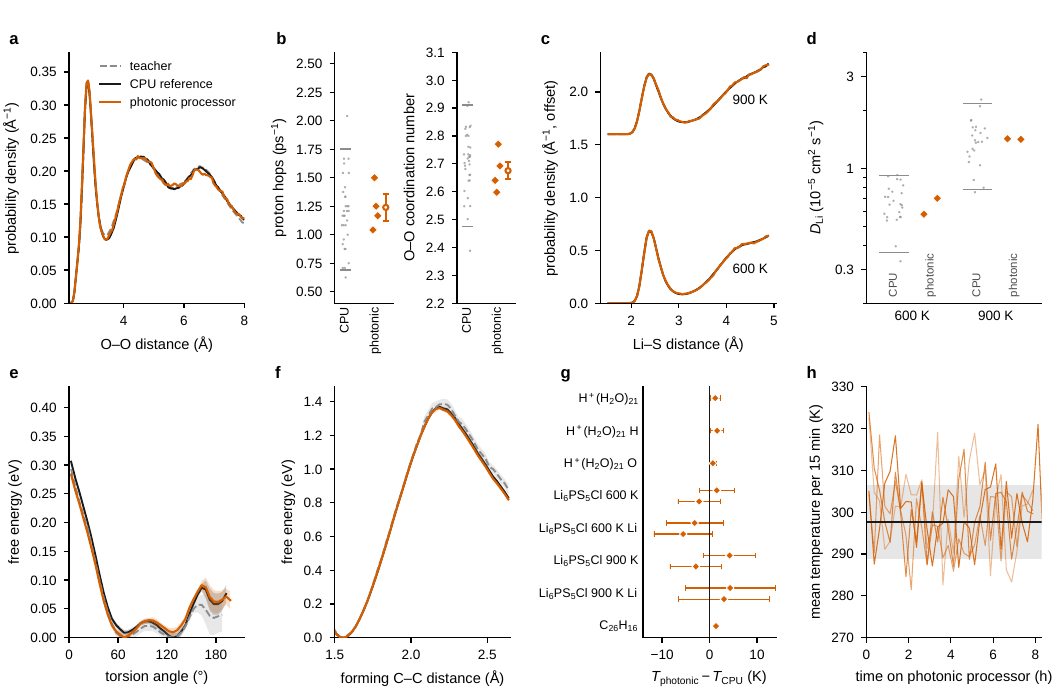}
\caption{\textbf{Molecular dynamics with full matrix offload to the photonic processor.}
Orange, photonic processor. Black, CPU reference (same student, exact arithmetic). Grey dashed lines, teacher.
\textbf{a}, O--O distance distribution of the cluster: four 8-hour runs on the photonic processor pooled, CPU reference
(\val{cl.ncpu} runs of 50\,ps) and teacher.
\textbf{b}, Proton hops per ps and O--O coordination number: windows of the CPU reference with the length of one run
on the photonic processor (\val{cl.win.ps}\,ps, grey dots, labelled CPU), with horizontal lines at their 2.5th and
97.5th percentiles, and the four runs on the photonic processor (diamonds, labelled photonic). Open circles, pooled mean
of the runs on the photonic processor with standard error. Horizontal positions within each group only separate the
points.
\textbf{c}, Li--S distance distribution of Li$_6$PS$_5$Cl at 600 and 900\,K (offset), two 8-hour runs on the
photonic processor pooled at each temperature.
\textbf{d}, Li diffusion coefficient at 600 and 900\,K from the mean-squared displacement between 2 and
\val{ar.win.fit.hi}\,ps: CPU-reference windows with the length of one run on the photonic processor (grey dots, labelled CPU, with lines at the 2.5th and 97.5th percentiles) and the two runs on the
photonic processor (diamonds, labelled photonic).
\textbf{e}, \textbf{f}, Free-energy profiles of the reaction along the torsion (\textbf{e}) and the forming C--C
distance (\textbf{f}), photonic processor with gain correction and short-pair split. Photonic processor and CPU
reference pool \val{re.nseeds.npu} runs per window with the same random numbers, teacher as in Fig.~\ref{fig:systems}.
Shading, $\pm1$ standard error from the spread between independent runs (block standard error for the single teacher
run in \textbf{f}).
\textbf{g}, Temperature on the photonic processor ($T_{\mathrm{photonic}}$) minus that of the CPU reference
($T_{\mathrm{CPU}}$), for all atoms and per element. Error
bars, standard error of the difference (cluster, reaction) or standard deviation of single CPU windows of the same length
(Li$_6$PS$_5$Cl, one point per run).
\textbf{h}, Mean temperature in consecutive 15-minute intervals of the four cluster runs on the photonic processor
(orange lines). Black line and grey band, CPU-reference mean and the standard deviation of the 15-minute means.}
\label{fig:md}
\end{figure}

\sect{Molecular dynamics on the photonic processor}
We then ran MD with full matrix offload and gain correction on the photonic processor, for 8 hours per run (cluster
and electrolyte) or \val{runs.re.h} hours per run (reaction), and compared each run with the CPU reference at equal
sampling length (Fig.~\ref{fig:md}). With the currently available photonic processor, a cluster step took \val{runs.cl.ms}\,s (\val{runs.cl.calls} calls on the photonic processor), an electrolyte step
\val{runs.ar600.ms}\,s (\val{runs.ar600.calls} calls), and a reaction step \val{runs.re.ms}\,s (\val{runs.re.calls} calls), with the \val{runs.re.nmol} molecules of
the umbrella-sampling windows evaluated together as one batch.

For the water cluster, four independent 8-hour runs (\val{runs.cl.ps}\,ps each) reproduced the CPU reference within
noise in all observables but one (Fig.~\ref{fig:md}a,b). The O--O distance distribution differed from that of the CPU reference by \val{cl.dOO}
(half the L1 distance), while CPU runs of the same length differ by \val{cl.dOO.null} in the median (permutation test,
$p=\val{cl.dOO.p}$). The proton hop rate was \val{cl.hops.npu} per ps on the photonic processor and \val{cl.hops.cpu} on the CPU,
the O--O coordination number \val{cl.nOO.npu} against \val{cl.nOO.cpu} ($p=\val{cl.nOO.p}$), and the temperature
\val{cl.dT}~$\pm$~\val{cl.dT.se}\,K higher, with no difference between hydrogen and oxygen. The coordination number of
single runs ranged from \val{cl.nOO.run.lo} to \val{cl.nOO.run.hi}, within the spread of CPU-reference windows of the
same length (Fig.~\ref{fig:md}b). The exception among the \val{cl.nobs} observables we compared (Supplementary Note~2)
was the radial position of the hydronium, the distance of its oxygen from the centre of the oxygen atoms relative to
their mean distance: \val{cl.rrel.npu}~$\pm$~\val{cl.rrel.npu.se} on the photonic processor against \val{cl.rrel.cpu} on
the CPU and \val{cl.rrel.tea} for the teacher ($p=\val{cl.rrel.p}$ against the means of four CPU windows of the same
length, \val{cl.rrel.nlow} runs below their 2.5th percentile). The excess proton thus resided closer to the centre of
the cluster on the photonic processor, while it hopped at the rate of the CPU reference and was shared between two
water molecules as often (Zundel fraction \val{cl.zundel.npu} against \val{cl.zundel.cpu}).

For the electrolyte, two 8-hour runs at each temperature (\val{runs.ar600.ps}\,ps each) gave Li--S distributions,
lithium diffusion coefficients (from the same lag times, Methods) and temperatures, including those of lithium alone,
inside the spread of CPU-reference windows of the same length (Fig.~\ref{fig:md}c,d,g). No observable of the four runs deviated by more than
\val{ar.zmax} standard deviations of a single window.

For the reaction, we used the short-pair split described below in addition to the gain correction and ran every
umbrella-sampling window \val{re.nseeds.npu} times, each run with the same random numbers as one run of the CPU
reference. The pooled free-energy profiles differed from those of the CPU reference by \val{re.md.ring.rms}\,meV rms
along the forming C--C distance and \val{re.md.tors.rms}\,meV along the torsion, \val{re.md.ring.z} and
\val{re.md.tors.z} combined standard errors of independent profiles (Fig.~\ref{fig:md}e,f). Because the paired runs
shared their random numbers, they resolved a smooth deviation along the torsion, lower near 0\textdegree\ and higher
near 140\textdegree, of at most \val{re.md.tors.max}\,meV and with the same sign in every pair of runs (sign test
$p=\val{re.md.tors.psign}$). It is similar in size to the
difference between student and teacher (\val{re.tea.tors.max}\,meV, Fig.~\ref{fig:systems}f). We attribute it to the
systematic part of the hardware error (\val{st.mit.split.sys}\,\meVA\ with the short-pair split, Supplementary
Note~4), which repeats for the same input and therefore biases the sampled ensemble, whereas random errors mainly heat
it. The temperature under the thermostat was \val{re.dT.split}~$\pm$~\val{re.dT.split.se}\,K above
that of the CPU reference, as predicted by the energy drift in runs without thermostat
(\val{nve.split}~$\pm$~\val{nve.split.se}\,K, Supplementary Note~4).

No run on the photonic processor became unstable, and the mean temperature in consecutive 15-minute intervals
showed no drift over 8 hours (Fig.~\ref{fig:md}h). In \val{runs.hours} hours of MD on the photonic processor with
\val{runs.calls} million calls, the photonic processor failed \val{faults.failed} calls and returned
\val{faults.nonfinite} non-finite result, and the affected parts of the runs were repeated from the last saved state
(Methods).

\begin{figure}[t]
\centering
\includegraphics[width=\textwidth]{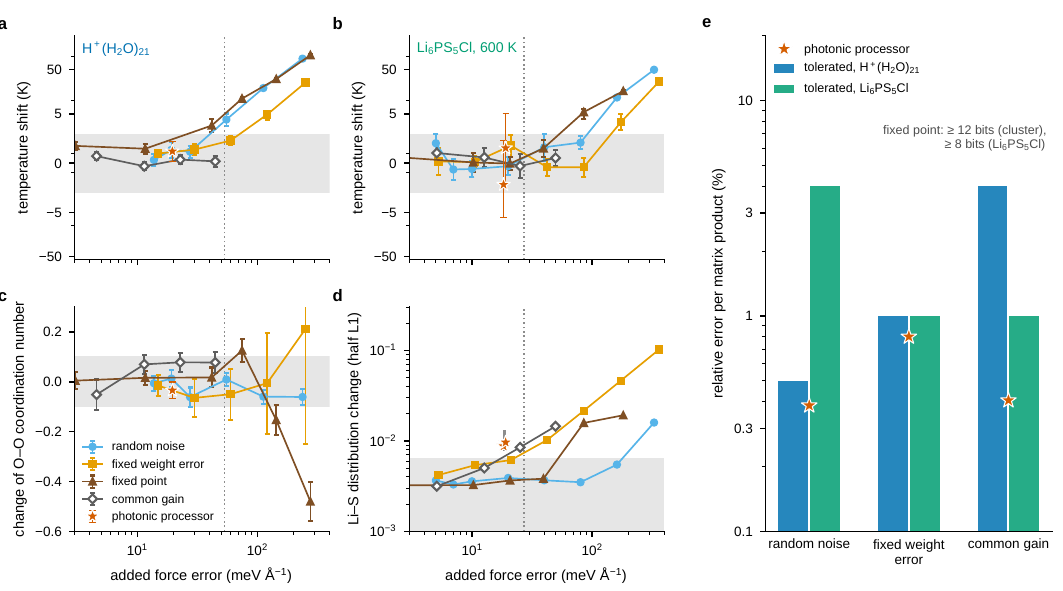}
\caption{\textbf{Precision required for molecular dynamics.}
Errors emulated on every matrix product of the two-layer students with full matrix offload: random noise (circles),
fixed weight error (squares), fixed-point arithmetic (triangles) and common gain (open diamonds), plotted against the
force error each level adds on held-out frames. Four runs per level (cluster 50\,ps, Li$_6$PS$_5$Cl 100\,ps at 600\,K).
Stars, runs on the photonic processor at their measured added force error. Dotted vertical lines, the student's error against its
teacher.
\textbf{a}, \textbf{b}, Temperature shift relative to the CPU reference on a symmetric logarithmic axis, with standard
errors as error bars. Grey band, $\pm3$\,K.
\textbf{c}, Change of the O--O coordination number of the cluster. Grey band, $\pm2$ standard errors of four CPU-reference
runs.
\textbf{d}, Change of the Li--S distance distribution (half L1 distance). Grey band, up to the largest value of a single
CPU-reference run against the mean of all eight. Vertical grey bar at the star, mean $\pm2$\,s.d. of CPU windows of the
length of a run on the photonic processor.
\textbf{e}, Largest tolerated level per error type for the cluster (blue) and Li$_6$PS$_5$Cl (green), and the
measured level of the photonic processor (stars). The star of the common gain marks the gain before correction. After
correction, the gains of individual weight matrices, measured every 15 minutes, scatter around zero with a standard
deviation of \val{runs.gain.sdmat}\,\%.}
\label{fig:tolerance}
\end{figure}

\sect{Precision required for molecular dynamics}
To turn these observations into a requirement for analog hardware in general, we emulated four types of error on every
matrix product of the students on the CPU and judged their effect by MD observables, with four 50--100\,ps runs per
level (Fig.~\ref{fig:tolerance}). Random noise, drawn anew in every call, heated the system, and the heating grew with
the square of the noise level. Fixed weight errors, the same in every step but drawn independently for a matrix and its
transpose, as on the photonic processor, left the temperature of the cluster and the electrolyte unchanged but distorted
the structure. Fixed-point arithmetic combined both effects, and a common gain changed little up to \val{tol.gain.lo}--\val{tol.gain.hi}\,\%. The
two-layer students tolerated, without a change beyond the statistical noise, random noise of
\val{tol.cl.noise.level}\,\% (cluster) and \val{tol.ar.noise.level}\,\% (electrolyte) per product, fixed weight errors
of \val{tol.cl.weights.level} and \val{tol.ar.weights.level}\,\%, fixed point down to \val{tol.cl.bits.level} and
\val{tol.ar.bits.level}\,bits, and gains of \val{tol.cl.gain.level} and \val{tol.ar.gain.level}\,\%. In terms of added
force error, the limits lay between \val{tol.F.lo} and \val{tol.F.hi}\,\meVA\ (Supplementary Note~3).

The runs on the photonic processor changed temperature and structure as much as emulated errors that
add the same force error (Fig.~\ref{fig:tolerance}a--d, stars). The
random error of the photonic processor, \val{hw.err.rnd}\,\% per product, lies \val{tol.noise.ratio.lo}--\val{tol.noise.ratio.hi} times below
the tolerated noise, its systematic error of \val{hw.err.sys.ng.lo}--\val{hw.err.sys.ng.hi}\,\% just below the tolerated fixed
weight error of both students, and its gain, after correction, far below the limit (Fig.~\ref{fig:tolerance}e).
One-layer students tolerated lower levels of most error types (Supplementary Fig.~1). Random errors
are therefore the easy part for MD, because a thermostat absorbs them, and systematic errors set the requirement.

\sect{Descriptors can amplify hardware error}
The reaction simulation showed one effect of the hardware that systematically affected MD simulations. With full matrix offload, the system temperature increased by
\val{re.dT.full}~$\pm$~\val{re.dT.full.se}\,K under the thermostat. MD without thermostat confirmed that the forces
were non-conservative: the energy drift corresponded to \val{nve.full}~$\pm$~\val{nve.full.se}\,K of heating, against
\val{nve.host}~$\pm$~\val{nve.host.se}\,K with network-only offload (Supplementary Fig.~2). For the same static force error, with the heating scaled by the square of the force error, the
photonic processor heated the system \val{nve.ratio.lo}--\val{nve.ratio.hi} times more than emulated random noise, fixed
weight errors or fixed-point arithmetic. The free-energy profiles stayed within statistics, but
the excess heating indicates a structural problem.

The reason lies in the global descriptor: The transposed projection returns the derivative of the energy with respect to
all \val{re.npairs} inverse distances, each with an error of similar absolute size, because the error of each output
scales with the norms of the input vector and of the weight row, which are similar for all pairs. The chain rule then
multiplies the error of each pair by $1/r^2$, so the shortest pairs, i.e. the chemical bonds, receive the largest force
errors. Because the forward and backward products carry independent errors, the resulting forces are not the gradient of
any energy. Local descriptors do not have this weighting, and for the cluster and the electrolyte the energy drift on
the photonic processor corresponded to at most \val{nve.loc.max}\,K.

This mechanism can be addressed using the following mitigation strategy: Computing on the CPU only the rows and columns of the projection that
belong to the \val{re.near30} pairs shorter than 3.0\,\AA, about \val{re.near.mac}\,\% of all products, reduced the
added force error from \val{st.mit.full} to \val{st.mit.split}\,\meVA, close to network-only offload
(\val{st.mit.host}\,\meVA), and the heating from the energy drift from \val{nve.full} to \val{nve.split}\,K
(Supplementary Fig.~2c). Averaging over permuted or rotated inputs removed little, because the systematic error of the
photonic processor survives such reordering (Supplementary Note~4). The general rule is to keep on the CPU the few
products whose errors the chain rule amplifies.

\sect{Hardware requirements for speed-up}
\begin{figure}[tp]
\centering
\includegraphics[width=\textwidth]{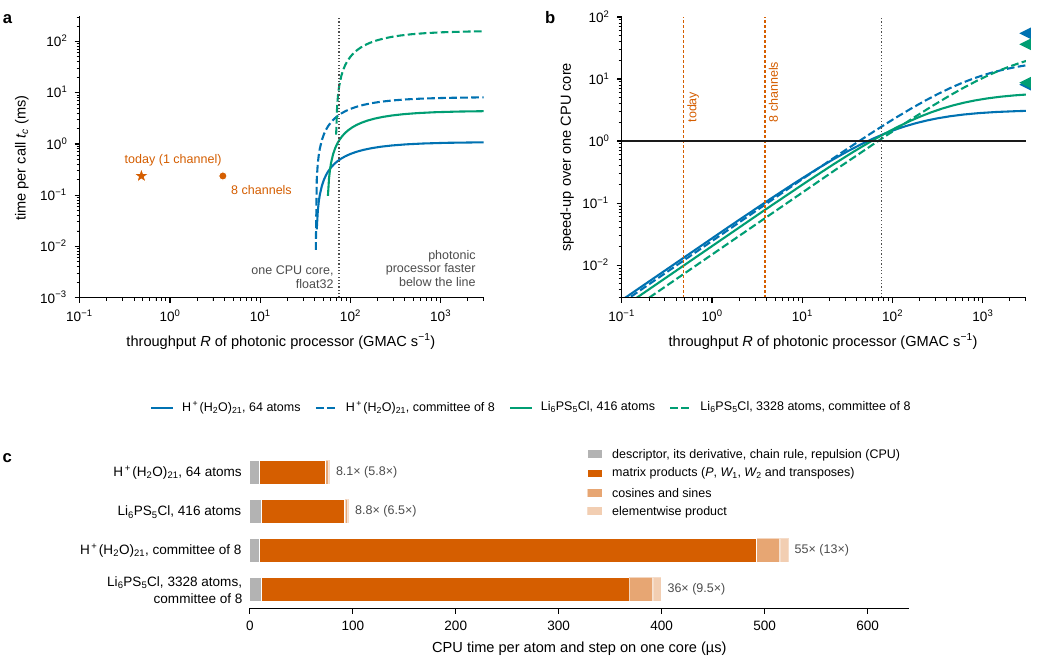}
\caption{\textbf{Hardware requirements for speed-up.}
Perspective cost model for a photonic processor that evaluates the whole network of the two-layer students, including
the periodic nonlinearity and the elementwise product (one call per pass and element), calibrated on measured CPU times,
with one Xeon Platinum 8368 core in float32 as reference. The CPU keeps the neighbour list, the descriptor, its
derivative and the repulsion. Supplementary Fig.~6 shows the same model for full matrix offload as run here, with the
cosines on the CPU.
\textbf{a}, Break-even lines in the plane of the throughput $R$ of the photonic processor and time per call $t_c$: below its line, the
photonic processor is faster than the CPU core for that system. Markers: today's photonic processor with one
channel (star) and a photonic processor with eight channels at today's time per call (circle). Dotted line,
matrix-product rate of the CPU core.
\textbf{b}, Speed-up over the CPU core against $R$ at today's time per call ($t_c=\val{hw.tc}$\,ms). Triangles at the right edge, speed-up ceilings
for $R\to\infty$ and $t_c\to0$, in the colour of the system (upper triangle of each colour, committee of eight). The
time of the calls keeps the lines below their ceilings. Dashed vertical lines, throughput of today's photonic processor
and of one with eight channels. Lines in \textbf{a} and \textbf{b}, H$^+$(H$_2$O)$_{21}$ (blue) and Li$_6$PS$_5$Cl
(green), single student (solid) and committee of eight (dashed).
\textbf{c}, CPU time per atom and step on one core, split into the part that stays on the CPU (grey: descriptor, its
derivative, chain rule and repulsion) and the parts that the photonic processor takes over in this perspective: matrix
products (dark orange), cosines and sines (medium orange) and the elementwise product (light orange). Numbers, speed-up
ceilings (total time divided by the grey part), in parentheses with the cosines, sines and elementwise product on the
CPU as in our runs (Supplementary Fig.~6).}
\label{fig:breakeven}
\end{figure}
The currently used photonic processor is far from a speed-up. A step with full matrix offload took
\val{runs.cl.ms}--\val{runs.ar600.ms}\,s, about \val{cost.slow.ar}--\val{cost.slow.cl} times longer than on one CPU
core, and because the photonic processor draws about \val{hw.P.load}\,W almost independent of load, energy grows with time: already
for the one-layer cluster student with network-only offload, the photonic processor alone, without its host computer,
used \val{en.npu.cl1L}\,J per step, \val{en.ratio} times the energy per trajectory step of a fully loaded CPU node that
ran \val{en.cpu.copies} trajectories in parallel (\val{en.cpu.node}\,mJ). Both follow from
the throughput of the single channel, not from photonics in general. The products of MD have few rows but large
weight matrices: each call multiplies the atoms of one element (\val{shp.rows.lo}--\val{shp.rows.hi} rows) or the
\val{runs.re.nmol} molecules of the umbrella windows by matrices of up to $1024\times1024$, so that a step needs
\val{shp.mac.lo}--\val{shp.mac.hi} million MAC (Supplementary Table~3). At the throughput of one channel, this photonic
computation took as long as the measured step, and the fixed time per call of \val{hw.tc}\,ms amounted to
\val{shp.tc.lo}--\val{shp.tc.hi}\,\% of a step (Fig.~\ref{fig:concept}f and Supplementary Table~3). To specify what future hardware would need, we built a cost
model from measured CPU times and matrix-product rates, with the photonic processor described by its throughput $R$ and its time
per call $t_c$ (Fig.~\ref{fig:breakeven} and Methods). As a perspective, the model assumes a photonic processor that
evaluates the whole network, including the periodic nonlinearity and the elementwise product of the backward pass, which
the present photonic processor already offers as separate operations, in one call per pass and element. The CPU keeps
the neighbour list, the descriptor, its derivative and the repulsion. At today's time per call, such a photonic
processor outperforms one CPU core in float32 when $R$ reaches \val{cost.Rstar.lo}--\val{cost.Rstar.hi}\,GMAC\,s$^{-1}$,
about the matrix-product rate of the core itself (\val{cost.Rcpu}\,GMAC\,s$^{-1}$) and
\val{cost.gap1.lo}--\val{cost.gap1.hi} times the throughput of one channel (Fig.~\ref{fig:breakeven}a,b). The time per
call would have to stay below \val{cost.cl.tcstar}\,ms for the cluster or \val{cost.ar416.tcstar}\,ms for the
electrolyte with 416 atoms, which today's photonic processor already meets. Beyond the break-even throughput, the
descriptor part caps the speed-up
(Fig.~\ref{fig:breakeven}c) at \val{cost.cl.ceil} and \val{cost.ar416.ceil} for single students, and at \val{cost.clM8.ceil} and
\val{cost.ar3328M8.ceil} for committees of eight students that share one descriptor. With the cosines and the
elementwise product on the CPU, as in our runs, the ceilings are \val{cost.F.cl.ceil}, \val{cost.F.ar416.ceil},
\val{cost.F.clM8.ceil} and \val{cost.F.ar3328M8.ceil} (Supplementary Note~8), because on one CPU core the cosines and
sines of a committee take \val{cost.clM8.cos.us}\,\textmu s per atom, more than the descriptor
(\val{cost.clM8.rest.us}\,\textmu s). A photonic processor with eight channels, which will be available soon and which the manufacturer specifies at an
optical throughput of 4 giga operations per second, eight times that of one channel, would narrow the throughput gap
to a factor of \val{cost.gap8.lo}--\val{cost.gap8.hi}. The periodic nonlinearity of the photonic processor would also
need a shape stable enough for MD (Supplementary Note~5).

\sect{Long-stride integration combined with photonic acceleration}
Long-stride integrators reduce the number of network evaluations per simulated time, and photonic processors
could make each evaluation cheaper. The gains of these two routes to longer simulations (introduction) multiply if the
long-stride model tolerates the error of the photonic processor. We tested FlashMD\cite{bigi2025flashmd}, which predicts
positions and momenta over 16\,fs, on the electrolyte at 600\,K with emulated errors on all \val{fm.nmat} dense weight
matrices of its network (Supplementary Note~6). With the error of the photonic processor (fixed \val{emu.sys}\,\% and
random \val{emu.rnd}\,\% of the weight scale, the random part redrawn before every stride, gain corrected) and a thermostat time constant of 25\,fs, FlashMD changed the
temperature by \val{fm.tau25.mix.dT}~$\pm$~\val{fm.tau25.mix.se}\,K, and the Li--S distribution and the lithium
diffusion coefficient stayed within the spread of exact FlashMD runs. The tight thermostat itself did not change the
diffusion coefficient of exact FlashMD beyond its statistical error. Random errors had no effect, as for our students.
Systematic errors cool the system, because FlashMD predicts the momenta directly, and the cooling grows in proportion
to the thermostat time constant: a common gain of $-0.1$\,\% changed the temperature by \val{fm.tau25.g01.dT}\,K at
25\,fs and by \val{fm.g01.dT}\,K at 100\,fs. With a time constant of 25\,fs, a temperature shift below
\val{fm.target}\,K requires a residual gain below \val{fm.req.gain25}\,\%. The gain correction of our runs
determined the mean gain to \val{runs.gain.se}\,\%, but the gains of individual matrices scattered around it by
\val{runs.gain.sdmat}\,\%, so a correction per matrix would be needed to meet this requirement with margin. Weaker thermostats need smaller systematic errors, at 100\,fs a residual gain
below \val{fm.req.gain}\,\% and fixed errors of about \val{fm.req.w}\,\%.

\section*{Discussion}
We demonstrated machine-learned MD on a commercial photonic processor, with the matrix products of the networks computed
on it. Over runs of up to 8 hours and $10^4$--$10^5$ steps, the structure, dynamics and free energies on the photonic
processor agreed with the same networks on a CPU for a reactive cluster, a multi-element solid and a reaction described
by a global descriptor. Two observables deviated beyond statistical noise, the radial position of the hydronium in the
cluster and the shape of the torsion profile, the latter by as much as the student differs from its teacher. The runs on the photonic processor changed temperature and structure as much as emulated errors of the
same size did on a CPU. Emulation with a measured error model therefore predicts how other analog hardware will perform
in MD.

The tolerance curves give design rules for analog accelerators of MD. A matrix product needs a systematic error of at
most about \val{tol.sys.lo}\,\% and a random error of at most \val{tol.rnd.lo}--\val{tol.rnd.hi}\,\%, equivalent to
fixed point with \val{tol.bits.lo}--\val{tol.bits.hi} bits relative to the row maximum, and a calibrated gain. Random
error matters least because the thermostat absorbs it, as in MD with noisy electronic-structure
forces\cite{krajewski2006}. Classification and language models on analog in-memory hardware are, in contrast, mainly
limited by noise at inputs and outputs\cite{rasch2023}. Forward and backward products should be consistent, or their
errors produce non-conservative forces. Long-stride integrators that predict momenta tolerate the error of today's photonic processor with a tight
thermostat and need systematic errors more than ten times smaller with a weak one.

The choice of descriptor decides how hardware error propagates into forces. Local descriptors with principal-component
projections kept the added error below the students' own errors, whereas a whitened projection amplified the error of
the photonic processor \val{st.whiten.ratio} times and the global inverse-distance descriptor turned it into non-conservative
forces (Supplementary Notes~2 and 4). Where amplification is unavoidable, a small part of the computation on the CPU,
chosen by the chain rule, restores the accuracy.

The cost model turns these results into targets for the hardware. The present photonic processor is limited by the
throughput of its single channel. Its time per call of \val{hw.tc}\,ms already lies below the
\val{cost.cl.tcstar}--\val{cost.ar416.tcstar}\,ms that a speed-up requires for single students, whereas the single
channel and the static power make a step slower and more energy-consuming than on a CPU core. A speed-up requires a
throughput at the matrix-product rate of a CPU core, which is a property of the parallelism of the photonic processor
rather than a limit of photonic computing\cite{hamerly2019,mcmahon2023}.
For a photonic processor that evaluates the whole network, the descriptor, which remains on the CPU, then caps the
speed-up at \val{cost.ar416.ceil}--\val{cost.clM8.ceil} for the students and committees studied here
(\val{cost.F.ar416.ceil}--\val{cost.F.clM8.ceil} with the cosines on the CPU). A
long-stride integrator reduces the number of network evaluations by the ratio of its stride to the conventional time
step, 16--32 for the stride we tested, and would add this factor if its network ran on the photonic processor as well
as our emulation of errors in its weights suggests.

These results establish a route to photonics-accelerated molecular simulation.
The precision of today's photonic processor already suffices, although it has a single active channel and is,
according to the manufacturer, a prototype below series quality. What remains is throughput, for which the cost model
gives concrete targets, together with descriptors and offload schemes that keep the hardware error within the
tolerance of MD. Error-aware training could widen this margin. The cluster student, trained on more data than an
earlier version, was more accurate but amplified the error of the photonic processor more (Supplementary Note~2), which we
attribute to its larger readout weights. Training with the error model of the photonic processor, as in hardware-aware training
for analog in-memory computing\cite{rasch2023}, would counteract this amplification, so that students become more
accurate without becoming more sensitive to the hardware. A photonic processor with more channels,
error-aware training and the periodic nonlinearity of the photonic processor (Supplementary Note~5) are the next steps along this route.

\section*{Methods}

\sect{Photonic processor and software stack}
We used a Q.ANT Native Processing Server with one photonic Native Processing Unit (FPGA 3.0.275-6, firmware 2.0.1),
accessed remotely. The MD runs and the characterization of the errors used driver and toolkit 2.4.0, and all call and
step times in this paper were measured with the later driver 2.4.3 (toolkit 2.4.1), whose calls were shorter but which
gave the same errors (correlation of the product error patterns \val{drv.b1.corr}, added force errors on held-out
frames within \val{drv.F.maxdiff}\,\%). The run durations in hours refer to driver 2.4.0, with which MD steps took
\val{drv.slow.lo}--\val{drv.slow.hi} times as long as with driver 2.4.3. The photonic processor had one active multiply channel and one nonlinear channel at
1\,GHz. The toolkit provides a matrix product with weights resident on the photonic processor, an elementwise product and a scaled
periodic nonlinearity, all with bfloat16 inputs and outputs. We wrote a thin backend that rounds inputs to bfloat16,
calls these functions and converts the results to float64. It records the sensors and versions of the photonic processor with every run.
Early runs stopped at \val{faults.failed} failed calls and \val{faults.nonfinite} non-finite result and were continued
from the last saved state. Afterwards, the backend repeated such calls up to three times, which was not needed in the
remaining \val{runs.counted.calls} million calls. We characterized the photonic processor with random inputs (input lengths
\val{hw.K.lo}--\val{hw.K.hi}, outputs \val{hw.N.lo}--\val{hw.N.hi}, \val{hw.repeats} repeated calls), scaling and
superposition tests, sweeps of the nonlinearity, a \val{hw.drift.min}-minute drift run and timing measurements
(Supplementary Note~1). An emulator with a common gain, an input-dependent frozen error and fresh
noise (gain \val{emu.gain}\,\%, systematic \val{emu.sys}\,\%, random \val{emu.rnd}\,\% of
$\|\mathbf{x}\|\|\mathbf{w}\|/\sqrt{K}$) reproduced \val{emu.agree.frac}\,\% of \val{emu.agree.n} error statistics of
the hardware benchmarks within 10\,\%.

\sect{Students and offload schemes}
The students compute the energy as a sum of atomic energies. For each atom, a descriptor $\mathbf{q}_i$ is centred and
projected by a fixed matrix $P$ onto $K$ components, $\tilde{\mathbf{x}}_i=P(\mathbf{q}_i-\bar{\mathbf{q}})$, and
$E_i=\mathbf{a}\cdot\cos(W_2\cos(W_1\tilde{\mathbf{x}}_i+\mathbf{b}_1)+\mathbf{b}_2)+\mathbf{a}_1\cdot\cos(W_1\tilde{\mathbf{x}}_i
+\mathbf{b}_1)+e_{Z_i}$, with element-specific weights, plus a learned short-range pair repulsion. One-layer students
omit the second layer. $P$ holds the leading principal components of the training descriptors without whitening. A
whitened projection amplified the photonic processor's error into forces \val{st.whiten.ratio} times (Supplementary Note~2). The
power spectrum used $n_{\max}=6$, $l_{\max}=4$ and cutoffs of \val{tr.cl.rcut}\,\AA\ (cluster) and
\val{tr.ar.rcut}\,\AA\ (electrolyte). Forces follow from the analytic backward pass. With network-only offload, the
photonic processor computes $W_1$, $W_2$ and their transposes. With full matrix offload, it also computes $P$ and $P^\top$,
in six calls per element (forward $P$, $W_1$ and $W_2$, backward $W_2^\top$, $W_1^\top$ and $P^\top$), while the CPU
forms the cosines and sines, the elementwise product of the back-propagated gradient with
$\sin(W_1\tilde{\mathbf{x}}+\mathbf{b}_1)$, the descriptor and its Jacobian, the repulsion and the integrator. Gain
correction divides every product by $1+g$. The common gain $g$ is the mean of the gains of $W_1$ and $W_2$ of all
elements, each measured with 64 random inputs at the start of every 15-minute segment of a run, and $P$, $P^\top$ and
the transposed weights were assumed to share it. Added force errors were measured in several sessions on the photonic
processor. Repeated measurements of the same scheme differed by up to \val{st.sess.maxdiff}\,\% (for example
\val{st.re.H} and \val{st.mit.full}\,\meVA\ for full matrix offload of the reaction), and comparisons between schemes
use values from one session.

\sect{Teachers, data and distillation}
The cluster teacher was MACE-OMOL-0 (extra large)\cite{levine2025omol} for charge $+1$ and a singlet state. The
electrolyte teacher was MACE-MATPES-r2SCAN-0\cite{kaplan2025matpes}. Training data came from teacher MD at several
temperatures and from active-learning rounds, in which students ran MD, the teacher labelled selected configurations and the
students were retrained. In a committee round, \val{al.committee} one-layer students each ran \val{al.permember} MD
runs at several temperatures, some with added force noise. From each run, the teacher labelled the \val{al.top}
configurations with the largest spread of committee forces and \val{al.random} random ones, and configurations with
atoms closer than \val{al.dmin}\,\AA\ or teacher forces above \val{al.fmax}\,eV\,\AA$^{-1}$ were discarded. In a
single-student round, configurations were drawn from the trajectories of one student. In the round targeted at proton
sharing, a committee of \val{hop.sel.ncom} two-layer students also selected the configurations with the largest
spread of committee forces among those with a shared proton (Supplementary Note~2). The electrolyte training set contains labels from \val{al.ar.committee} committee rounds,
the cluster training set from \val{al.cl.single} single-student rounds, \val{al.cl.committee} committee rounds and the
round targeted at proton sharing. The
final training sets held \val{tr.cl.ntrain}
(cluster), \val{tr.ar.ntrain} (electrolyte) and \val{tr.re.ntrain} (reaction) configurations. Students were trained on
energies and forces with Adam, a per-layer scaling of the learning rate and a skip readout for the second layer
(Supplementary Note~2).

For the reaction, MACE-OMOL-0 described the closed-shell parts well but overestimated the torsion barrier through the
open-shell twisted region (\val{te.fo.tors}\,eV). We therefore fine-tuned it on broken-symmetry unrestricted Kohn--Sham
energies and forces at the $\omega$B97M-V/def2-TZVPD level\cite{mardirossian2016,weigend2005}, without spin projection,
computed for \val{te.ft.ntrain} configurations from umbrella sampling with the foundation model and, in a second round,
with the first fine-tuned model. Relative to the twisted E isomer, the fine-tuned teacher reproduces the
density-functional torsion barrier (\val{te.ft.tors} against \val{te.dft.tors}\,eV), the barrier of the ring-closing reaction
(\val{te.ft.ring} against \val{te.dft.ring}\,eV) and the energies of the isomers and the product within
\val{te.ft.prod}\,eV. Approximate spin projection\cite{yamaguchi1988} of the density-functional energies would raise the
two barriers to \val{te.sp.tors.ap} and \val{te.sp.ring.ap}\,eV. This concerns the teacher's level of theory, not the
comparison between photonic processor and CPU.
The students were trained on \val{tr.re.ntrain} configurations from teacher umbrella sampling at 500 and 600\,K.

\sect{Molecular dynamics and statistics}
All MD used a Langevin BAOAB integrator\cite{leimkuhler2013} with a friction of 0.01\,fs$^{-1}$ (time constant
100\,fs). An earlier set of runs with the Langevin integrator of the atomic simulation environment\cite{larsen2017ase}
and its centre-of-mass option increased the lithium temperature on the photonic processor by about \val{int.lgv.npu.dTLi}\,K. This artefact
disappeared with BAOAB and is described in Supplementary Note~7. Runs on the photonic processor lasted 8 hours (cluster, electrolyte) or \val{runs.re.h} hours (reaction). Observables were computed after 2\,ps (cluster) or 5\,ps (electrolyte) of
equilibration. For the cluster, we pooled the four runs on the photonic processor in blocks of 6 and 12\,ps and compared them with
\val{cl.blocks.cpu} blocks from \val{cl.ncpu} CPU runs by permutation tests. O--O distributions were compared by half
the L1 distance of the normalized histograms (0.05\,\AA\ bins), and proton hops were counted when the hydronium oxygen
changed and persisted for five frames (10\,fs apart). For the electrolyte, we cut the CPU runs into windows of the length
of a run on the photonic processor and compared temperatures, Li--S distributions and diffusion coefficients with the
distribution of the windows. The diffusion coefficients are slopes of the lithium mean-squared displacement between
2\,ps and half the window (\val{ar.win.fit.hi}\,ps). Over these lag times the mean-squared displacement at 600\,K is not
yet linear, so the window values (mean \val{ar600.D.win}$\times10^{-6}$\,cm$^2$\,s$^{-1}$) exceed the diffusion
coefficient fitted to the full 100-ps CPU runs (\val{ar600.D.cpu}$\times10^{-6}$\,cm$^2$\,s$^{-1}$, Supplementary
Note~2), but they compare photonic processor and CPU at equal lag times. For the reaction, \val{re.us.nwin} windows
(\val{re.us.ntors} along the torsion, the others along the forming bond) were run in parallel for \val{re.us.ps}\,ps
each with harmonic biases. Each window was run several times with independent random numbers (teacher:
\val{re.nseeds.teacher} runs of the torsion windows and one run of the windows along the forming bond, CPU reference:
\val{re.nseeds.cpu} runs, photonic processor: \val{re.nseeds.npu} runs), and the runs were pooled in the weighted histogram analysis
method\cite{kumar1992wham,torrie1977}. Errors are the standard errors from the spread between the profiles of single runs,
or block errors for the single teacher run along the forming bond. Runs on the photonic processor used the same random
numbers as the CPU runs with the same seed. The temperature difference of the reaction is the mean over these pairs of
runs, with the standard error of that mean. Profiles
were compared by the rms difference of their shapes (mean offset removed) over the bins below 0.8\,eV, in units of the
combined standard error. Energy drifts were measured in runs without thermostat (\val{nve.nmol} molecules,
\val{nve.ps}\,ps) and converted into the excess temperature that the thermostat would hold.

\sect{Emulated errors}
Errors were applied to every matrix product of the student on the CPU: random noise
$\sigma\|\mathbf{x}\|\|\mathbf{w}_j\|/\sqrt{K}$ drawn anew in every call, a fixed perturbation of every weight of the same
scale, drawn independently for each uploaded matrix so that a matrix and its transpose carry independent errors as on
the photonic processor, fixed-point quantization of inputs, weights and outputs with per-row scales, and a common gain. For each level we
measured the added force error on the held-out frames and ran four MD runs. A level was tolerated if the temperature
changed by at most 3\,K and the structure (O--O coordination number within two combined standard errors, Li--S
distribution closer to the CPU reference than the most distant single CPU run) stayed within the spread of the CPU
reference, and the tolerance limit is the level below the onset of persistent failure. FlashMD (pet-omatpes-v2,
16\,fs stride) was tested with the same error models applied to its \val{fm.nmat} dense weight matrices (\val{fm.nw} million weights),
with noise redrawn before every stride (Supplementary Note~6).

\sect{Cost model}
For one MD step of $N$ atoms, the CPU time is $T_{\mathrm{CPU}}=T_{\mathrm{rest}}+T_{\mathrm{cos}}+T_{\mathrm{dense}}$, with
the measured rest of the step (neighbour list, descriptor, its derivative and the repulsion, optimized C code), the
measured time of the cosines and sines, and the dense products at the measured float32 rate of one Xeon Platinum 8368
core. For a photonic processor that evaluates the whole network (Fig.~\ref{fig:breakeven}),
$T=T_{\mathrm{rest}}+n_{\mathrm{calls}}t_c+n_{\mathrm{MAC}}/R$, with one call for the forward pass ($P$, $W_1$, nonlinearity,
$W_2$, nonlinearity, with the derivatives from phase-shifted copies) and one for the backward pass ($W_2^\top$,
elementwise product, $W_1^\top$, $P^\top$) per element, intermediate results kept on the photonic processor, and each
evaluation of the nonlinearity and each elementwise product counted as one multiply--accumulate operation. For full matrix offload as run here (Supplementary
Fig.~6), $T=T_{\mathrm{rest}}+T_{\mathrm{cos}}+n_{\mathrm{calls}}t_c+n_{\mathrm{MAC}}/R$, where $T_{\mathrm{cos}}$ also
includes the elementwise products and $n_{\mathrm{calls}}$ counts six calls per element. The break-even throughput
follows from $T=T_{\mathrm{CPU}}$ at the measured time per call ($t_c=\val{hw.tc}$\,ms), the largest admissible time per call
from $T=T_{\mathrm{CPU}}$ for $R\to\infty$, and the ceilings from $R\to\infty$ and $t_c\to0$. Energy per
step on the photonic processor is its power times the step time.

\sect{Use of Claude Code}
The software of this study, including the student training, the backend for the photonic processor, the emulator, the MD and analysis
scripts, the job scripts for the computing clusters and the photonic processor, and the figure scripts, was written and run with
Claude Code. The author defined the research questions and the study design, directed the work, made the scientific decisions,
reviewed the results and the manuscript, and takes full responsibility for the content of this paper.

\section*{Data availability}
The student potentials, the training data of all systems, the reference and teacher trajectories, all molecular dynamics
on the photonic processor with their per-step logs, the static force errors, the analysis results, and every input of
the numbers and figures of this paper are available on Zenodo under a CC-BY-4.0 licence (\url{https://doi.org/10.5281/zenodo.24792432}). The
fine-tuned MACE-OMOL-0 teacher of the reaction is available under the Academic Software Licence (\url{https://doi.org/10.5281/zenodo.24793568}).
The raw characterization data of the photonic processor are part of the same record.

\section*{Code availability}
The code of this study, including the students, the distillation and active learning, the inference engines for the
photonic processor and its emulator, molecular dynamics and umbrella sampling, the analyses, the cost model, and the
scripts that compute every number and draw every figure of this paper from the Zenodo data, is available at
\url{https://github.com/aimat-lab/photonic-mlip} under the MIT licence and archived on Zenodo as version 1.0.1 (\url{https://doi.org/10.5281/zenodo.25096983}).

\section*{Acknowledgements}
P.F. thanks Q.ANT GmbH for remote access to their Native Processing Server, for technical support and for information
on the photonic processor. P.F. acknowledges the
Deutsche Forschungsgemeinschaft (DFG, German Research Foundation) under Germany's Excellence Strategy for funding via
the Excellence Cluster ``3D Matter Made to Order'' (EXC-2082/2-390761711). P.F. gratefully acknowledges the
computing time made available on the high-performance computer HoreKa 2 at the National High-Performance
Computing Center NHR@KIT. This center is jointly supported by the Federal Ministry of Research, Technology and Space and
the state governments participating in the National High-Performance Computing (NHR) joint funding program
(\url{https://go-nhr.de/our-partners}).

\section*{Author contributions}
P.F. conceived and designed the study, developed the methodology and the software, carried out the investigation, the
formal analysis and the validation, curated the data, prepared the figures, provided the resources, acquired the
funding, supervised and administered the project, and wrote the manuscript. 

\section*{Competing interests}
P.F. declares no competing interests.

\bibliographystyle{unsrtnat}
\bibliography{refs}

\clearpage


\section*{Supplementary material}

# Supplementary Information

Machine-learned molecular dynamics on a photonic processor


Pascal Friederich


## Contents



## Supplementary Table 1: names used in this work

## Supplementary Note 1: characterization of the photonic processor

**Device and access.** Q.ANT Native Processing Server, FPGA 3.0.275-6, firmware 2.0.1, with one multiply and one nonlinear channel at 1 GHz. Driver and toolkit 2.4.0 for the error characterization, driver 2.4.3 with toolkit 2.4.1 for the timing (Methods). All benchmarks used random inputs in bfloat16 and compared with the exact product of the bfloat16-rounded inputs.

**Matrix products.** The rms error was 0.94–0.98 % of the output standard deviation for input lengths $K = 16$–$2048$ and $N = 64$–$1024$ outputs (6.7 effective bits relative to the standard deviation), split into the common gain (Fig. 1c of the main text), a systematic part of 0.80–0.81 % without the gain and a random part of 0.38 % (Fig. 1d of the main text). Relative to the full scale $\sum_k |w_k x_k|$, the error falls as $1/\sqrt{K}$ (0.31 % at $K = 16$, 0.03 % at $K = 2048$), about 6 times the bfloat16 rounding floor. Scaling inputs or weights by $2^{-12}$ to $2^4$ left the relative error and its pattern unchanged (correlation 0.98, the repeatability ceiling 0.98), and rows of very different scale in one call kept their own relative accuracy, so the error is normalized per input vector and per weight row. Outliers raised the error of the whole vector (one element of size 1 among elements of size 1/64: about 9 times), and sparse inputs with 10 % non-zero elements reached 6.15 bits.

The systematic part is not a fixed error of the weights. Effective weights measured with one-hot inputs had a 0.78 % error but did not predict the error for random inputs. The result was nonlinear in the input ($y(\mathbf{x}_1 + \mathbf{x}_2) - y(\mathbf{x}_1) - y(\mathbf{x}_2)$ reached 0.093 % of full scale, against a systematic error of 0.080 %). The systematic

error changed when the summation order along $K$ was permuted (correlation 0.62), but not with the output row (0.99) or the weight upload (0.99), and a per-output gain and offset removed only 12 % of it. Its level stayed at 0.076–0.081 % of full scale over 25 minutes and 8 calibrations, with the same pattern. The common gain was −0.41 % in the benchmark of Fig. 1c and −0.31 to −0.39 % in the 258 gain measurements at the start of the run segments of MD on the photonic processor reported in the main text. These measurements used the weight matrices $W_1$ and $W_2$ of the students, and the gains of the individual matrices differed repeatably, with a standard deviation of 0.03 % (median over segments).

**Periodic nonlinearity.** The nonlinearity is a cosine with odd harmonics: over 21 calibration states, the fundamental amplitude was $1.000 \pm 0.010$ and the third, fifth and seventh harmonics $2.6 \pm 0.6$, $2.2 \pm 0.4$ and $0.9 \pm 0.3$ %, strongly correlated with each other. Its shape stayed constant between calibrations and changed at each one. Calibrations ran at the first call of a process and at the first call after 180 s (every 190 s in a continuous run). The noise was 1.6 % of the amplitude. Between successive calibration states of the 25-minute run, the curve rescaled to unit amplitude changed by 0.2–1.7 % rms and its derivative, which enters the forces, by 2–8 % of its rms value.

**Timing and power.** A call with few inputs took 0.25–1.0 ms with weights resident on the photonic processor (0.55 ms for one row of a $256 \times 256$ product with the weights sent with the call). From the time against the number of rows, the fixed time of a product call was 0.24 ms (Fig. 1f of the main text). Transferring the inputs of a product with 16 rows of 256 from the CPU to the photonic processor took 0.08 ms, and transferring its outputs back took 0.08 ms. A call that switched the photonic processor between products and the periodic nonlinearity took 23–25 ms. Large products ran at $0.5 \times 10^9$ MAC $s^{-1}$. The manufacturer gives an optical throughput of 4 giga operations per second for a photonic processor with eight active channels, that is, $0.5 \times 10^9$ multiplications per second and channel as measured here. A calibration made one call take 0.4–0.7 s longer. The photonic processor drew 87 W idle and 89 W under load (sensor on its 12 V supply rail).

**Faults.** In 239 hours of MD with 22.5 million calls, the toolkit reported three failed calls and returned one non-finite result, all before we added automatic repetition. The affected segments were continued from the last saved state. With repetition (up to three times), no fault occurred in the remaining 9.2 million calls.

**Emulator.** $y = (1 + g)\,\mathbf{x}W^\top + S(\sigma_s \xi + \sigma_r \eta)$ with $S = \|\mathbf{x}\|\|\mathbf{w}_j\|/\sqrt{K}$, $g = -0.41\,\%$, $\sigma_s = 0.80\,\%$, $\sigma_r = 0.38\,\%$, $\xi$ a deterministic pseudo-random function of input vector and weight row and $\eta$ fresh Gaussian noise. Rerunning the benchmarks with the emulator reproduced 94 % of 139 error statistics of the hardware within 10 %, including tests not used for fitting. It underestimates the error for sparse inputs (1.4 times) and the persistence of the error under permutation (correlation 0.23 against 0.62).

## Supplementary Note 2: students, distillation and validation

**Architecture and training.** The students follow the energy expression of Fig. 1b, with element-specific weights, $h = 1024$ cosines per layer, a skip readout $\mathbf{a}_1$ from the first layer, small initial second-layer weights and a learning rate scaled per layer. Without these, two-layer cosine networks diverged. Training sets held 7 741 (cluster), 12 969 (electrolyte) and 47 790 (reaction) configurations, with validation sets of 100, 450 and 6120.

**Active learning.** The committee loop (Methods) ran 7 rounds for the cluster and 12 for the electrolyte, each with 32 MD runs of 10 and 20 ps. It labelled 4 480 and 7 469 configurations. Over the rounds, the median spread of committee forces along the committee trajectories fell from 666 to 85 meV $Å^{-1}$ (cluster) and from 194 to 96 meV $Å^{-1}$ (electrolyte), and the committee’s mean force error on held-out teacher MD from 122 to 67 and from 118 to 73 meV $Å^{-1}$. Atoms closer than 0.6 Å occurred in 0 of 224 cluster runs and 4 of 384 electrolyte

runs. The training set of the cluster student contains all committee rounds and a further round targeted at proton sharing (see proton hopping below).

**Projection.** Projections without whitening were essential for full matrix offload. On the photonic processor, a whitened projection raised the added force error of a one-layer cluster student from 16.1 meV $\text{Å}^{-1}$ with network-only offload to 100.1 meV $\text{Å}^{-1}$ with full matrix offload (6 times), because it stretches some directions by large factors. With plain principal components, the increase was 1.1–1.2 times (two-layer student 16.2 to 19.6, one-layer student 24.2 to 27.6 meV $\text{Å}^{-1}$).

**Accuracy.** Force errors against the teachers on held-out frames were 53.4 meV $\text{Å}^{-1}$ (6.5 % of the teacher's rms force) for the two-layer and 69.3 for the one-layer cluster student, 27.2 and 31.6 for the electrolyte students, and 22.7 and 32.9 for the reaction students. On the validation sets of training, a multilayer perceptron on the same descriptor reached 36–42 meV $\text{Å}^{-1}$ for the cluster over two seeds (two-layer cosine students 53–59 over four seeds) and 33 meV $\text{Å}^{-1}$ for the electrolyte (33). For the reaction, it was less accurate than the cosine student (64 against 42 meV $\text{Å}^{-1}$ on an earlier data set).

**Accuracy and sensitivity to hardware error.** A two-layer cluster student trained on all committee rounds and a round targeted at proton sharing was more accurate than a student trained on the first committee round only (force error against the teacher 53.4 and 67.2 meV $\text{Å}^{-1}$), but the photonic processor added more error to its forces: 16.2 instead of 12.0 meV $\text{Å}^{-1}$ with network-only offload and 19.6 instead of 16.7 meV $\text{Å}^{-1}$ with full matrix offload. The emulated device gave the same ordering (50 and 30 meV $\text{Å}^{-1}$). The norm of the readout weights of the more accurate student was 1.6 times larger for both elements, so the same relative error of the matrix products produces a larger error of energies and forces.

**Validation against the teachers (BAOAB).** Cluster at 300 K: O–O distribution difference 0.008 (half L1), O–O coordination 2.71 (teacher 2.78), proton hops 1.19 per ps (teacher 1.12), temperature 297.6 and 296.8 K. Electrolyte at 600 K: Li–S distribution difference 0.003, below the differences between single runs and their mean (0.004–0.006), and $D_{\text{Li}} = (3.0 \pm 0.1) \times 10^{-6}$ against $(3.2 \pm 0.2) \times 10^{-6}\,\text{cm}^2\,\text{s}^{-1}$. At 900 K: 0.003 and $(9.8 \pm 0.7) \times 10^{-6}$ against $(9.8 \pm 0.9) \times 10^{-6}\,\text{cm}^2\,\text{s}^{-1}$. These diffusion coefficients are slopes of the lithium mean-squared displacement between 2 and 48 ps of the 100-ps runs. At 600 K the mean-squared displacement is not yet linear over this range: fitted from 16 ps, the same runs give $1.7 \times 10^{-6}\,\text{cm}^2\,\text{s}^{-1}$, and windows of the length of a run on the photonic processor, fitted between 2 and 16 ps as in Fig. 4d of the main text, give $6.7 \times 10^{-6}\,\text{cm}^2\,\text{s}^{-1}$ (at 900 K 8.8 and $14.1 \times 10^{-6}\,\text{cm}^2\,\text{s}^{-1}$). Student and teacher, and photonic processor and CPU, are therefore compared at equal lag times. Reaction at 500 K: torsion profile 7.8 meV rms (0.6 combined standard errors), profile of the ring-closing reaction 5.7 meV rms (2.1). Both profiles pool independent runs per window (nine for the student, eight for the teacher along the torsion, Methods). Beyond $160^\circ$, single runs stayed in either a twisted or a planar form of the E isomer, and the profiles of single runs differed there by up to 152 (student) and 304 meV (teacher).

**Proton hopping of the cluster student.** An earlier cluster student, trained on the first committee round only, hopped protons faster than its teacher, on the CPU (1.51 against 1.12 per ps) and on the photonic processor alike (1.51 per ps). Teacher and student trajectories were stored and analysed in the same way (one frame every 10 fs, hops counted after five frames). The earlier student spent more time in configurations in which the excess proton is shared between two oxygen atoms (sharing coordinate below 0.1 Å: fraction 0.103 against 0.083 for the teacher). This lowers the free energy of the shared configuration by about 7 meV (0.3 $k_{\text{B}}T$), which raises the hop rate by a factor of $\exp(\Delta F/k_{\text{B}}T) \approx 1.33$, as observed. A free-energy change of this size lies far below the student's energy error on the same frames, and its force error on the shared proton (87–99 meV $\text{Å}^{-1}$) was larger than the average (67 meV $\text{Å}^{-1}$). Students trained with frames from teacher MD, with all 7 committee rounds, or with both, still hopped at 1.26–1.42 per ps. A round targeted at proton sharing therefore drew configurations

from 32 CPU runs of 50 ps of such students. From each run, a committee of six two-layer students selected the 10 configurations with the largest spread of committee forces, the six with the largest spread among configurations with a shared proton and two random ones, which the teacher labelled (576 configurations). With these labels added to all committee rounds, students of four seeds hopped at 1.09–1.26 per ps (8 CPU runs of 50 ps each). The cluster student of the paper is the seed with the lowest validation error (53 meV $\text{Å}^{-1}$). It hops at $1.19 \pm 0.05$ per ps on the CPU and $1.24 \pm 0.12$ on the photonic processor, against $1.12 \pm 0.08$ for the teacher, and shares the proton as often as the teacher (fraction 0.084). A one-layer student trained on the first committee round hops at 1.23 per ps, but with a too compact solvation shell (O–O coordination 2.93), so the hop rate is a sensitive measure of small differences between students.

**Further observables of the cluster on the photonic processor.** Besides the temperature, the O–O distribution, the O–O coordination number and the hop rate (main text), we compared the O–H distribution (difference 0.0056, permutation $p = 0.62$), the mean sharing coordinate of the excess proton (0.320 against 0.320 Å), the Zundel fraction (0.082 against 0.084), the width of the distribution of the kinetic temperature (30.3 against 30.4 K) and the radial position of the hydronium. Of these nine observables, only the radial position deviated. On the photonic processor, the four runs gave 0.56, 0.57, 0.84 and 0.64, against a mean of 0.78 and a 2.5th percentile of 0.61 for CPU windows of the same length ($p = 0.001$ for the mean of the four runs, 0.01 after multiplying by the number of observables). The teacher gave 0.80.

## Supplementary Note 3: tolerance sweeps

Each level was run four times (cluster 50 ps at 300 K, electrolyte 100 ps at 600 K) and compared with 16 and 8 CPU runs. A level counted as tolerated if the temperature changed by at most 3 K and the structure stayed within its statistical band (O–O coordination number within two combined standard errors, Li–S distribution difference below that of the most distant single CPU run). The tolerance limit is the largest level below the onset of persistent failure. Supplementary Table 2 lists the limits and the force errors they add. The one-layer students tolerate lower levels of most error types (Supplementary Fig. 1). The one-layer cluster student was trained on the first committee round only.

## Supplementary Note 4: non-conservative hardware error with a global descriptor

With full matrix offload, the reaction increased the temperature by $+9.7 \pm 1.2$ K under the thermostat, while network-only offload and the local descriptors did not (energy drifts of the cluster and the electrolyte on the photonic processor corresponded to at most 1.2 K). Energy-drift tests of 24 molecules (1.4 ps) gave $11.9 \pm 0.8$ K with full matrix offload and $0.9 \pm 0.1$ K with network-only offload (Supplementary Fig. 2a). Emulated errors of similar static size heated less: 1 % random noise (61 meV $\text{Å}^{-1}$) 3.5 K, 1 % fixed weight error (56 meV $\text{Å}^{-1}$) 5.6 K, 9-bit fixed point (46 meV $\text{Å}^{-1}$) 2.6 K.

The 861 outputs of the transposed projection, the derivatives with respect to the inverse distances, carry errors of similar absolute size, and the chain rule weights them by $1/r_{ij}^2$. Splitting the 140 pairs below 2.6 Å to the CPU for $P^\top$ reduced the photonic processor's added error from 58.7 to 31.2 meV $\text{Å}^{-1}$, splitting both $P$ and $P^\top$ to 29.5, and the 180 pairs below 3.0 Å to 25.8 meV $\text{Å}^{-1}$ (systematic 20.9, random 15.2, Supplementary Fig. 2c). Input rotation (26.7 meV $\text{Å}^{-1}$ with the 2.6 Å split) and permutation averaging over four calls (49.3 without the split) added little, because the systematic error persists under reordering (correlation 0.62 after permutation). Repeat

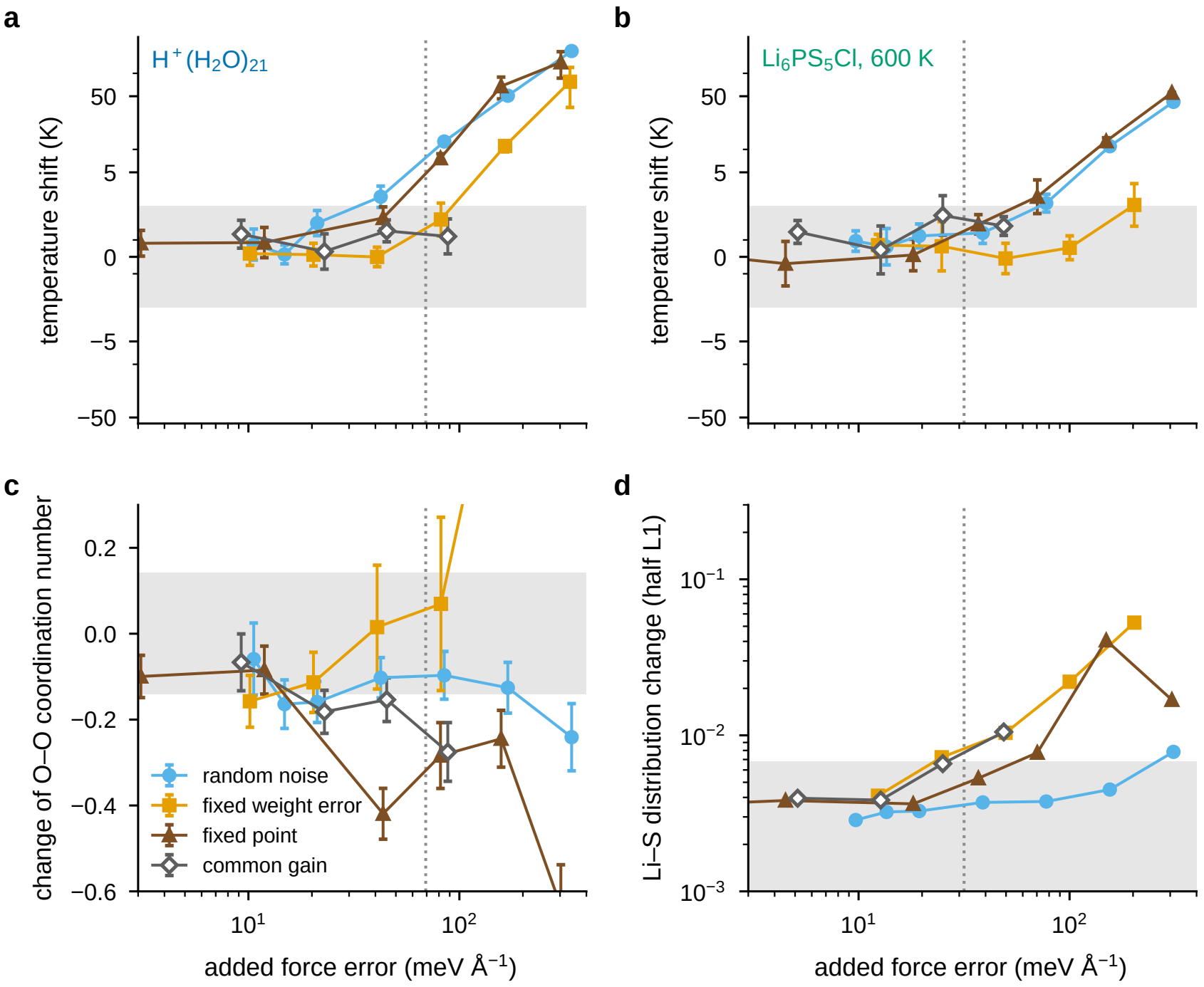


**Supplementary Fig. 1 Tolerance curves of the one-layer students** (full matrix offload, BAOAB). Encodings as in Fig. 5a–d of the main text, without points of the photonic processor. Dotted vertical lines, the one-layer students’ errors against their teachers (69.3 and 31.6 meV Å$^{-1}$).

averaging removes only the random part (54.8). With the split, the energy drift corresponded to $1.4 \pm 0.2$ K and the thermostat excess to $+1.4 \pm 0.1$ K, and the profiles differed from those of the CPU reference by 1.5 (forming C–C distance) and 12 meV rms (torsion), with nine runs per window on the photonic processor and on the CPU, paired by their random numbers.

## Supplementary Note 5: photonic nonlinearity

Using the periodic nonlinearity of the photonic processor as activation function added 123–130 meV Å$^{-1}$ to the one-layer cluster student (two sessions), almost all systematic, because the shape of the nonlinearity changes at each calibration. Combining $M$ phase-shifted copies with fixed weights cancels the odd harmonics: with $M = 6$, the added error fell to 50–51 meV Å$^{-1}$ (systematic 40.7, random 30.2, Supplementary Fig. 3a). For the two-layer cluster student with full matrix offload, the photonic nonlinearity added 93.3 and the phase-averaged photonic nonlinearity 42.0 meV Å$^{-1}$, against 19.4 with CPU cosines (Supplementary Fig. 3b). An 8-hour BAOAB run of the one-layer student with the phase-averaged photonic nonlinearity (network-only offload, 70 ps, 165 ms per step) increased the temperature by $+4.3 \pm 1.3$ K against 16 CPU runs of the same student, mostly in the hydrogen atoms (+7.3 K, oxygen −1.8 K). The O–O distribution (difference 0.012, permutation $p = 0.19$), the hop rate (1.50 against 1.27 per ps, $p = 0.27$) and the O–O coordination number (2.77 against 2.70, $p = 0.06$) stayed within statistics. An 8-hour BAOAB run of the two-layer student with full matrix offload and the phase-averaged photonic nonlinearity (21 ps, 558 ms per step) ran $-0.9 \pm 1.8$ K against 16 CPU runs of the same student (hydrogen −0.9 K, oxygen −3.6 K). The O–O distribution (difference 0.014, $p = 0.95$), the hop rate (1.22 against 1.19 per ps, $p = 0.99$) and the O–O coordination number (2.80 against 2.71, $p = 0.30$) stayed within statistics, which for three blocks of 6 ps is a weak test. The residual shape error of the photonic nonlinearity therefore heated the light atoms of the one-layer student, whose added error was larger, and caused

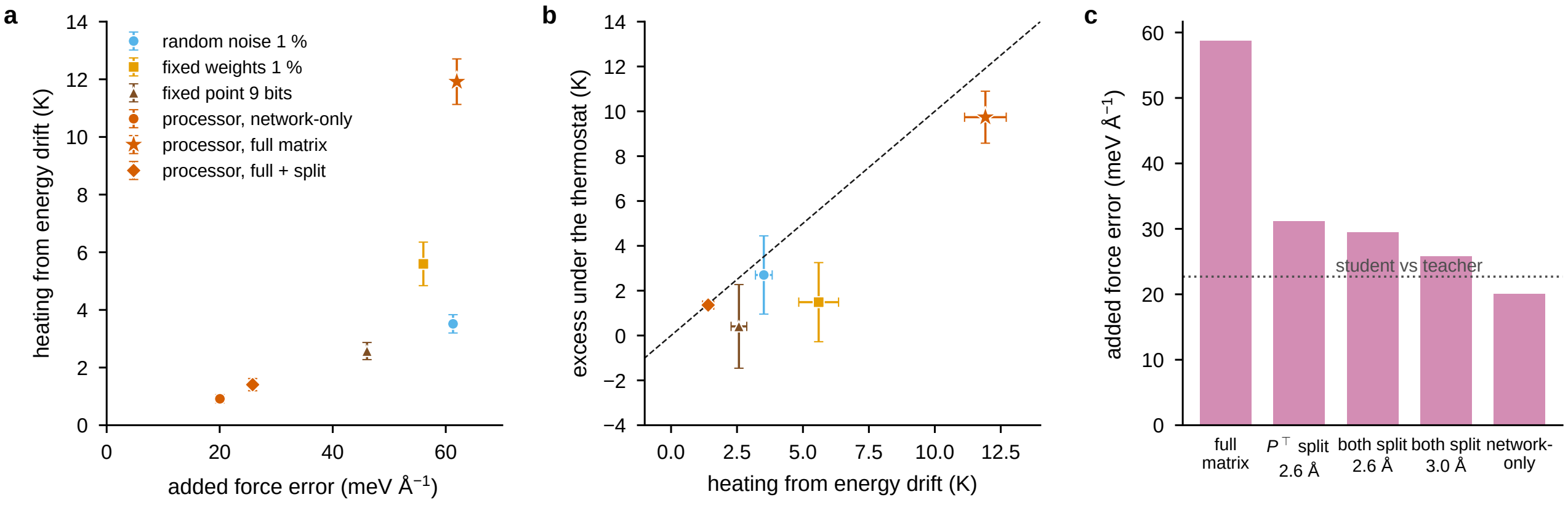


**Supplementary Fig. 2 Non-conservative hardware error in the reaction and its mitigation** (two-layer student). **a**, Heating implied by the energy drift without thermostat (24 molecules, 1.4 ps), expressed as the excess temperature that a Langevin thermostat with 0.01 $fs^{-1}$ friction would hold, against the static added force error: emulated random noise (circle), fixed weight error (square) and fixed point (triangle) with full matrix offload, and the photonic processor with network-only offload (orange circle), full matrix offload (star) and full matrix offload with the short-pair split (diamond). Error bars, standard error over molecules. **b**, Temperature excess observed under the thermostat (umbrella sampling, same random numbers as the CPU reference, block standard errors) against the heating from the energy drift. Dashed line, equality. Network-only offload has no thermostatted run. **c**, Added force error of the photonic processor (gain-corrected, 1000 test frames) for full matrix offload, splits of the short pairs and network-only offload. Dotted line, the student's error against the teacher.

no temperature shift beyond the statistical uncertainty for the two-layer student.

## Supplementary Note 6: long-stride integration with emulated hardware error

**Setup.** FlashMD (model pet-omatpes-v2, trained on MATPES-r2SCAN data, the level of the electrolyte teacher) at a 16 fs stride for $Li_6PS_5Cl$ (52 atoms) at 600 K, 100 ps per run with FlashMD's Langevin thermostat (100 fs time constant), exact (8 runs) and with errors on all 72 dense weight matrices (47.6 million weights): random noise redrawn before every stride, fixed weight errors, common gain and the photonic processor's measured error mix (fixed 0.8 % and random 0.4 %, gain calibrated out), on the same scale as the student sweeps, with 4–8 runs per level. Because the network is compiled, errors were applied to the weights, and fixed-point arithmetic could not be emulated.

**Exact FlashMD against the teacher.** Temperature 598.3 against 599.7 K, lithium diffusion coefficient 2.85 against $3.24 \times 10^{-6}$ $cm^2\,s^{-1}$ (−12 %), Li–S distribution difference 0.008 (single exact runs against their mean 0.004). All changes below are relative to exact FlashMD, and uncertainties are standard errors over runs.

**Random error.** Temperature shifts of +0.4, +4.3 and +18 K at 1, 2 and 4 % (two-layer student −0.3, +1.6, +2.1 K).

**Systematic error.** A common gain of −0.05, −0.1, −0.2 and −0.4 % changed the temperature by −12, −22, −42 and −78 K, linearly (about 19 K per 0.1 %). A shift below 2 K requires a residual gain below 0.01 %. Fixed weight errors of 0.25, 0.5, 1, 2 and 4 % gave $-4.9 \pm 2$, $-9.1 \pm 4$, $-17 \pm 9$, $-31 \pm 18$ and $-51 \pm 34$ K, depending on the realization. The student under the same fixed errors stayed within 1.8 K (+1.8, −0.4 and −0.4 K at 1, 2 and 4 %, and +1.0 K for a gain of −0.4 %). The photonic processor's error mix gave $-7.9 \pm 4$ K over 8 realizations (two at −29 and −24 K, the others within 11 K), and with a residual gain of −0.01 % added, $-17 \pm 7$ K. Li–S structure and diffusion stayed within noise at all levels except a gain of −0.4 % (Supplementary

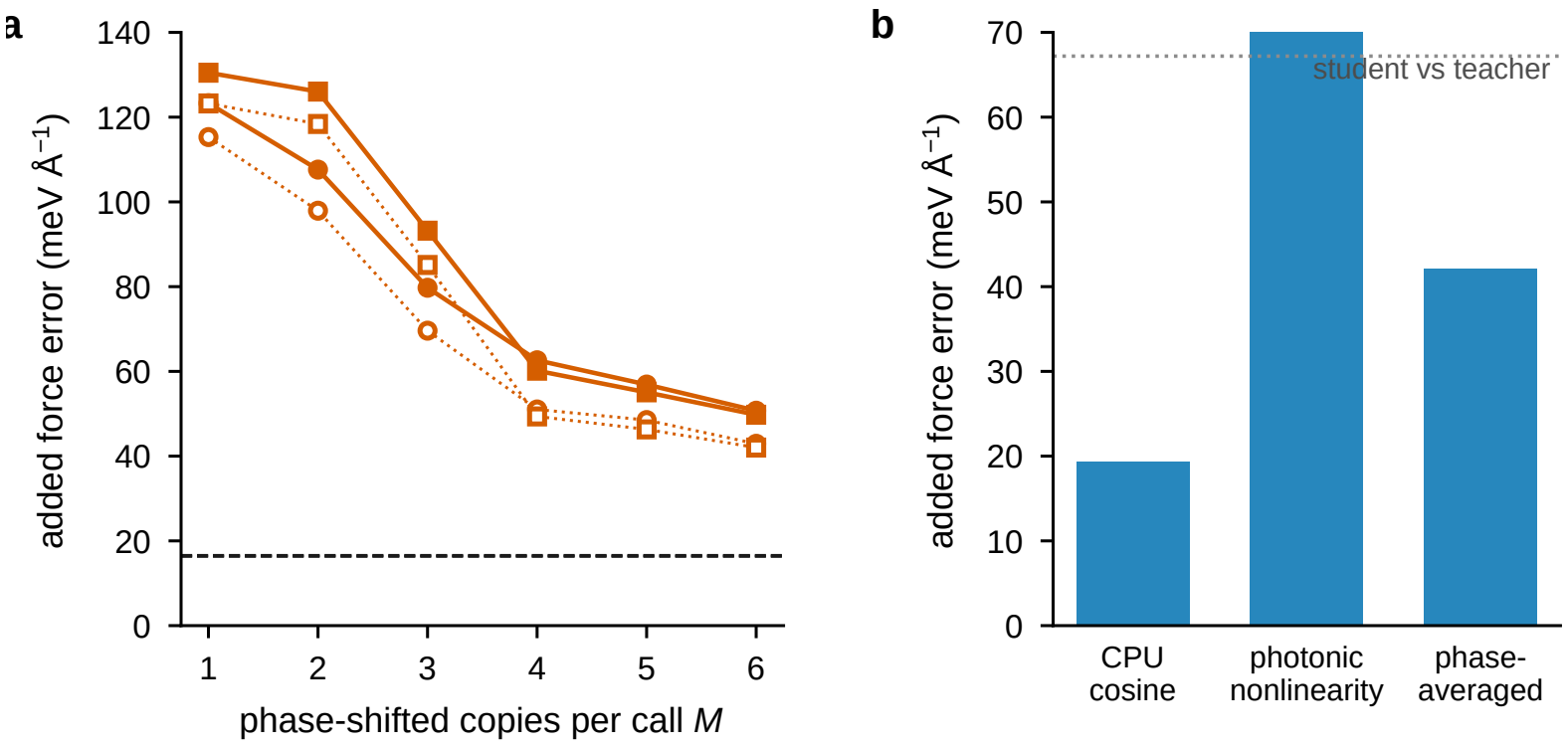


**Supplementary Fig. 3 Photonic nonlinearity.** **a**, Added force error of the one-layer cluster student (CPU projection) with the photonic nonlinearity, against the number $M$ of phase-shifted copies per call, in two sessions (circles, squares). Filled symbols, total. Open symbols, systematic part. Dashed lines, CPU cosines. **b**, Two-layer cluster student with full matrix offload: CPU cosine, photonic nonlinearity and phase-averaged photonic nonlinearity ($M = 6$). Dotted line, the student’s error against the teacher.

Fig. 4). **Thermostat time constant.** The cooling grew linearly with the time constant of FlashMD’s thermostat (Supplementary Fig. 4e): a gain of $-0.1\,\%$ changed the temperature by $-4.9$, $-11$, $-22$, $-42$ and $-77$ K at 25, 50, 100, 200 and 400 fs (about $-20$ K per 100 fs), and the photonic processor’s error mix by $-1.7 \pm 1.0$, $-3.4 \pm 2.2$, $-7.9 \pm 4.5$, $-17 \pm 8.8$ and $-25 \pm 16.4$ K. A systematic error thus acts as a constant energy drain per stride that the thermostat balances against its own coupling. A tighter thermostat reduces the bias, at the price of a stronger perturbation of the dynamics. At 25 fs, this perturbation stayed below the statistical error: exact FlashMD gave $D_{\mathrm{Li}} = (2.76 \pm 0.34) \times 10^{-6}\,\mathrm{cm^2\,s^{-1}}$ against $(2.85 \pm 0.14) \times 10^{-6}\,\mathrm{cm^2\,s^{-1}}$ at 100 fs. With the photonic processor’s error mix at 25 fs, $D_{\mathrm{Li}}$ was $(2.60 \pm 0.18) \times 10^{-6}\,\mathrm{cm^2\,s^{-1}}$ and the Li–S distribution differed from exact FlashMD by 0.0024 (half L1), less than single exact runs differ from their mean (up to 0.0034). At 25 fs, a temperature shift below 2 K requires a residual gain below 0.04 %.

**Interpretation.** FlashMD predicts the momenta, so a systematic error of its products biases the kinetic energy at every stride, and the thermostat restores it only partly. Random errors average out. The students predict forces only, BAOAB sets the kinetic temperature, and systematic force errors act on the sampled structure, which tolerates them. With a thermostat time constant of 25 fs, long-stride models that predict momenta tolerate the photonic processor’s present error mix if its gain is corrected to 0.04 %. With 100 fs, they need a residual gain of at most 0.01 % and fixed errors of about 0.1 % (linear extrapolation from $-4.9$ K at 0.25 %), achievable by tighter calibration, correction of the fixed error or training with the photonic processor’s error model.

## Supplementary Note 7: integrator

Earlier runs used the Langevin integrator of the atomic simulation environment with its centre-of-mass option, which subtracts the mean random kick and does not sample the canonical ensemble exactly. With it, the CPU reference of the electrolyte was 1.5 % too warm (609.0 and 620.8 K for all atoms and lithium at 600 K, Supplementary Fig. 5a), and on the photonic processor with full matrix offload the lithium temperature increased by a further $+15.5$ K ($+3.2$ standard deviations of CPU windows). With BAOAB, the CPU reference sampled 599.4 and 599.7 K, and the photonic processor’s lithium temperature differed from the reference by $-5.5$ K ($-0.9$ standard deviations, Supplementary Fig. 5b). We therefore reran all results with BAOAB. The interaction of the old integrator with the photonic processor’s forces was not analysed further.

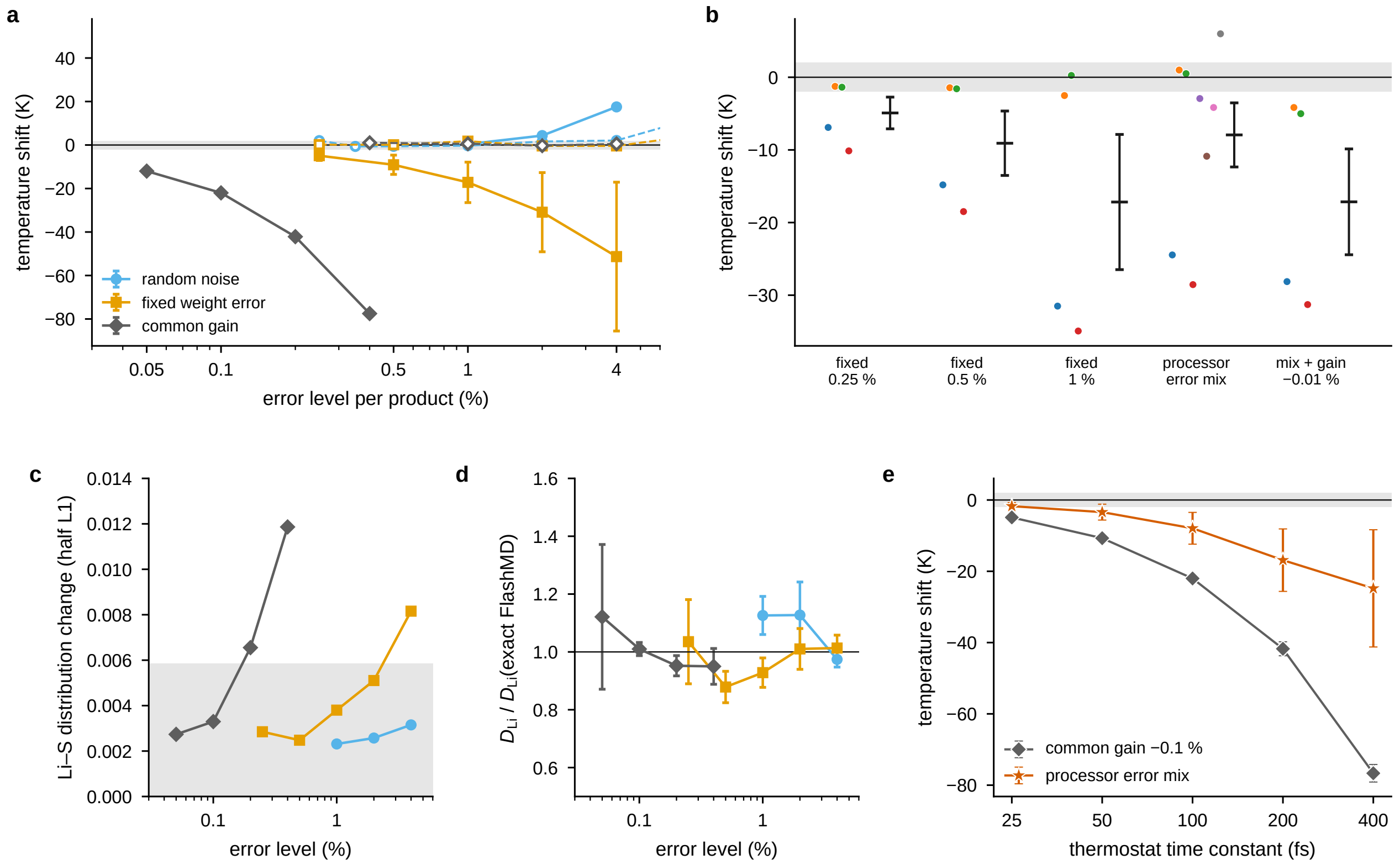


**Supplementary Fig. 4 FlashMD with emulated hardware error** ($Li_6PS_5Cl$, 600 K, 16 fs stride, changes relative to exact FlashMD). **a**, Temperature shift against the error level per product: random noise (circles), fixed weight error (squares) and common gain (diamonds, magnitude of a negative gain). Filled symbols and solid lines, FlashMD. Open symbols and dashed lines, the two-layer student under the same error models. Grey band, ±2 K. Error bars, standard error over runs. **b**, Temperature shift of each run (dots, coloured by seed, where the same seed gives the same error realization) for fixed weight errors and the photonic processor’s error mix without and with a residual gain of −0.01 %. Black, mean and standard error. **c**, Change of the Li–S distribution (half L1 distance). Grey band, range of single exact runs against their mean. **d**, Li diffusion coefficient relative to exact FlashMD. **e**, Temperature shift against the time constant of FlashMD’s thermostat for a common gain of −0.1 % (diamonds) and the photonic processor’s error mix (stars). Grey band, ±2 K.

## Supplementary Note 8: speed, energy and cost model

Step times on the photonic processor with full matrix offload: cluster 0.37 s (12 calls), electrolyte 0.51 s (24 calls), against 5.0 and 10.4 ms on one CPU core. With the power of the photonic processor under load (the photonic processor alone, without its host computer), a step used 33 and 45 J. For the one-layer cluster student with network-only offload (4 calls), a step took 71 ms and the photonic processor used 6.3 J. One CPU core needed 3.5 ms, and a fully loaded CPU node used 53 mJ per trajectory step (76 trajectories in parallel on two Xeon Platinum 8368, node energy counter), 118 times less. Because the power of the photonic processor is essentially static, energy per step is proportional to step time on today’s photonic processor.

For the two-layer students, the CPU path is our exact engine (descriptor in C, matrix products with single-threaded BLAS), which is not optimised: one core needed 10.7 and 21.9 ms per step, against 5.0 and 10.4 ms in the cost model. Slurm did not record node energy for these runs, so we multiplied the node power of the one-layer measurement (753 W with all cores busy) by the measured time per trajectory step of 76 parallel trajectories on the same node type. This gives 0.27 (cluster) and 0.69 J (electrolyte) per trajectory step, 125 and 65 times less than the photonic processor. Because the CPU path is not optimised, these are upper bounds for the CPU.

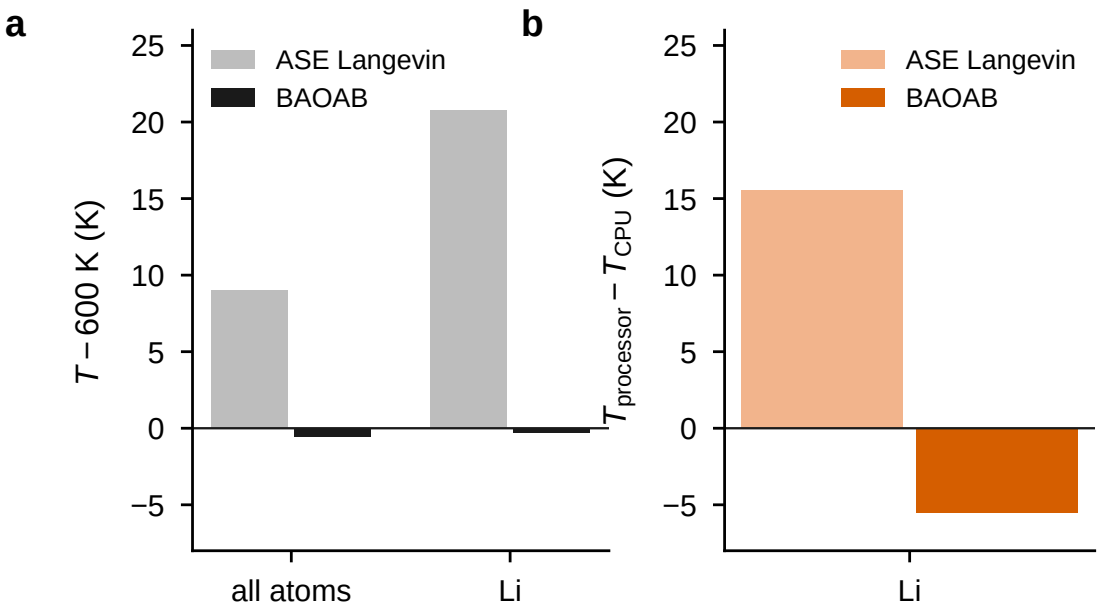


**Supplementary Fig. 5 Integrator.** **a**, Temperature of all atoms and of lithium minus the target (600 K) for the CPU reference of $Li_6PS_5Cl$ with ASE's Langevin integrator (grey) and with BAOAB (black). **b**, Lithium temperature of the run on the photonic processor (full matrix offload) minus that of CPU windows of the same length, with ASE's Langevin integrator (light) and with BAOAB (dark).

**Products of one MD step.** Supplementary Table 3 lists the products of one step on the photonic processor for full matrix offload: each element type (or the batch of umbrella windows) is one call per matrix and direction, with as many rows as atoms of that element (molecules). At the measured throughput of $0.5 \times 10^9$ MAC $s^{-1}$, the photonic computation took as long as the measured step, and the fixed time per call (Supplementary Note 1) amounted to 0.7–1.1 % of a step.

**Cost model with the cosines on the CPU.** Fig. 6 of the main text assumes a photonic processor that evaluates the whole network. For full matrix offload as run here, with six calls per element and the cosines, sines and elementwise products on the CPU (numpy, 1.4 ns per cosine and sine), the ceilings are 5.8 and 6.5 for single students and 13 and 9.5 for committees of eight, the break-even throughput at today's time per call is 48–142 GMAC $s^{-1}$, and the time per call would have to stay below 0.34 and 1.4 ms for single students and 2.6 ms for the cluster committee, above today's 0.24 ms (Supplementary Fig. 6). The cosines lower the ceilings most for committees, whose eight networks share one descriptor: per atom, their cosines and sines take 23 µs on one core, more than the descriptor (10 µs). A faster implementation of the cosines on the CPU would recover part of the difference.

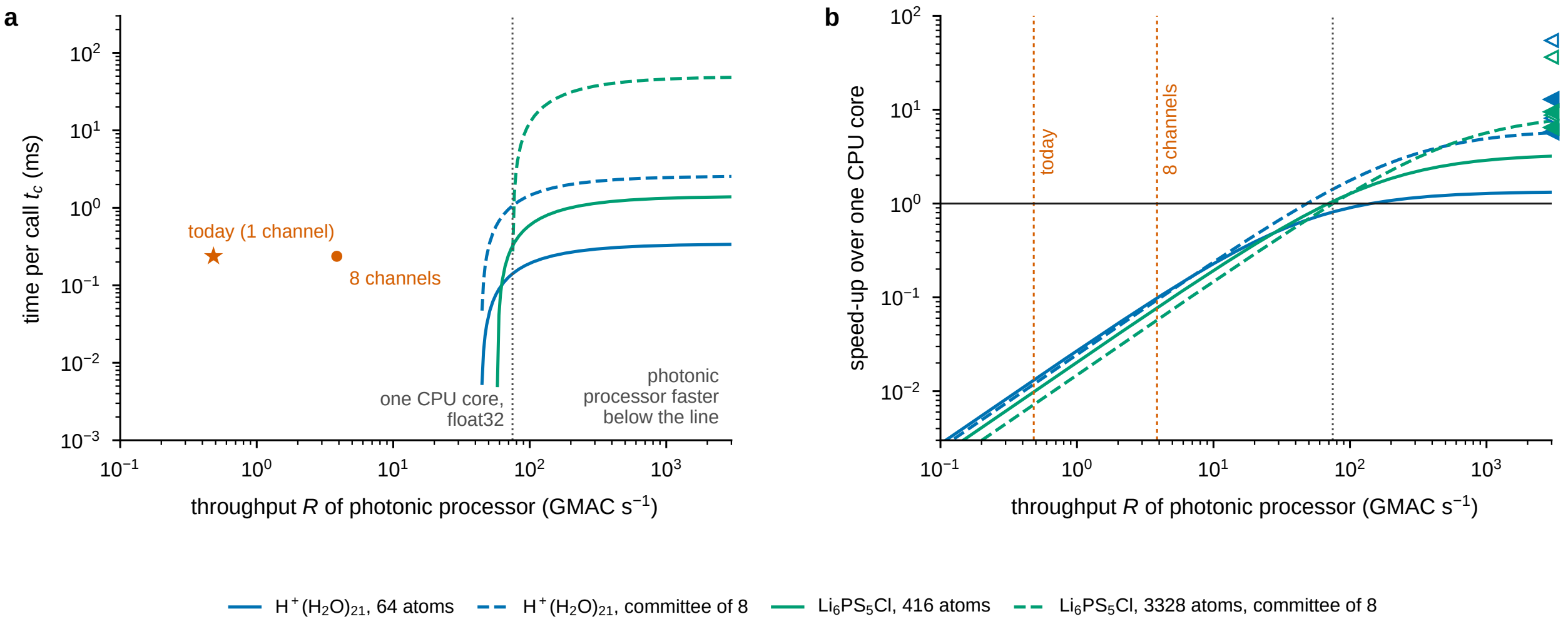


**Supplementary Fig. 6 Cost model for full matrix offload as run here** (six calls per element, cosines, sines and elementwise products on the CPU). Panels and encodings as in Fig. 6a,b of the main text. Filled triangles in **b**, ceilings of this scheme. Open triangles, the ceilings of Fig. 6 (whole network on the photonic processor).

**Supplementary Table 1 Names used in the main text and the Supplementary Information.**

| Name | Meaning |
| --- | --- |
| photonic processor | Q.ANT photonic Native Processing Unit (remote unit with one active multiply channel) |
| CPU reference | the same student evaluated in exact arithmetic (float64 or float32) on a CPU |
| teacher | foundation model the student was distilled from: MACE-OMOL-0 (cluster), MACE-MATPES-r2SCAN-0 (electrolyte), MACE-OMOL-0 fine-tuned to broken-symmetry $\omega$B97M-V/def2-TZVPD (reaction) |
| student, cosine network (one- or two-layer) | descriptor $\rightarrow$ projection $\rightarrow \cos(W_1\tilde{\mathbf{x}} + \mathbf{b}_1)$ $[\rightarrow \cos(W_2 \cdot + \mathbf{b}_2)] \rightarrow$ atomic energy |
| descriptor projection | fixed linear map (principal components, not whitened) from the descriptor to the network input, used with its transpose for the forces |
| local / global descriptor | per-atom power spectrum (cluster, electrolyte) / all 861 inverse interatomic distances of one molecule (reaction) |
| network-only offload | $W_1$, $W_1^\top$ (and $W_2$, $W_2^\top$) on the photonic processor, and descriptor, projection, cosines, repulsion and integrator on the CPU |
| full matrix offload | every dense product, including $P$ and $P^\top$, on the photonic processor, and descriptor, cosines, one elementwise product, repulsion and integrator on the CPU |
| full offload with photonic nonlinearity | as full matrix offload, with the periodic nonlinearity of the photonic processor as activation function |
| CPU cosine / photonic nonlinearity | activation computed as a cosine on the CPU / by the periodic nonlinearity of the photonic processor |
| phase-averaged photonic nonlinearity | $M$ phase-shifted copies of the photonic nonlinearity combined so that calibration-dependent harmonics cancel ($M = 6$) |
| gain correction | every product divided by the common gain of the photonic processor ($-0.31$ to $-0.39\,\%$), the mean of the gains of $W_1$ and $W_2$ measured at the start of each segment |
| short-pair split | rows of $P^\top$ and columns of $P$ that belong to atom pairs shorter than 3.0 Å (180 of 861) computed on the CPU |
| permutation averaging | a product averaged over calls with randomly permuted summation order |
| repeat averaging | a product averaged over repeated identical calls |
| input rotation | inputs and weights rotated by a random-sign Hadamard transform before the product |
| added force error | rms difference between the forces on the photonic processor (or with an emulated error) and the CPU reference on held-out frames |
| systematic / random part | repeatable part of that difference / spread between repeated evaluations |
| emulated random noise | fresh Gaussian error $\sigma\lVert\mathbf{x}\rVert\lVert\mathbf{w}_j\rVert/\sqrt{K}$ on every output of every product |
| emulated fixed weight error | a fixed random perturbation of every weight of the same scale, drawn independently for a matrix and its transpose |
| emulated fixed point | $b$-bit quantization of inputs, weights and outputs with per-row scales |
| emulated gain | a common factor $1 + g$ on every product |
| tolerance limit | level below the onset of persistent change of an MD observable beyond the spread of the CPU reference |
| energy-drift test | MD without thermostat, in which the drift of the total energy measures non-conservative forces |
| Langevin BAOAB | the thermostatted integrator used for all MD in this work |

**Supplementary Table 2 Tolerance limits and the force error they add (full matrix offload).** Added force error in $\mathrm{meV\,Å^{-1}}$.

| | $H^+(H_2O)_{21}$ | | | | $Li_6PS_5Cl$, 600 K | | | |
|---|---|---|---|---|---|---|---|---|
| | two-layer | | one-layer | | two-layer | | one-layer | |
| | level | error | level | error | level | error | level | error |
| random noise | 0.5 % | 27.6 | 0.25 % | 10.6 | 4 % | 80.1 | 1 % | 38.8 |
| fixed weight error | 1 % | 59.9 | 2 % | 81.8 | 1 % | 21.1 | 0.25 % | 12.4 |
| fixed point | 12 bits | 11.7 | 12 bits | 11.9 | 8 bits | 39.3 | 9 bits | 37.0 |
| common gain | 4 % | 44.7 | 0.4 % | 9.2 | 1 % | 12.7 | 2 % | 25.1 |
| photonic processor (measured) | | 19.6 | | | | 18.7 | | |

**Supplementary Table 3 Products of one MD step on the photonic processor** (full matrix offload, two-layer students). Weight matrices: projection $P$ ($D \times K$), first layer ($K \times h$) and second layer ($h \times h$), each forward and transposed. Computation, multiply–accumulates at the measured throughput. Step, measured step time.

| | rows per call | $D, K, h$ | calls | MAC ($10^6$) | computation (ms) | step (ms) |
|---|---|---|---|---|---|---|
| $H^+(H_2O)_{21}$ | 21, 43 | 402, 256, 1024 | 12 | 181 | 375 | 374 |
| $Li_6PS_5Cl$ (600 K) | 4, 4, 20, 24 | 1524, 512, 1024 | 24 | 245 | 507 | 507 |
| $C_{26}H_{16}$ (short-pair split) | 24 | 861, 512, 1024 | 6 | 92 | 191 | 192 |



\end{document}

%% file: numbers.tex
\defval{hw.err.tot.lo}{0.94}  %
\defval{hw.err.tot.hi}{0.98}  %
\defval{hw.err.sys.lo}{0.86}  %
\defval{hw.err.sys.hi}{0.91}  %
\defval{hw.err.rnd.lo}{0.38}  %
\defval{hw.err.rnd.hi}{0.38}  %
\defval{hw.err.tot}{1}  %
\defval{hw.err.sys}{0.9}  %
\defval{hw.err.rnd}{0.4}  %
\defval{hw.bits}{6.7}  %
\defval{hw.K.lo}{16}  %
\defval{hw.K.hi}{2048}  %
\defval{hw.N.lo}{64}  %
\defval{hw.N.hi}{1024}  %
\defval{hw.fs.K16}{0.31}  %
\defval{hw.fs.K2048}{0.03}  %
\defval{hw.bf16ratio}{6}  %
\defval{hw.gain}{\ensuremath{-}0.41}  %
\defval{hw.err.sys.ng}{0.8}  %
\defval{hw.err.sys.ng.lo}{0.80}  %
\defval{hw.err.sys.ng.hi}{0.81}  %
\defval{hw.repeats}{20}  %
\defval{hw.inputs}{64}  %
\defval{hw.gainoffset.removed}{12}  %
\defval{hw.onehot.err}{0.78}  %
\defval{hw.perm.K}{0.62}  %
\defval{hw.perm.rows}{0.99}  %
\defval{hw.perm.upload}{0.99}  %
\defval{hw.scale.lo}{\ensuremath{-}12}  %
\defval{hw.scale.hi}{4}  %
\defval{hw.scale.corr}{0.98}  %
\defval{hw.ceiling.corr}{0.98}  %
\defval{hw.outlier}{9}  %
\defval{hw.sparse.bits}{6.15}  %
\defval{hw.superpos}{0.093}  %
\defval{hw.superpos.sys}{0.080}  %
\defval{hw.level.lo}{0.076}  %
\defval{hw.level.hi}{0.081}  %
\defval{hw.drift.min}{25}  %
\defval{hw.drift.ncal}{8}  %
\defval{hw.calib.period}{190}  %
\defval{hw.shape.lo}{0.2}  %
\defval{hw.shape.hi}{1.7}  %
\defval{hw.shapeder.lo}{2}  %
\defval{hw.shapeder.hi}{8}  %
\defval{hw.fig1e.states}{8}  %
\defval{hw.tcos.nstates}{21}  %
\defval{hw.tcos.a1.mean}{1.000}  %
\defval{hw.tcos.a1.sd}{0.010}  %
\defval{hw.tcos.h3.mean}{2.6}  %
\defval{hw.tcos.h3.sd}{0.6}  %
\defval{hw.tcos.h5.mean}{2.2}  %
\defval{hw.tcos.h5.sd}{0.4}  %
\defval{hw.tcos.h7.mean}{0.9}  %
\defval{hw.tcos.h7.sd}{0.3}  %
\defval{hw.tcos.noise}{1.6}  %
\defval{hw.call.lo}{0.25}  %
\defval{hw.call.hi}{1.0}  %
\defval{hw.call.sent}{0.55}  %
\defval{hw.R}{0.5}  %
\defval{hw.R.n1024}{0.49}  %
\defval{hw.tc}{0.24}  %
\defval{hw.t1row}{0.14}  %
\defval{hw.up}{0.08}  %
\defval{hw.up.cpu}{0.10}  %
\defval{hw.down}{0.08}  %
\defval{hw.down.cpu}{0.11}  %
\defval{hw.switch.lo}{23}  %
\defval{hw.switch.hi}{25}  %
\defval{hw.calib.lo}{0.4}  %
\defval{hw.calib.hi}{0.7}  %
\defval{hw.P.idle}{87}  %
\defval{hw.P.load}{89}  %
\defval{hw.P.lo}{86}  %
\defval{hw.P.hi}{89}  %
\defval{emu.gain}{\ensuremath{-}0.41}  %
\defval{emu.sys}{0.80}  %
\defval{emu.rnd}{0.38}  %
\defval{emu.agree.lo}{0.99}  %
\defval{emu.agree.hi}{1.04}  %
\defval{emu.agree.n}{139}  %
\defval{emu.agree.frac}{94}  %
\defval{emu.sparse}{1.4}  %
\defval{emu.perm}{0.23}  %
\defval{st.cl.A}{16.2}  %
\defval{st.cl.A.sys}{12.9}  %
\defval{st.cl.A.rnd}{9.8}  %
\defval{st.cl.H}{19.6}  %
\defval{st.cl.H.sys}{15.6}  %
\defval{st.cl.H.rnd}{11.9}  %
\defval{st.clp.A}{12.0}  %
\defval{st.clp.A.sys}{10.1}  %
\defval{st.clp.A.rnd}{6.5}  %
\defval{st.clp.Hraw}{17.9}  %
\defval{st.clp.Hraw.sys}{15.7}  %
\defval{st.clp.Hraw.rnd}{8.5}  %
\defval{st.clp.H}{16.7}  %
\defval{st.clp.H.sys}{14.4}  %
\defval{st.clp.H.rnd}{8.5}  %
\defval{st.ar.A}{8.6}  %
\defval{st.ar.A.sys}{6.9}  %
\defval{st.ar.A.rnd}{5.1}  %
\defval{st.ar.H}{18.7}  %
\defval{st.ar.H.sys}{15.2}  %
\defval{st.ar.H.rnd}{10.8}  %
\defval{st.ar.Hraw}{19.6}  %
\defval{st.ar.Hraw.sys}{16.4}  %
\defval{st.ar.Hraw.rnd}{10.7}  %
\defval{st.cl1L.A}{24.2}  %
\defval{st.cl1L.A.sys}{22.5}  %
\defval{st.cl1L.A.rnd}{8.8}  %
\defval{st.cl1L.H}{27.6}  %
\defval{st.cl1L.H.sys}{24.5}  %
\defval{st.cl1L.H.rnd}{12.8}  %
\defval{st.clw.A}{16.1}  %
\defval{st.clw.A.sys}{14.0}  %
\defval{st.clw.A.rnd}{7.8}  %
\defval{st.clw.H}{100.1}  %
\defval{st.clw.H.sys}{80.5}  %
\defval{st.clw.H.rnd}{59.5}  %
\defval{st.pc2L.cpu}{19.4}  %
\defval{st.pc2L.cpu.sys}{15.2}  %
\defval{st.pc2L.cpu.rnd}{12.0}  %
\defval{st.pc2L.B}{93.3}  %
\defval{st.pc2L.B.sys}{81.8}  %
\defval{st.pc2L.B.rnd}{44.9}  %
\defval{st.pc2L.B6}{42.0}  %
\defval{st.pc2L.B6.sys}{7.9}  %
\defval{st.pc2L.B6.rnd}{41.3}  %
\defval{st.cl.student}{53.4}  %
\defval{st.cl.nframes}{101}  %
\defval{st.cl.Frel}{6.5}  %
\defval{st.ar.student}{27.2}  %
\defval{st.ar.nframes}{50}  %
\defval{st.ar.Frel}{4.5}  %
\defval{st.cl1L.student}{69.3}  %
\defval{st.cl1L.nframes}{101}  %
\defval{st.cl1L.Frel}{8.4}  %
\defval{st.clw.student}{62.9}  %
\defval{st.clw.nframes}{101}  %
\defval{st.clw.Frel}{7.7}  %
\defval{st.ar1L.student}{31.6}  %
\defval{st.whiten.ratio}{6}  %
\defval{st.pca.ratio.lo}{1.1}  %
\defval{st.pca.ratio.hi}{1.2}  %
\defval{st.cl.quad}{7}  %
\defval{st.ar.quad}{21}  %
\defval{st.re.nframes}{1000}  %
\defval{st.re.student}{22.7}  %
\defval{st.re.A}{20.0}  %
\defval{st.re.A.sys}{16.1}  %
\defval{st.re.A.rnd}{11.9}  %
\defval{st.re.H}{62.0}  %
\defval{st.re.H.sys}{52.8}  %
\defval{st.re.H.rnd}{32.5}  %
\defval{st.re1L.student}{32.9}  %
\defval{st.re.H.ratio}{2.7}  %
\defval{st.mit.full}{58.7}  %
\defval{st.mit.full.sys}{49.2}  %
\defval{st.mit.full.rnd}{32.1}  %
\defval{st.mit.pt26}{31.2}  %
\defval{st.mit.pt26.sys}{26.1}  %
\defval{st.mit.pt26.rnd}{17.1}  %
\defval{st.mit.both26}{29.5}  %
\defval{st.mit.both26.sys}{24.4}  %
\defval{st.mit.both26.rnd}{16.6}  %
\defval{st.mit.split}{25.8}  %
\defval{st.mit.split.sys}{20.9}  %
\defval{st.mit.split.rnd}{15.2}  %
\defval{st.mit.rot}{26.7}  %
\defval{st.mit.rot.sys}{21.8}  %
\defval{st.mit.rot.rnd}{15.3}  %
\defval{st.mit.perm}{49.3}  %
\defval{st.mit.perm.sys}{44.4}  %
\defval{st.mit.perm.rnd}{21.3}  %
\defval{st.mit.repeat}{54.8}  %
\defval{st.mit.repeat.sys}{49.5}  %
\defval{st.mit.repeat.rnd}{23.5}  %
\defval{st.mit.host}{20.1}  %
\defval{st.mit.host.sys}{16.2}  %
\defval{st.mit.host.rnd}{11.8}  %
\defval{st.pc1L.s1.A}{16.4}  %
\defval{st.pc1L.s1.A.sys}{14.4}  %
\defval{st.pc1L.s1.A.rnd}{7.7}  %
\defval{st.pc1L.s1.B}{123.3}  %
\defval{st.pc1L.s1.B.sys}{113.2}  %
\defval{st.pc1L.s1.B.rnd}{48.8}  %
\defval{st.pc1L.s1.B6}{50.7}  %
\defval{st.pc1L.s1.B6.sys}{40.7}  %
\defval{st.pc1L.s1.B6.rnd}{30.2}  %
\defval{st.pc1L.s2.A}{16.6}  %
\defval{st.pc1L.s2.A.sys}{14.7}  %
\defval{st.pc1L.s2.A.rnd}{7.7}  %
\defval{st.pc1L.s2.B}{130.5}  %
\defval{st.pc1L.s2.B.sys}{121.4}  %
\defval{st.pc1L.s2.B.rnd}{47.9}  %
\defval{st.pc1L.s2.B6}{49.8}  %
\defval{st.pc1L.s2.B6.sys}{39.9}  %
\defval{st.pc1L.s2.B6.rnd}{29.8}  %
\defval{st.pc1L.B.lo}{123}  %
\defval{st.pc1L.B.hi}{130}  %
\defval{st.pc1L.B6.lo}{50}  %
\defval{st.pc1L.B6.hi}{51}  %
\defval{re.gainbias.max}{152}  %
\defval{re.nogc.shift}{52}  %
\defval{re.gc.bias.lo}{17}  %
\defval{re.gc.bias.hi}{43}  %
\defval{re.gc.shift}{29}  %
\defval{st.sess.maxdiff}{6}  %
\defval{drv.b1.corr}{0.98}  %
\defval{drv.F.maxdiff}{3}  %
\defval{drv.n}{7}  %
\defval{drv.slow.lo}{1.2}  %
\defval{drv.slow.hi}{1.5}  %
\defval{amp.prev.A}{12.0}  %
\defval{amp.prev.H}{16.7}  %
\defval{amp.prev.stu}{67.2}  %
\defval{amp.new.A}{16.2}  %
\defval{amp.new.H}{19.6}  %
\defval{amp.new.stu}{53.4}  %
\defval{amp.prev.emu}{30}  %
\defval{amp.new.emu}{50}  %
\defval{amp.w}{1.6}  %
\defval{runs.hours}{239}  %
\defval{runs.calls}{22.5}  %
\defval{runs.counted.calls}{9.2}  %
\defval{runs.faults}{0}  %
\defval{runs.cl.calls}{12}  %
\defval{runs.cl.ps}{28}  %
\defval{runs.cl.steps.max}{57502}  %
\defval{runs.cl.h}{8}  %
\defval{runs.ar600.calls}{24}  %
\defval{runs.ar600.ps}{37}  %
\defval{runs.ar600.steps.max}{36611}  %
\defval{runs.ar600.h}{8}  %
\defval{runs.ar900.calls}{24}  %
\defval{runs.ar900.ps}{37}  %
\defval{runs.ar900.steps.max}{36611}  %
\defval{runs.ar900.h}{8}  %
\defval{runs.steps.max}{5.8}  %
\defval{runs.cl.ms}{0.37}  %
\defval{runs.ar600.ms}{0.51}  %
\defval{runs.re.ms}{0.19}  %
\defval{runs.re.calls}{6}  %
\defval{runs.re.nmol}{24}  %
\defval{runs.re.h}{2.4}  %
\defval{runs.cl1L.ms}{71}  %
\defval{runs.cl1L.calls}{4}  %
\defval{runs.gain.lo}{\ensuremath{-}0.39}  %
\defval{runs.gain.hi}{\ensuremath{-}0.31}  %
\defval{runs.gain.n}{258}  %
\defval{runs.gain.se}{0.02}  %
\defval{runs.gain.sdmat}{0.03}  %
\defval{cl.nruns}{4}  %
\defval{cl.dOO}{0.008}  %
\defval{cl.dOO.null}{0.009}  %
\defval{cl.dOO.p}{0.62}  %
\defval{cl.hops.npu}{1.24}  %
\defval{cl.hops.npu.se}{0.12}  %
\defval{cl.hops.cpu}{1.19}  %
\defval{cl.hops.cpu.se}{0.05}  %
\defval{cl.hops.tea}{1.12}  %
\defval{cl.hops.tea.se}{0.08}  %
\defval{cl.nOO.npu}{2.68}  %
\defval{cl.nOO.cpu}{2.71}  %
\defval{cl.nOO.tea}{2.78}  %
\defval{cl.dOO.cpu.tea}{0.008}  %
\defval{cl.dT}{+1.2}  %
\defval{cl.dT.se}{1.0}  %
\defval{cl.T.cpu}{297.6}  %
\defval{cl.T.tea}{296.8}  %
\defval{cl.nOO.p}{0.40}  %
\defval{cl.T.p}{0.24}  %
\defval{cl.hops.p}{0.79}  %
\defval{cl.nOO.run.lo}{2.60}  %
\defval{cl.nOO.run.hi}{2.77}  %
\defval{cl.blocks.cpu}{128}  %
\defval{cl.ncpu}{16}  %
\defval{cl.ntea}{8}  %
\defval{cl.win.nblk}{4}  %
\defval{cl.win.ps}{24}  %
\defval{cl.dT.H}{+1.6}  %
\defval{cl.dT.H.se}{1.4}  %
\defval{cl.dT.O}{+0.7}  %
\defval{cl.dT.O.se}{0.8}  %
\defval{cl.zundel.cpu}{0.084}  %
\defval{cl.zundel.tea}{0.084}  %
\defval{cl.zundel.npu}{0.082}  %
\defval{cl.rrel.tea}{0.80}  %
\defval{cl.rrel.npu}{0.65}  %
\defval{cl.rrel.npu.se}{0.07}  %
\defval{cl.rrel.cpu}{0.78}  %
\defval{cl.rrel.p}{0.001}  %
\defval{cl.rrel.pbonf}{0.01}  %
\defval{cl.rrel.nlow}{two}  %
\defval{cl.rrel.p25}{0.61}  %
\defval{cl.delta.npu}{0.320}  %
\defval{cl.delta.cpu}{0.320}  %
\defval{cl.sigT.npu}{30.3}  %
\defval{cl.sigT.cpu}{30.4}  %
\defval{cl.dOH}{0.0056}  %
\defval{cl.dOH.p}{0.62}  %
\defval{cl.rrel.runs}{0.56, 0.57, 0.84 and 0.64}  %
\defval{cl.nobs}{nine}  %
\defval{cl.Tseg.sd}{9.0}  %
\defval{cl.Tseg.n}{130}  %
\defval{cl.Tslope.max}{0.19}  %
\defval{hop.zundel.tea}{0.083}  %
\defval{hop.zundel.prev}{0.103}  %
\defval{hop.dF.prev}{7}  %
\defval{hop.ratio.pred.prev}{1.33}  %
\defval{hop.dF.prev.kT}{0.3}  %
\defval{hop.zundel.cpu}{0.084}  %
\defval{hop.dF.cpu}{1}  %
\defval{hop.ratio.pred.cpu}{1.03}  %
\defval{hop.dF.cpu.kT}{0.0}  %
\defval{hop.F.sharedH.lo}{87}  %
\defval{hop.F.sharedH.hi}{99}  %
\defval{hop.F.all}{67}  %
\defval{hop.prev.cpu}{1.51}  %
\defval{hop.prev.npu}{1.51}  %
\defval{hop.al.lo}{1.28}  %
\defval{hop.al.hi}{1.33}  %
\defval{hop.tests.lo}{1.26}  %
\defval{hop.tests.hi}{1.42}  %
\defval{hop.seed.lo}{1.09}  %
\defval{hop.seed.hi}{1.26}  %
\defval{hop.nmd}{8}  %
\defval{hop.sel.top}{10}  %
\defval{hop.sel.sharing}{six}  %
\defval{hop.sel.random}{two}  %
\defval{hop.sel.delta}{0.1}  %
\defval{hop.sel.ncom}{six}  %
\defval{hop.ntraj}{32}  %
\defval{hop.nlab}{576}  %
\defval{cl1L.hops}{1.23}  %
\defval{cl1L.nOO}{2.93}  %
\defval{faults.failed}{three}  %
\defval{faults.nonfinite}{one}  %
\defval{ar600.s1.ps}{31.6}  %
\defval{ar600.s1.nwin}{24}  %
\defval{ar600.s1.T.d}{\ensuremath{-}2.2}  %
\defval{ar600.s1.T.z}{\ensuremath{-}0.5}  %
\defval{ar600.s1.T_Li.d}{\ensuremath{-}5.5}  %
\defval{ar600.s1.T_Li.z}{\ensuremath{-}0.9}  %
\defval{ar600.s1.T_PSCl.d}{\ensuremath{-}4.2}  %
\defval{ar600.s1.T_PSCl.z}{\ensuremath{-}0.8}  %
\defval{ar600.s1.D_Li.d}{\ensuremath{-}0.09}  %
\defval{ar600.s1.D_Li.z}{\ensuremath{-}0.6}  %
\defval{ar600.s1.dRDF.d}{\ensuremath{-}0.00}  %
\defval{ar600.s1.dRDF.z}{\ensuremath{-}1.5}  %
\defval{ar600.s1.dRDF.frac}{88}  %
\defval{ar600.s2.ps}{32.6}  %
\defval{ar600.s2.nwin}{16}  %
\defval{ar600.s2.T.d}{+1.5}  %
\defval{ar600.s2.T.z}{+0.4}  %
\defval{ar600.s2.T_Li.d}{\ensuremath{-}3.1}  %
\defval{ar600.s2.T_Li.z}{\ensuremath{-}0.5}  %
\defval{ar600.s2.T_PSCl.d}{+4.8}  %
\defval{ar600.s2.T_PSCl.z}{+0.9}  %
\defval{ar600.s2.D_Li.d}{+0.05}  %
\defval{ar600.s2.D_Li.z}{+0.4}  %
\defval{ar600.s2.dRDF.d}{\ensuremath{-}0.00}  %
\defval{ar600.s2.dRDF.z}{\ensuremath{-}1.1}  %
\defval{ar600.s2.dRDF.frac}{88}  %
\defval{ar600.T.cpu}{599.4}  %
\defval{ar600.T.tea}{599.7}  %
\defval{ar600.D.cpu}{3.0}  %
\defval{ar600.D.cpu.se}{0.1}  %
\defval{ar600.D.tea}{3.2}  %
\defval{ar600.D.tea.se}{0.2}  %
\defval{ar600.dRDF.cpu.tea}{0.003}  %
\defval{ar600.dRDF.runs.lo}{0.004}  %
\defval{ar600.dRDF.runs.hi}{0.006}  %
\defval{ar600.D.win}{6.7}  %
\defval{ar600.D.fit2}{3.0}  %
\defval{ar600.D.fit16}{1.7}  %
\defval{ar900.s1.ps}{31.6}  %
\defval{ar900.s1.nwin}{24}  %
\defval{ar900.s1.T.d}{\ensuremath{-}2.9}  %
\defval{ar900.s1.T.z}{\ensuremath{-}0.5}  %
\defval{ar900.s1.T_Li.d}{+3.0}  %
\defval{ar900.s1.T_Li.z}{+0.3}  %
\defval{ar900.s1.T_PSCl.d}{\ensuremath{-}6.1}  %
\defval{ar900.s1.T_PSCl.z}{\ensuremath{-}1.0}  %
\defval{ar900.s1.D_Li.d}{+0.02}  %
\defval{ar900.s1.D_Li.z}{+0.0}  %
\defval{ar900.s1.dRDF.d}{\ensuremath{-}0.00}  %
\defval{ar900.s1.dRDF.z}{\ensuremath{-}0.3}  %
\defval{ar900.s1.dRDF.frac}{71}  %
\defval{ar900.s2.ps}{31.5}  %
\defval{ar900.s2.nwin}{24}  %
\defval{ar900.s2.T.d}{+4.2}  %
\defval{ar900.s2.T.z}{+0.8}  %
\defval{ar900.s2.T_Li.d}{+4.3}  %
\defval{ar900.s2.T_Li.z}{+0.5}  %
\defval{ar900.s2.T_PSCl.d}{\ensuremath{-}1.5}  %
\defval{ar900.s2.T_PSCl.z}{\ensuremath{-}0.2}  %
\defval{ar900.s2.D_Li.d}{+0.01}  %
\defval{ar900.s2.D_Li.z}{+0.0}  %
\defval{ar900.s2.dRDF.d}{+0.00}  %
\defval{ar900.s2.dRDF.z}{+0.0}  %
\defval{ar900.s2.dRDF.frac}{67}  %
\defval{ar900.T.cpu}{899.7}  %
\defval{ar900.T.tea}{899.6}  %
\defval{ar900.D.cpu}{9.8}  %
\defval{ar900.D.cpu.se}{0.7}  %
\defval{ar900.D.tea}{9.8}  %
\defval{ar900.D.tea.se}{0.9}  %
\defval{ar900.dRDF.cpu.tea}{0.003}  %
\defval{ar900.dRDF.runs.lo}{0.004}  %
\defval{ar900.dRDF.runs.hi}{0.006}  %
\defval{ar900.D.win}{14.1}  %
\defval{ar900.D.fit2}{9.8}  %
\defval{ar900.D.fit16}{8.8}  %
\defval{ar.win.fit.hi}{16}  %
\defval{ar.full.fit.hi}{48}  %
\defval{ar.zmax}{1.0}  %
\defval{ar.zmax.key}{ar900.s1.T_PSCl}  %
\defval{re.md.tors.rms}{12}  %
\defval{re.md.tors.max}{20}  %
\defval{re.md.tors.z}{1.6}  %
\defval{re.md.ring.rms}{1.5}  %
\defval{re.md.ring.max}{4}  %
\defval{re.md.ring.z}{0.5}  %
\defval{re.nogc.tors.rms}{4.1}  %
\defval{re.nogc.tors.max}{11}  %
\defval{re.nogc.tors.z}{0.1}  %
\defval{re.nogc.ring.rms}{18}  %
\defval{re.nogc.ring.max}{51}  %
\defval{re.nogc.ring.z}{2.4}  %
\defval{re.gc.tors.rms}{8.3}  %
\defval{re.gc.tors.max}{14}  %
\defval{re.gc.tors.z}{0.2}  %
\defval{re.gc.ring.rms}{8.0}  %
\defval{re.gc.ring.max}{26}  %
\defval{re.gc.ring.z}{0.7}  %
\defval{re.tea.tors.rms}{7.8}  %
\defval{re.tea.tors.max}{24}  %
\defval{re.tea.tors.z}{0.6}  %
\defval{re.tea.ring.rms}{5.7}  %
\defval{re.tea.ring.max}{9}  %
\defval{re.tea.ring.z}{2.1}  %
\defval{re.tors.spread.teacher}{304}  %
\defval{re.nseeds.teacher}{eight}  %
\defval{re.tors.spread.cpu}{152}  %
\defval{re.nseeds.cpu}{nine}  %
\defval{re.nseeds.npu}{nine}  %
\defval{re.md.tors.psign}{0.004}  %
\defval{re.md.tors.nsame}{nine}  %
\defval{re.dT.split}{+1.4}  %
\defval{re.dT.split.se}{0.1}  %
\defval{re.dT.full}{+9.7}  %
\defval{re.dT.full.se}{1.2}  %
\defval{re.dT.n1}{+2.7}  %
\defval{re.dT.n1.se}{1.7}  %
\defval{re.dT.w1}{+1.5}  %
\defval{re.dT.w1.se}{1.8}  %
\defval{re.dT.b9}{+0.4}  %
\defval{re.dT.b9.se}{1.9}  %
\defval{re.us.ps}{15}  %
\defval{re.us.nwin}{24}  %
\defval{re.us.ntors}{13}  %
\defval{nve.full}{11.9}  %
\defval{nve.full.se}{0.8}  %
\defval{nve.host}{0.9}  %
\defval{nve.host.se}{0.1}  %
\defval{nve.split}{1.4}  %
\defval{nve.split.se}{0.2}  %
\defval{nve.n1}{3.5}  %
\defval{nve.n1.se}{0.3}  %
\defval{nve.w1}{5.6}  %
\defval{nve.w1.se}{0.8}  %
\defval{nve.b9}{2.6}  %
\defval{nve.b9.se}{0.3}  %
\defval{nve.nmol}{24}  %
\defval{nve.ps}{1.4}  %
\defval{nve.n1.F}{61}  %
\defval{nve.w1.F}{56}  %
\defval{nve.b9.F}{46}  %
\defval{nve.ratio.lo}{1.7}  %
\defval{nve.ratio.hi}{3.3}  %
\defval{nve.loc.max}{1.2}  %
\defval{nve.loc.n}{6}  %
\defval{tol.cl.nruns.cpu}{16}  %
\defval{tol.cl.bits.level}{12}  %
\defval{tol.cl.bits.F}{11.7}  %
\defval{tol.cl.gain.level}{4}  %
\defval{tol.cl.gain.F}{44.7}  %
\defval{tol.cl.noise.level}{0.5}  %
\defval{tol.cl.noise.F}{27.6}  %
\defval{tol.cl.weights.level}{1}  %
\defval{tol.cl.weights.F}{59.9}  %
\defval{tol.ar.nruns.cpu}{8}  %
\defval{tol.ar.bits.level}{8}  %
\defval{tol.ar.bits.F}{39.3}  %
\defval{tol.ar.gain.level}{1}  %
\defval{tol.ar.gain.F}{12.7}  %
\defval{tol.ar.noise.level}{4}  %
\defval{tol.ar.noise.F}{80.1}  %
\defval{tol.ar.weights.level}{1}  %
\defval{tol.ar.weights.F}{21.1}  %
\defval{tol.cl1L.nruns.cpu}{8}  %
\defval{tol.cl1L.bits.level}{12}  %
\defval{tol.cl1L.bits.F}{11.9}  %
\defval{tol.cl1L.gain.level}{0.4}  %
\defval{tol.cl1L.gain.F}{9.2}  %
\defval{tol.cl1L.noise.level}{0.25}  %
\defval{tol.cl1L.noise.F}{10.6}  %
\defval{tol.cl1L.weights.level}{2}  %
\defval{tol.cl1L.weights.F}{81.8}  %
\defval{tol.ar1L.nruns.cpu}{8}  %
\defval{tol.ar1L.bits.level}{9}  %
\defval{tol.ar1L.bits.F}{37.0}  %
\defval{tol.ar1L.gain.level}{2}  %
\defval{tol.ar1L.gain.F}{25.1}  %
\defval{tol.ar1L.noise.level}{1}  %
\defval{tol.ar1L.noise.F}{38.8}  %
\defval{tol.ar1L.weights.level}{0.25}  %
\defval{tol.ar1L.weights.F}{12.4}  %
\defval{tol.F.lo}{12}  %
\defval{tol.F.hi}{80}  %
\defval{tol.noise.ratio.lo}{1.3}  %
\defval{tol.noise.ratio.hi}{10}  %
\defval{tol.sys.lo}{1}  %
\defval{tol.sys.hi}{1}  %
\defval{tol.sys.rng}{1}  %
\defval{tol.rnd.lo}{0.5}  %
\defval{tol.rnd.hi}{4}  %
\defval{tol.rnd.rng}{0.5--4}  %
\defval{tol.gain.lo}{1}  %
\defval{tol.gain.hi}{4}  %
\defval{tol.gain.rng}{1--4}  %
\defval{tol.bits.lo}{8}  %
\defval{tol.bits.hi}{12}  %
\defval{tol.bits.rng}{8--12}  %
\defval{fm.T.exact}{598.3}  %
\defval{fm.T.tea}{599.7}  %
\defval{fm.n.exact}{8}  %
\defval{fm.D.exact}{2.85}  %
\defval{fm.D.tea}{3.24}  %
\defval{fm.D.rel}{\ensuremath{-}12}  %
\defval{fm.dRDF.tea}{0.008}  %
\defval{fm.dRDF.runs}{0.004}  %
\defval{fm.n1.dT}{+0.4}  %
\defval{fm.n1.se}{1}  %
\defval{fm.n1.n}{4}  %
\defval{fm.n2.dT}{+4.3}  %
\defval{fm.n2.se}{0}  %
\defval{fm.n2.n}{4}  %
\defval{fm.n4.dT}{+18}  %
\defval{fm.n4.se}{1}  %
\defval{fm.n4.n}{4}  %
\defval{fm.w025.dT}{\ensuremath{-}4.9}  %
\defval{fm.w025.se}{2}  %
\defval{fm.w025.n}{4}  %
\defval{fm.w05.dT}{\ensuremath{-}9.1}  %
\defval{fm.w05.se}{4}  %
\defval{fm.w05.n}{4}  %
\defval{fm.w1.dT}{\ensuremath{-}17}  %
\defval{fm.w1.se}{9}  %
\defval{fm.w1.n}{4}  %
\defval{fm.w2.dT}{\ensuremath{-}31}  %
\defval{fm.w2.se}{18}  %
\defval{fm.w2.n}{4}  %
\defval{fm.w4.dT}{\ensuremath{-}51}  %
\defval{fm.w4.se}{34}  %
\defval{fm.w4.n}{4}  %
\defval{fm.g005.dT}{\ensuremath{-}12}  %
\defval{fm.g005.se}{1}  %
\defval{fm.g005.n}{4}  %
\defval{fm.g01.dT}{\ensuremath{-}22}  %
\defval{fm.g01.se}{1}  %
\defval{fm.g01.n}{4}  %
\defval{fm.g02.dT}{\ensuremath{-}42}  %
\defval{fm.g02.se}{1}  %
\defval{fm.g02.n}{4}  %
\defval{fm.g04.dT}{\ensuremath{-}78}  %
\defval{fm.g04.se}{1}  %
\defval{fm.g04.n}{4}  %
\defval{fm.mix.dT}{\ensuremath{-}7.9}  %
\defval{fm.mix.se}{4}  %
\defval{fm.mix.n}{8}  %
\defval{fm.mixg.dT}{\ensuremath{-}17}  %
\defval{fm.mixg.se}{7}  %
\defval{fm.mixg.n}{4}  %
\defval{fm.mix.min1}{\ensuremath{-}29}  %
\defval{fm.mix.min2}{\ensuremath{-}24}  %
\defval{fm.mix.rest}{11}  %
\defval{fm.slope}{19}  %
\defval{fm.target}{2}  %
\defval{fm.req.gain}{0.01}  %
\defval{fm.req.w}{0.1}  %
\defval{fm.nmat}{72}  %
\defval{fm.nw}{47.6}  %
\defval{fm.stu.n1.dT}{\ensuremath{-}0.3}  %
\defval{fm.stu.n2.dT}{+1.6}  %
\defval{fm.stu.n4.dT}{+2.1}  %
\defval{fm.stu.w1.dT}{+1.8}  %
\defval{fm.stu.w2.dT}{\ensuremath{-}0.4}  %
\defval{fm.stu.w4.dT}{\ensuremath{-}0.4}  %
\defval{fm.stu.g04.dT}{+1.0}  %
\defval{fm.stu.sys.max}{1.8}  %
\defval{fm.tau25.g01.dT}{\ensuremath{-}4.9}  %
\defval{fm.tau25.g01.se}{0.4}  %
\defval{fm.tau25.mix.dT}{\ensuremath{-}1.7}  %
\defval{fm.tau25.mix.se}{1.0}  %
\defval{fm.tau25.D}{2.76}  %
\defval{fm.tau25.D.se}{0.34}  %
\defval{fm.tau25.mix.D}{2.60}  %
\defval{fm.tau25.mix.D.se}{0.18}  %
\defval{fm.tau25.mix.dRDF}{0.0024}  %
\defval{fm.tau25.dRDF.runs}{0.0034}  %
\defval{fm.req.gain25}{0.04}  %
\defval{fm.tau50.g01.dT}{\ensuremath{-}11}  %
\defval{fm.tau50.g01.se}{1.1}  %
\defval{fm.tau50.mix.dT}{\ensuremath{-}3.4}  %
\defval{fm.tau50.mix.se}{2.2}  %
\defval{fm.tau50.D}{2.83}  %
\defval{fm.tau50.D.se}{0.28}  %
\defval{fm.tau100.g01.dT}{\ensuremath{-}22}  %
\defval{fm.tau100.g01.se}{1.1}  %
\defval{fm.tau100.mix.dT}{\ensuremath{-}7.9}  %
\defval{fm.tau100.mix.se}{4.5}  %
\defval{fm.tau100.D}{2.85}  %
\defval{fm.tau100.D.se}{0.14}  %
\defval{fm.tau200.g01.dT}{\ensuremath{-}42}  %
\defval{fm.tau200.g01.se}{2.0}  %
\defval{fm.tau200.mix.dT}{\ensuremath{-}17}  %
\defval{fm.tau200.mix.se}{8.8}  %
\defval{fm.tau200.D}{2.94}  %
\defval{fm.tau200.D.se}{0.28}  %
\defval{fm.tau400.g01.dT}{\ensuremath{-}77}  %
\defval{fm.tau400.g01.se}{2.5}  %
\defval{fm.tau400.mix.dT}{\ensuremath{-}25}  %
\defval{fm.tau400.mix.se}{16.4}  %
\defval{fm.tau400.D}{2.22}  %
\defval{fm.tau400.D.se}{0.10}  %
\defval{fm.tau.slope}{\ensuremath{-}20}  %
\defval{pcmd.1L.dT}{+4.3}  %
\defval{pcmd.1L.dT.se}{1.3}  %
\defval{pcmd.1L.dOO}{0.012}  %
\defval{pcmd.1L.dOO.p}{0.19}  %
\defval{pcmd.1L.nOO.npu}{2.77}  %
\defval{pcmd.1L.nOO.cpu}{2.70}  %
\defval{pcmd.1L.ncpu}{16}  %
\defval{pcmd.1L.nblk}{11}  %
\defval{pcmd.1L.blk}{6}  %
\defval{pcmd.1L.nOO.p}{0.06}  %
\defval{pcmd.1L.hops.npu}{1.50}  %
\defval{pcmd.1L.hops.cpu}{1.27}  %
\defval{pcmd.1L.hops.p}{0.27}  %
\defval{pcmd.1L.dT.H}{+7.3}  %
\defval{pcmd.1L.dT.O}{\ensuremath{-}1.8}  %
\defval{pcmd.1L.ps}{70}  %
\defval{pcmd.1L.calls}{6}  %
\defval{pcmd.1L.ms}{165}  %
\defval{pcmd.1L.s}{0.17}  %
\defval{pcmd.2L.dT}{\ensuremath{-}0.9}  %
\defval{pcmd.2L.dT.se}{1.8}  %
\defval{pcmd.2L.dOO}{0.014}  %
\defval{pcmd.2L.dOO.p}{0.95}  %
\defval{pcmd.2L.nOO.npu}{2.80}  %
\defval{pcmd.2L.nOO.cpu}{2.71}  %
\defval{pcmd.2L.ncpu}{16}  %
\defval{pcmd.2L.nblk}{three}  %
\defval{pcmd.2L.blk}{6}  %
\defval{pcmd.2L.nOO.p}{0.30}  %
\defval{pcmd.2L.hops.npu}{1.22}  %
\defval{pcmd.2L.hops.cpu}{1.19}  %
\defval{pcmd.2L.hops.p}{0.99}  %
\defval{pcmd.2L.dT.H}{\ensuremath{-}0.9}  %
\defval{pcmd.2L.dT.O}{\ensuremath{-}3.6}  %
\defval{pcmd.2L.ps}{21}  %
\defval{pcmd.2L.calls}{16}  %
\defval{pcmd.2L.ms}{558}  %
\defval{pcmd.2L.s}{0.56}  %
\defval{cost.cl.ceil}{8.1}  %
\defval{cost.cl.Rstar}{53}  %
\defval{cost.cl.tcstar}{1.1}  %
\defval{cost.F.cl.ceil}{5.8}  %
\defval{cost.F.cl.Rstar}{142}  %
\defval{cost.F.cl.tcstar}{0.34}  %
\defval{cost.clM8.ceil}{55}  %
\defval{cost.clM8.Rstar}{43}  %
\defval{cost.clM8.tcstar}{8.2}  %
\defval{cost.F.clM8.ceil}{13}  %
\defval{cost.F.clM8.Rstar}{48}  %
\defval{cost.F.clM8.tcstar}{2.6}  %
\defval{cost.ar416.ceil}{8.8}  %
\defval{cost.ar416.Rstar}{58}  %
\defval{cost.ar416.tcstar}{4.4}  %
\defval{cost.F.ar416.ceil}{6.5}  %
\defval{cost.F.ar416.Rstar}{69}  %
\defval{cost.F.ar416.tcstar}{1.4}  %
\defval{cost.ar3328M8.ceil}{36}  %
\defval{cost.ar3328M8.Rstar}{69}  %
\defval{cost.ar3328M8.tcstar}{161.7}  %
\defval{cost.F.ar3328M8.ceil}{9.5}  %
\defval{cost.F.ar3328M8.Rstar}{75}  %
\defval{cost.F.ar3328M8.tcstar}{49.6}  %
\defval{cost.F.Rstar.lo}{48}  %
\defval{cost.F.Rstar.hi}{142}  %
\defval{cost.clM8.cos.us}{23}  %
\defval{cost.clM8.rest.us}{10}  %
\defval{cost.trig.ns}{1.4}  %
\defval{cost.Rstar.lo}{43}  %
\defval{cost.Rstar.hi}{69}  %
\defval{cost.gap1.lo}{88}  %
\defval{cost.gap1.hi}{143}  %
\defval{cost.gap8.lo}{11}  %
\defval{cost.gap8.hi}{18}  %
\defval{cost.Rcpu}{75}  %
\defval{cost.Tcpu.cl}{5.0}  %
\defval{cost.Tcpu.ar}{10.4}  %
\defval{cost.slow.cl}{75}  %
\defval{cost.slow.ar}{49}  %
\defval{cost.Tcpu.cl1L}{3.5}  %
\defval{en.cpu.node}{53}  %
\defval{en.cpu.copies}{76}  %
\defval{en.cpu.single}{1.12}  %
\defval{en.npu.cl1L}{6.3}  %
\defval{en.ratio}{118}  %
\defval{en.npu.cl}{33}  %
\defval{en.npu.ar}{45}  %
\defval{en.cpu.nodeW}{753}  %
\defval{en.cpu2L.cl.t1}{10.7}  %
\defval{en.cpu2L.cl}{0.27}  %
\defval{en.ratio2L.cl}{125}  %
\defval{en.cpu2L.ar.t1}{21.9}  %
\defval{en.cpu2L.ar}{0.69}  %
\defval{en.ratio2L.ar}{65}  %
\defval{tr.cl.val}{53}  %
\defval{tr.cl.ntrain}{7\,741}  %
\defval{tr.cl.K}{256}  %
\defval{tr.cl.h}{1024}  %
\defval{tr.cl.nval}{100}  %
\defval{tr.cl.ntest}{201}  %
\defval{tr.cl.epochs}{200}  %
\defval{tr.cl.rcut}{6}  %
\defval{tr.ar.val}{33}  %
\defval{tr.ar.ntrain}{12\,969}  %
\defval{tr.ar.K}{512}  %
\defval{tr.ar.h}{1024}  %
\defval{tr.ar.nval}{450}  %
\defval{tr.ar.ntest}{750}  %
\defval{tr.ar.epochs}{300}  %
\defval{tr.ar.rcut}{5}  %
\defval{tr.re.val}{25}  %
\defval{tr.re.ntrain}{47\,790}  %
\defval{tr.re.K}{512}  %
\defval{tr.re.h}{1024}  %
\defval{tr.re.nval}{6120}  %
\defval{tr.re.ntest}{6120}  %
\defval{tr.re.epochs}{800}  %
\defval{tr.ar.mlp.val}{33}  %
\defval{tr.ar.mlp.ntrain}{12,969}  %
\defval{tr.ar.1L.val}{39}  %
\defval{tr.ar.1L.ntrain}{12,969}  %
\defval{tr.re.1L.val}{36}  %
\defval{tr.re.1L.ntrain}{47,790}  %
\defval{tr.re3.mlp.val}{64}  %
\defval{tr.re3.mlp.ntrain}{19,390}  %
\defval{tr.re3.2L.val}{42}  %
\defval{tr.re3.2L.ntrain}{19\,390}  %
\defval{tr.cl.cos.lo}{53}  %
\defval{tr.cl.cos.hi}{59}  %
\defval{tr.cl.mlp.lo}{36}  %
\defval{tr.cl.mlp.hi}{42}  %
\defval{te.dft.tors}{0.014}  %
\defval{te.ft.tors}{0.020}  %
\defval{te.fo.tors}{0.30}  %
\defval{te.dft.ring}{0.541}  %
\defval{te.ft.ring}{0.552}  %
\defval{te.ft.prod}{0.034}  %
\defval{te.ft.F}{8}  %
\defval{te.fo.F}{88}  %
\defval{te.ft.ntrain}{1410}  %
\defval{te.ft.ntest}{86}  %
\defval{te.sp.tors.bs}{0.01}  %
\defval{te.sp.ring.bs}{0.54}  %
\defval{te.sp.tors.ap}{0.18}  %
\defval{te.sp.ring.ap}{0.72}  %
\defval{te.sp.s2.max}{1.17}  %
\defval{al.cl.committee}{seven}  %
\defval{al.cl.single}{two}  %
\defval{al.cl.hop}{one}  %
\defval{al.cl.rounds}{10}  %
\defval{al.ar.committee}{12}  %
\defval{al.ar.single}{zero}  %
\defval{al.ar.hop}{zero}  %
\defval{al.ar.rounds}{12}  %
\defval{al.cl.run}{7}  %
\defval{al.cl.nlab}{4\,480}  %
\defval{al.cl.nsel}{640}  %
\defval{al.cl.sig.first}{666}  %
\defval{al.cl.sig.last}{85}  %
\defval{al.cl.hold.first}{122}  %
\defval{al.cl.hold.last}{67}  %
\defval{al.cl.collapsed}{0}  %
\defval{al.cl.nruns}{224}  %
\defval{al.cl.nmd}{32}  %
\defval{al.cl.ps}{10}  %
\defval{al.committee}{eight}  %
\defval{al.permember}{four}  %
\defval{al.top}{15}  %
\defval{al.random}{five}  %
\defval{al.dmin}{0.6}  %
\defval{al.fmax}{15}  %
\defval{al.ar.run}{12}  %
\defval{al.ar.nlab}{7\,469}  %
\defval{al.ar.nsel}{636}  %
\defval{al.ar.sig.first}{194}  %
\defval{al.ar.sig.last}{96}  %
\defval{al.ar.hold.first}{118}  %
\defval{al.ar.hold.last}{73}  %
\defval{al.ar.collapsed}{4}  %
\defval{al.ar.nruns}{384}  %
\defval{al.ar.nmd}{32}  %
\defval{al.ar.ps}{20}  %
\defval{int.lgv.cpu.T}{609.0}  %
\defval{int.lgv.cpu.TLi}{620.8}  %
\defval{int.lgv.npu.dTLi}{+15.5}  %
\defval{int.lgv.npu.zTLi}{+3.2}  %
\defval{int.baoab.cpu.T}{599.4}  %
\defval{int.baoab.cpu.TLi}{599.7}  %
\defval{int.baoab.npu.dTLi}{\ensuremath{-}5.5}  %
\defval{int.baoab.npu.zTLi}{\ensuremath{-}0.9}  %
\defval{int.lgv.excess}{1.5}  %
\defval{re.npairs}{861}  %
\defval{re.near30}{180}  %
\defval{re.near26}{140}  %
\defval{re.near.mac}{5}  %
\defval{tr.cl.D}{402}  %
\defval{tr.ar.D}{1524}  %
\defval{lit.nsday.lo}{1}  %
\defval{lit.nsday.hi}{3}  %
\defval{shp.cl.rows}{21, 43}  %
\defval{shp.cl.mac}{181}  %
\defval{shp.cl.comp}{375}  %
\defval{shp.cl.step}{374}  %
\defval{shp.cl.share}{100}  %
\defval{shp.ar.rows}{4, 4, 20, 24}  %
\defval{shp.ar.mac}{245}  %
\defval{shp.ar.comp}{507}  %
\defval{shp.ar.step}{507}  %
\defval{shp.ar.share}{100}  %
\defval{shp.re.rows}{24}  %
\defval{shp.re.mac}{92}  %
\defval{shp.re.comp}{191}  %
\defval{shp.re.step}{192}  %
\defval{shp.re.share}{100}  %
\defval{shp.tc.lo}{0.7}  %
\defval{shp.tc.hi}{1.1}  %
\defval{shp.rows.lo}{4}  %
\defval{shp.rows.hi}{43}  %
\defval{shp.mac.lo}{92}  %
\defval{shp.mac.hi}{245}  %

%% file: main.bbl
\begin{thebibliography}{66}
\providecommand{\natexlab}[1]{#1}
\providecommand{\url}[1]{\texttt{#1}}
\expandafter\ifx\csname urlstyle\endcsname\relax
  \providecommand{\doi}[1]{doi: #1}\else
  \providecommand{\doi}{doi: \begingroup \urlstyle{rm}\Url}\fi

\bibitem[Behler and Parrinello(2007)]{behler2007}
J{\"o}rg Behler and Michele Parrinello.
\newblock Generalized neural-network representation of high-dimensional
  potential-energy surfaces.
\newblock \emph{Physical Review Letters}, 98\penalty0 (14):\penalty0 146401,
  2007.
\newblock \doi{10.1103/physrevlett.98.146401}.

\bibitem[Bart{\'o}k et~al.(2010)Bart{\'o}k, Payne, Kondor, and
  Cs{\'a}nyi]{bartok2010}
Albert~P. Bart{\'o}k, Mike~C. Payne, Risi Kondor, and G{\'a}bor Cs{\'a}nyi.
\newblock {Gaussian} approximation potentials: The accuracy of quantum
  mechanics, without the electrons.
\newblock \emph{Physical Review Letters}, 104\penalty0 (13):\penalty0 136403,
  2010.
\newblock \doi{10.1103/physrevlett.104.136403}.

\bibitem[Smith et~al.(2017)Smith, Isayev, and Roitberg]{smith2017ani}
J.~S. Smith, O.~Isayev, and A.~E. Roitberg.
\newblock {ANI-1}: an extensible neural network potential with {DFT} accuracy
  at force field computational cost.
\newblock \emph{Chemical Science}, 8\penalty0 (4):\penalty0 3192--3203, 2017.
\newblock \doi{10.1039/c6sc05720a}.

\bibitem[Chmiela et~al.(2017)Chmiela, Tkatchenko, Sauceda, Poltavsky,
  Sch{\"u}tt, and M{\"u}ller]{chmiela2017}
Stefan Chmiela, Alexandre Tkatchenko, Huziel~E. Sauceda, Igor Poltavsky,
  Kristof~T. Sch{\"u}tt, and Klaus-Robert M{\"u}ller.
\newblock Machine learning of accurate energy-conserving molecular force
  fields.
\newblock \emph{Science Advances}, 3\penalty0 (5):\penalty0 e1603015, 2017.
\newblock \doi{10.1126/sciadv.1603015}.

\bibitem[Sch{\"u}tt et~al.(2018)Sch{\"u}tt, Sauceda, Kindermans, Tkatchenko,
  and M{\"u}ller]{schutt2018}
K.~T. Sch{\"u}tt, H.~E. Sauceda, P.-J. Kindermans, A.~Tkatchenko, and K.-R.
  M{\"u}ller.
\newblock {SchNet} -- a deep learning architecture for molecules and materials.
\newblock \emph{The Journal of Chemical Physics}, 148\penalty0 (24):\penalty0
  241722, 2018.
\newblock \doi{10.1063/1.5019779}.

\bibitem[Zhang et~al.(2018)Zhang, Han, Wang, Car, and E]{zhang2018deepmd}
Linfeng Zhang, Jiequn Han, Han Wang, Roberto Car, and Weinan E.
\newblock {Deep Potential} molecular dynamics: A scalable model with the
  accuracy of quantum mechanics.
\newblock \emph{Physical Review Letters}, 120\penalty0 (14):\penalty0 143001,
  2018.
\newblock \doi{10.1103/physrevlett.120.143001}.

\bibitem[Batzner et~al.(2022)Batzner, Musaelian, Sun, Geiger, Mailoa,
  Kornbluth, Molinari, Smidt, and Kozinsky]{batzner2022}
Simon Batzner, Albert Musaelian, Lixin Sun, Mario Geiger, Jonathan~P. Mailoa,
  Mordechai Kornbluth, Nicola Molinari, Tess~E. Smidt, and Boris Kozinsky.
\newblock {E(3)}-equivariant graph neural networks for data-efficient and
  accurate interatomic potentials.
\newblock \emph{Nature Communications}, 13\penalty0 (1):\penalty0 2453, 2022.
\newblock \doi{10.1038/s41467-022-29939-5}.

\bibitem[Batatia et~al.(2022)Batatia, Kovacs, Simm, Ortner, and
  Csanyi]{batatia2022mace}
Ilyes Batatia, David~P Kovacs, Gregor Simm, Christoph Ortner, and Gabor Csanyi.
\newblock {MACE}: Higher order equivariant message passing neural networks for
  fast and accurate force fields.
\newblock In \emph{Advances in Neural Information Processing Systems 35}, pages
  11423--11436, 2022.
\newblock \doi{10.52202/068431-0830}.

\bibitem[Unke et~al.(2021)Unke, Chmiela, Sauceda, Gastegger, Poltavsky,
  Sch{\"u}tt, Tkatchenko, and M{\"u}ller]{unke2021}
Oliver~T. Unke, Stefan Chmiela, Huziel~E. Sauceda, Michael Gastegger, Igor
  Poltavsky, Kristof~T. Sch{\"u}tt, Alexandre Tkatchenko, and Klaus-Robert
  M{\"u}ller.
\newblock Machine learning force fields.
\newblock \emph{Chemical Reviews}, 121\penalty0 (16):\penalty0 10142--10186,
  2021.
\newblock \doi{10.1021/acs.chemrev.0c01111}.

\bibitem[Friederich et~al.(2021)Friederich, H{\"a}se, Proppe, and
  Aspuru-Guzik]{friederich2021}
Pascal Friederich, Florian H{\"a}se, Jonny Proppe, and Al{\'a}n Aspuru-Guzik.
\newblock Machine-learned potentials for next-generation matter simulations.
\newblock \emph{Nature Materials}, 20\penalty0 (6):\penalty0 750--761, 2021.
\newblock \doi{10.1038/s41563-020-0777-6}.

\bibitem[Li et~al.(2021)Li, Reiser, Boswell, Eberhard, Burns, Friederich, and
  Lopez]{li2021photodynamics}
Jingbai Li, Patrick Reiser, Benjamin~R. Boswell, Andr{\'e} Eberhard, Noah~Z.
  Burns, Pascal Friederich, and Steven~A. Lopez.
\newblock Automatic discovery of photoisomerization mechanisms with nanosecond
  machine learning photodynamics simulations.
\newblock \emph{Chemical Science}, 12\penalty0 (14):\penalty0 5302--5314, 2021.
\newblock \doi{10.1039/d0sc05610c}.

\bibitem[Chen and Ong(2022)]{chen2022m3gnet}
Chi Chen and Shyue~Ping Ong.
\newblock A universal graph deep learning interatomic potential for the
  periodic table.
\newblock \emph{Nature Computational Science}, 2\penalty0 (11):\penalty0
  718--728, 2022.
\newblock \doi{10.1038/s43588-022-00349-3}.

\bibitem[Batatia et~al.(2025)Batatia, Benner, Chiang, Elena, Kov{\'a}cs,
  Riebesell, Advincula, Asta, Avaylon, Baldwin, Berger, Bernstein, Bhowmik,
  Bigi, Blau, C{\u{a}}rare, Ceriotti, Chong, Darby, De, Della~Pia, Deringer,
  Elijo{\v{s}}ius, El-Machachi, Fako, Falcioni, Ferrari, Gardner, Gawkowski,
  Genreith-Schriever, George, Goodall, Grandel, Grey, Grigorev, Han, Handley,
  Heenen, Hermansson, Ho, Hofmann, Holm, Jaafar, Jakob, Jung, Kapil, Kaplan,
  Karimitari, Kermode, Kourtis, Kroupa, Kullgren, Kuner, Kuryla, Liepuoniute,
  Lin, Margraf, Magd{\u{a}}u, Michaelides, Moore, Naik, Niblett, Norwood,
  O'Neill, Ortner, Persson, Reuter, Rosen, Rosset, Schaaf, Schran, Shi,
  Sivonxay, Stenczel, Sutton, Svahn, Swinburne, Tilly, van~der Oord, Vargas,
  Varga-Umbrich, Vegge, Vondr{\'a}k, Wang, Witt, Wolf, Zills, and
  Cs{\'a}nyi]{batatia2023foundation}
Ilyes Batatia, Philipp Benner, Yuan Chiang, Alin~M. Elena, D{\'a}vid~P.
  Kov{\'a}cs, Janosh Riebesell, Xavier~R. Advincula, Mark Asta, Matthew
  Avaylon, William~J. Baldwin, Fabian Berger, Noam Bernstein, Arghya Bhowmik,
  Filippo Bigi, Samuel~M. Blau, Vlad C{\u{a}}rare, Michele Ceriotti, Sanggyu
  Chong, James~P. Darby, Sandip De, Flaviano Della~Pia, Volker~L. Deringer,
  Rokas Elijo{\v{s}}ius, Zakariya El-Machachi, Edvin Fako, Fabio Falcioni,
  Andrea~C. Ferrari, John L.~A. Gardner, Miko{\l}aj~J. Gawkowski, Annalena
  Genreith-Schriever, Janine George, Rhys E.~A. Goodall, Jonas Grandel,
  Clare~P. Grey, Petr Grigorev, Shuang Han, Will Handley, Hendrik~H. Heenen,
  Kersti Hermansson, Cheuk~Hin Ho, Stephan Hofmann, Christian Holm, Jad Jaafar,
  Konstantin~S. Jakob, Hyunwook Jung, Venkat Kapil, Aaron~D. Kaplan, Nima
  Karimitari, James~R. Kermode, Panagiotis Kourtis, Namu Kroupa, Jolla
  Kullgren, Matthew~C. Kuner, Domantas Kuryla, Guoda Liepuoniute, Chen Lin,
  Johannes~T. Margraf, Ioan-Bogdan Magd{\u{a}}u, Angelos Michaelides, J.~Harry
  Moore, Aakash~A. Naik, Samuel~P. Niblett, Sam~Walton Norwood, Niamh O'Neill,
  Christoph Ortner, Kristin~A. Persson, Karsten Reuter, Andrew~S. Rosen, Louise
  A.~M. Rosset, Lars~L. Schaaf, Christoph Schran, Benjamin~X. Shi, Eric
  Sivonxay, Tam{\'a}s~K. Stenczel, Christopher Sutton, Viktor Svahn, Thomas~D.
  Swinburne, Jules Tilly, Cas van~der Oord, Santiago Vargas, Eszter
  Varga-Umbrich, Tejs Vegge, Martin Vondr{\'a}k, Yangshuai Wang, William~C.
  Witt, Thomas Wolf, Fabian Zills, and G{\'a}bor Cs{\'a}nyi.
\newblock A foundation model for atomistic materials chemistry.
\newblock \emph{The Journal of Chemical Physics}, 163\penalty0 (18):\penalty0
  184110, 2025.
\newblock \doi{10.1063/5.0297006}.

\bibitem[Levine et~al.(2025)Levine, Shuaibi, Spotte-Smith, Taylor, Hasyim,
  Michel, Batatia, Cs{\'a}nyi, Dzamba, Eastman, Frey, Fu, Gharakhanyan,
  Krishnapriyan, Rackers, Raja, Rizvi, Rosen, Ulissi, Vargas, Zitnick, Blau,
  and Wood]{levine2025omol}
Daniel~S. Levine, Muhammed Shuaibi, Evan Walter~Clark Spotte-Smith, Michael~G.
  Taylor, Muhammad~R. Hasyim, Kyle Michel, Ilyes Batatia, G{\'a}bor Cs{\'a}nyi,
  Misko Dzamba, Peter Eastman, Nathan~C. Frey, Xiang Fu, Vahe Gharakhanyan,
  Aditi~S. Krishnapriyan, Joshua~A. Rackers, Sanjeev Raja, Ammar Rizvi,
  Andrew~S. Rosen, Zachary Ulissi, Santiago Vargas, C.~Lawrence Zitnick,
  Samuel~M. Blau, and Brandon~M. Wood.
\newblock The open molecules 2025 ({OMol25}) dataset, evaluations, and models.
\newblock arXiv:2505.08762, 2025.

\bibitem[Kaplan et~al.(2025)Kaplan, Liu, Qi, Ko, Deng, Riebesell, Ceder,
  Persson, and Ong]{kaplan2025matpes}
Aaron~D. Kaplan, Runze Liu, Ji~Qi, Tsz~Wai Ko, Bowen Deng, Janosh Riebesell,
  Gerbrand Ceder, Kristin~A. Persson, and Shyue~Ping Ong.
\newblock A foundational potential energy surface dataset for materials.
\newblock arXiv:2503.04070, 2025.

\bibitem[Brunken et~al.(2025)Brunken, Peltre, Chomet, Walewski, McAuliffe,
  Heyraud, Attias, Maarand, Khanfir, Toledo, Falcioni, Bluntzer,
  Acosta-Guti{\'e}rrez, and Tilly]{mliplib2025}
Christoph Brunken, Olivier Peltre, Heloise Chomet, Lucien Walewski, Manus
  McAuliffe, Valentin Heyraud, Solal Attias, Martin Maarand, Yessine Khanfir,
  Edan Toledo, Fabio Falcioni, Marie Bluntzer, Silvia Acosta-Guti{\'e}rrez, and
  Jules Tilly.
\newblock Machine learning interatomic potentials: library for efficient
  training, model development and simulation of molecular systems.
\newblock arXiv:2505.22397, 2025.

\bibitem[Tuckerman et~al.(1992)Tuckerman, Berne, and Martyna]{tuckerman1992}
M.~Tuckerman, B.~J. Berne, and G.~J. Martyna.
\newblock Reversible multiple time scale molecular dynamics.
\newblock \emph{The Journal of Chemical Physics}, 97\penalty0 (3):\penalty0
  1990--2001, 1992.
\newblock \doi{10.1063/1.463137}.

\bibitem[Feenstra et~al.(1999)Feenstra, Hess, and Berendsen]{feenstra1999}
K.~Anton Feenstra, Berk Hess, and Herman J.~C. Berendsen.
\newblock Improving efficiency of large time-scale molecular dynamics
  simulations of hydrogen-rich systems.
\newblock \emph{Journal of Computational Chemistry}, 20\penalty0 (8):\penalty0
  786--798, 1999.
\newblock \doi{10.1002/(sici)1096-987x(199906)20:8<786::aid-jcc5>3.0.co;2-b}.

\bibitem[Klein et~al.(2023)Klein, Foong, Fjelde, Mlodozeniec, Brockschmidt,
  Nowozin, No{\'e}, and Tomioka]{klein2023timewarp}
Leon Klein, Andrew Y.~K. Foong, Tor~Erlend Fjelde, Bruno Mlodozeniec, Marc
  Brockschmidt, Sebastian Nowozin, Frank No{\'e}, and Ryota Tomioka.
\newblock {Timewarp}: Transferable acceleration of molecular dynamics by
  learning time-coarsened dynamics.
\newblock In \emph{Advances in Neural Information Processing Systems 36}, pages
  52863--52883, 2023.
\newblock \doi{10.52202/075280-2300}.

\bibitem[Bigi et~al.(2025)Bigi, Chong, Kristiadi, and
  Ceriotti]{bigi2025flashmd}
Filippo Bigi, Sanggyu Chong, Agustinus Kristiadi, and Michele Ceriotti.
\newblock {FlashMD}: long-stride, universal prediction of molecular dynamics.
\newblock In \emph{Advances in Neural Information Processing Systems 38}, pages
  98379--98416, 2025.
\newblock \doi{10.52202/085713-2961}.

\bibitem[Shaw et~al.(2008)Shaw, Deneroff, Dror, Kuskin, Larson, Salmon, Young,
  Batson, Bowers, Chao, Eastwood, Gagliardo, Grossman, Ho, Ierardi,
  Kolossv{\'a}ry, Klepeis, Layman, McLeavey, Moraes, Mueller, Priest, Shan,
  Spengler, Theobald, Towles, and Wang]{shaw2008anton}
David~E. Shaw, Martin~M. Deneroff, Ron~O. Dror, Jeffrey~S. Kuskin, Richard~H.
  Larson, John~K. Salmon, Cliff Young, Brannon Batson, Kevin~J. Bowers, Jack~C.
  Chao, Michael~P. Eastwood, Joseph Gagliardo, J.~P. Grossman, C.~Richard Ho,
  Douglas~J. Ierardi, Istv{\'a}n Kolossv{\'a}ry, John~L. Klepeis, Timothy
  Layman, Christine McLeavey, Mark~A. Moraes, Rolf Mueller, Edward~C. Priest,
  Yibing Shan, Jochen Spengler, Michael Theobald, Brian Towles, and Stanley~C.
  Wang.
\newblock {Anton}, a special-purpose machine for molecular dynamics simulation.
\newblock \emph{Communications of the ACM}, 51\penalty0 (7):\penalty0 91--97,
  2008.
\newblock \doi{10.1145/1364782.1364802}.

\bibitem[Ohmura et~al.(2014)Ohmura, Morimoto, Ohno, Hasegawa, and
  Taiji]{ohmura2014}
Itta Ohmura, Gentaro Morimoto, Yousuke Ohno, Aki Hasegawa, and Makoto Taiji.
\newblock {MDGRAPE-4}: a special-purpose computer system for molecular dynamics
  simulations.
\newblock \emph{Philosophical Transactions of the Royal Society A:
  Mathematical, Physical and Engineering Sciences}, 372\penalty0
  (2021):\penalty0 20130387, 2014.
\newblock \doi{10.1098/rsta.2013.0387}.

\bibitem[Shaw et~al.(2021)Shaw, Adams, Azaria, Bank, Batson, Bell, Bergdorf,
  Bhatt, Butts, Correia, Dirks, Dror, Eastwood, Edwards, Even, Feldmann, Fenn,
  Fenton, Forte, Gagliardo, Gill, Gorlatova, Greskamp, Grossman, Gullingsrud,
  Harper, Hasenplaugh, Heily, Heshmat, Hunt, Ierardi, Iserovich, Jackson,
  Johnson, Kirk, Klepeis, Kuskin, Mackenzie, Mader, McGowen, McLaughlin,
  Moraes, Nasr, Nociolo, O'Donnell, Parker, Peticolas, Pocina, Predescu, Quan,
  Salmon, Schwink, Shim, Siddique, Spengler, Szalay, Tabladillo, Tartler,
  Taube, Theobald, Towles, Vick, Wang, Wazlowski, Weingarten, Williams, and
  Yuh]{shaw2021anton3}
David~E. Shaw, Peter~J. Adams, Asaph Azaria, Joseph~A. Bank, Brannon Batson,
  Alistair Bell, Michael Bergdorf, Jhanvi Bhatt, J.~Adam Butts, Timothy
  Correia, Robert~M. Dirks, Ron~O. Dror, Michael~P. Eastwood, Bruce Edwards,
  Amos Even, Peter Feldmann, Michael Fenn, Christopher~H. Fenton, Anthony
  Forte, Joseph Gagliardo, Gennette Gill, Maria Gorlatova, Brian Greskamp, J.P.
  Grossman, Justin Gullingsrud, Anissa Harper, William Hasenplaugh, Mark Heily,
  Benjamin~Colin Heshmat, Jeremy Hunt, Douglas~J. Ierardi, Lev Iserovich,
  Bryan~L. Jackson, Nick~P. Johnson, Mollie~M. Kirk, John~L. Klepeis,
  Jeffrey~S. Kuskin, Kenneth~M. Mackenzie, Roy~J. Mader, Richard McGowen, Adam
  McLaughlin, Mark~A. Moraes, Mohamed~H. Nasr, Lawrence~J. Nociolo, Lief
  O'Donnell, Andrew Parker, Jon~L. Peticolas, Goran Pocina, Cristian Predescu,
  Terry Quan, John~K. Salmon, Carl Schwink, Keun~Sup Shim, Naseer Siddique,
  Jochen Spengler, Tamas Szalay, Raymond Tabladillo, Reinhard Tartler,
  Andrew~G. Taube, Michael Theobald, Brian Towles, William Vick, Stanley~C.
  Wang, Michael Wazlowski, Madeleine~J. Weingarten, John~M. Williams, and
  Kevin~A. Yuh.
\newblock {Anton} 3: twenty microseconds of molecular dynamics simulation
  before lunch.
\newblock In \emph{Proceedings of the International Conference for High
  Performance Computing, Networking, Storage and Analysis}, pages 1--11, 2021.
\newblock \doi{10.1145/3458817.3487397}.

\bibitem[Stone et~al.(2007)Stone, Phillips, Freddolino, Hardy, Trabuco, and
  Schulten]{stone2007}
John~E. Stone, James~C. Phillips, Lydia Freddolino, David~J. Hardy, Leonardo~G.
  Trabuco, and Klaus Schulten.
\newblock Accelerating molecular modeling applications with graphics
  processors.
\newblock \emph{Journal of Computational Chemistry}, 28\penalty0 (16):\penalty0
  2618--2640, 2007.
\newblock \doi{10.1002/jcc.20829}.

\bibitem[Anderson et~al.(2008)Anderson, Lorenz, and Travesset]{anderson2008}
Joshua~A. Anderson, Chris~D. Lorenz, and A.~Travesset.
\newblock General purpose molecular dynamics simulations fully implemented on
  graphics processing units.
\newblock \emph{Journal of Computational Physics}, 227\penalty0 (10):\penalty0
  5342--5359, 2008.
\newblock \doi{10.1016/j.jcp.2008.01.047}.

\bibitem[Friedrichs et~al.(2009)Friedrichs, Eastman, Vaidyanathan, Houston,
  Legrand, Beberg, Ensign, Bruns, and Pande]{friedrichs2009}
Mark~S. Friedrichs, Peter Eastman, Vishal Vaidyanathan, Mike Houston, Scott
  Legrand, Adam~L. Beberg, Daniel~L. Ensign, Christopher~M. Bruns, and Vijay~S.
  Pande.
\newblock Accelerating molecular dynamic simulation on graphics processing
  units.
\newblock \emph{Journal of Computational Chemistry}, 30\penalty0 (6):\penalty0
  864--872, 2009.
\newblock \doi{10.1002/jcc.21209}.

\bibitem[Jia et~al.(2020)Jia, Wang, Chen, Lu, Lin, Car, E, and Zhang]{jia2020}
Weile Jia, Han Wang, Mohan Chen, Denghui Lu, Lin Lin, Roberto Car, Weinan E,
  and Linfeng Zhang.
\newblock Pushing the limit of molecular dynamics with {Ab Initio} accuracy to
  100 million atoms with machine learning.
\newblock In \emph{SC20: International Conference for High Performance
  Computing, Networking, Storage and Analysis}, pages 1--14, 2020.
\newblock \doi{10.1109/sc41405.2020.00009}.

\bibitem[Musaelian et~al.(2023)Musaelian, Batzner, Johansson, Sun, Owen,
  Kornbluth, and Kozinsky]{musaelian2023}
Albert Musaelian, Simon Batzner, Anders Johansson, Lixin Sun, Cameron~J. Owen,
  Mordechai Kornbluth, and Boris Kozinsky.
\newblock Learning local equivariant representations for large-scale atomistic
  dynamics.
\newblock \emph{Nature Communications}, 14\penalty0 (1):\penalty0 579, 2023.
\newblock \doi{10.1038/s41467-023-36329-y}.

\bibitem[Kozinsky et~al.(2023)Kozinsky, Musaelian, Johansson, and
  Batzner]{kozinsky2023}
Boris Kozinsky, Albert Musaelian, Anders Johansson, and Simon Batzner.
\newblock Scaling the leading accuracy of deep equivariant models to
  biomolecular simulations of realistic size.
\newblock In \emph{Proceedings of the International Conference for High
  Performance Computing, Networking, Storage and Analysis}, pages 1--12, 2023.
\newblock \doi{10.1145/3581784.3627041}.

\bibitem[Pelaez et~al.(2024)Pelaez, Simeon, Galvelis, Mirarchi, Eastman, Doerr,
  Th{\"o}lke, Markland, and De~Fabritiis]{pelaez2024}
Raul~P. Pelaez, Guillem Simeon, Raimondas Galvelis, Antonio Mirarchi, Peter
  Eastman, Stefan Doerr, Philipp Th{\"o}lke, Thomas~E. Markland, and Gianni
  De~Fabritiis.
\newblock {TorchMD-Net} 2.0: Fast neural network potentials for molecular
  simulations.
\newblock \emph{Journal of Chemical Theory and Computation}, 20\penalty0
  (10):\penalty0 4076--4087, 2024.
\newblock \doi{10.1021/acs.jctc.4c00253}.

\bibitem[Shen et~al.(2017)Shen, Harris, Skirlo, Prabhu, Baehr-Jones, Hochberg,
  Sun, Zhao, Larochelle, Englund, and Solja{\v{c}}i{\'c}]{shen2017}
Yichen Shen, Nicholas~C. Harris, Scott Skirlo, Mihika Prabhu, Tom Baehr-Jones,
  Michael Hochberg, Xin Sun, Shijie Zhao, Hugo Larochelle, Dirk Englund, and
  Marin Solja{\v{c}}i{\'c}.
\newblock Deep learning with coherent nanophotonic circuits.
\newblock \emph{Nature Photonics}, 11\penalty0 (7):\penalty0 441--446, 2017.
\newblock \doi{10.1038/nphoton.2017.93}.

\bibitem[Feldmann et~al.(2021)Feldmann, Youngblood, Karpov, Gehring, Li,
  Stappers, Le~Gallo, Fu, Lukashchuk, Raja, Liu, Wright, Sebastian, Kippenberg,
  Pernice, and Bhaskaran]{feldmann2021}
J.~Feldmann, N.~Youngblood, M.~Karpov, H.~Gehring, X.~Li, M.~Stappers,
  M.~Le~Gallo, X.~Fu, A.~Lukashchuk, A.~S. Raja, J.~Liu, C.~D. Wright,
  A.~Sebastian, T.~J. Kippenberg, W.~H.~P. Pernice, and H.~Bhaskaran.
\newblock Parallel convolutional processing using an integrated photonic tensor
  core.
\newblock \emph{Nature}, 589\penalty0 (7840):\penalty0 52--58, 2021.
\newblock \doi{10.1038/s41586-020-03070-1}.

\bibitem[Xu et~al.(2021)Xu, Tan, Corcoran, Wu, Boes, Nguyen, Chu, Little,
  Hicks, Morandotti, Mitchell, and Moss]{xu2021}
Xingyuan Xu, Mengxi Tan, Bill Corcoran, Jiayang Wu, Andreas Boes, Thach~G.
  Nguyen, Sai~T. Chu, Brent~E. Little, Damien~G. Hicks, Roberto Morandotti,
  Arnan Mitchell, and David~J. Moss.
\newblock 11 {TOPS} photonic convolutional accelerator for optical neural
  networks.
\newblock \emph{Nature}, 589\penalty0 (7840):\penalty0 44--51, 2021.
\newblock \doi{10.1038/s41586-020-03063-0}.

\bibitem[Wetzstein et~al.(2020)Wetzstein, Ozcan, Gigan, Fan, Englund,
  Solja{\v{c}}i{\'c}, Denz, Miller, and Psaltis]{wetzstein2020}
Gordon Wetzstein, Aydogan Ozcan, Sylvain Gigan, Shanhui Fan, Dirk Englund,
  Marin Solja{\v{c}}i{\'c}, Cornelia Denz, David A.~B. Miller, and Demetri
  Psaltis.
\newblock Inference in artificial intelligence with deep optics and photonics.
\newblock \emph{Nature}, 588\penalty0 (7836):\penalty0 39--47, 2020.
\newblock \doi{10.1038/s41586-020-2973-6}.

\bibitem[Shastri et~al.(2021)Shastri, Tait, Ferreira~de Lima, Pernice,
  Bhaskaran, Wright, and Prucnal]{shastri2021}
Bhavin~J. Shastri, Alexander~N. Tait, T.~Ferreira~de Lima, Wolfram H.~P.
  Pernice, Harish Bhaskaran, C.~D. Wright, and Paul~R. Prucnal.
\newblock Photonics for artificial intelligence and neuromorphic computing.
\newblock \emph{Nature Photonics}, 15\penalty0 (2):\penalty0 102--114, 2021.
\newblock \doi{10.1038/s41566-020-00754-y}.

\bibitem[McMahon(2023)]{mcmahon2023}
Peter~L. McMahon.
\newblock The physics of optical computing.
\newblock \emph{Nature Reviews Physics}, 5\penalty0 (12):\penalty0 717--734,
  2023.
\newblock \doi{10.1038/s42254-023-00645-5}.

\bibitem[Lin et~al.(2018)Lin, Rivenson, Yardimci, Veli, Luo, Jarrahi, and
  Ozcan]{lin2018}
Xing Lin, Yair Rivenson, Nezih~T. Yardimci, Muhammed Veli, Yi~Luo, Mona
  Jarrahi, and Aydogan Ozcan.
\newblock All-optical machine learning using diffractive deep neural networks.
\newblock \emph{Science}, 361\penalty0 (6406):\penalty0 1004--1008, 2018.
\newblock \doi{10.1126/science.aat8084}.

\bibitem[Ashtiani et~al.(2022)Ashtiani, Geers, and Aflatouni]{ashtiani2022}
Farshid Ashtiani, Alexander~J. Geers, and Firooz Aflatouni.
\newblock An on-chip photonic deep neural network for image classification.
\newblock \emph{Nature}, 606\penalty0 (7914):\penalty0 501--506, 2022.
\newblock \doi{10.1038/s41586-022-04714-0}.

\bibitem[Chen et~al.(2023)Chen, Nazhamaiti, Xu, Meng, Zhou, Li, Fan, Wei, Wu,
  Qiao, Fang, and Dai]{chen2023accel}
Yitong Chen, Maimaiti Nazhamaiti, Han Xu, Yao Meng, Tiankuang Zhou, Guangpu Li,
  Jingtao Fan, Qi~Wei, Jiamin Wu, Fei Qiao, Lu~Fang, and Qionghai Dai.
\newblock All-analog photoelectronic chip for high-speed vision tasks.
\newblock \emph{Nature}, 623\penalty0 (7985):\penalty0 48--57, 2023.
\newblock \doi{10.1038/s41586-023-06558-8}.

\bibitem[Xu et~al.(2024)Xu, Zhou, Ma, Deng, Dai, and Fang]{xu2024taichi}
Zhihao Xu, Tiankuang Zhou, Muzhou Ma, ChenChen Deng, Qionghai Dai, and Lu~Fang.
\newblock Large-scale photonic chiplet {Taichi} empowers 160-{TOPS/W}
  artificial general intelligence.
\newblock \emph{Science}, 384\penalty0 (6692):\penalty0 202--209, 2024.
\newblock \doi{10.1126/science.adl1203}.

\bibitem[Feldmann et~al.(2019)Feldmann, Youngblood, Wright, Bhaskaran, and
  Pernice]{feldmann2019}
J.~Feldmann, N.~Youngblood, C.~D. Wright, H.~Bhaskaran, and W.~H.~P. Pernice.
\newblock All-optical spiking neurosynaptic networks with self-learning
  capabilities.
\newblock \emph{Nature}, 569\penalty0 (7755):\penalty0 208--214, 2019.
\newblock \doi{10.1038/s41586-019-1157-8}.

\bibitem[Pai et~al.(2023)Pai, Sun, Hughes, Park, Bartlett, Williamson, Minkov,
  Milanizadeh, Abebe, Morichetti, Melloni, Fan, Solgaard, and Miller]{pai2023}
Sunil Pai, Zhanghao Sun, Tyler~W. Hughes, Taewon Park, Ben Bartlett, Ian A.~D.
  Williamson, Momchil Minkov, Maziyar Milanizadeh, Nathnael Abebe, Francesco
  Morichetti, Andrea Melloni, Shanhui Fan, Olav Solgaard, and David A.~B.
  Miller.
\newblock Experimentally realized in situ backpropagation for deep learning in
  photonic neural networks.
\newblock \emph{Science}, 380\penalty0 (6643):\penalty0 398--404, 2023.
\newblock \doi{10.1126/science.ade8450}.

\bibitem[Ahmed et~al.(2025)Ahmed, Baghdadi, Bernadskiy, Bowman, Braid, Carr,
  Chen, Ciccarella, Cole, Cooke, Desai, Dorta, Elmhurst, Gardiner, Greenwald,
  Gupta, Husbands, Jones, Kopa, Lee, Madhavan, Mendrela, Moore, Nair, Om,
  Patel, Patro, Pellowski, Radhakrishnani, Sane, Sarkis, Stadolnik, Tymchenko,
  Wang, Winikka, Wleklinski, Zelman, Ho, Jain, Basumallik, Bunandar, and
  Harris]{ahmed2025}
Sufi~R. Ahmed, Reza Baghdadi, Mikhail Bernadskiy, Nate Bowman, Ryan Braid, Jim
  Carr, Chen Chen, Pietro Ciccarella, Matthew Cole, John Cooke, Kishor Desai,
  Carlos Dorta, Jonathan Elmhurst, Bryce Gardiner, Elliot Greenwald, Shashank
  Gupta, Parry Husbands, Brian Jones, Anthony Kopa, Ho~John Lee, Arulselvan
  Madhavan, Adam Mendrela, Nicholas Moore, Lakshmi Nair, Aditya Om, Subie
  Patel, Rutayan Patro, Rob Pellowski, Esha Radhakrishnani, Sandeep Sane,
  Nicholas Sarkis, Joe Stadolnik, Mykhailo Tymchenko, Gongyu Wang, Kurt
  Winikka, Alexandra Wleklinski, Josh Zelman, Richard Ho, Ritesh Jain, Ayon
  Basumallik, Darius Bunandar, and Nicholas~C. Harris.
\newblock Universal photonic artificial intelligence acceleration.
\newblock \emph{Nature}, 640\penalty0 (8058):\penalty0 368--374, 2025.
\newblock \doi{10.1038/s41586-025-08854-x}.

\bibitem[McMahon et~al.(2016)McMahon, Marandi, Haribara, Hamerly, Langrock,
  Tamate, Inagaki, Takesue, Utsunomiya, Aihara, Byer, Fejer, Mabuchi, and
  Yamamoto]{mcmahon2016}
Peter~L. McMahon, Alireza Marandi, Yoshitaka Haribara, Ryan Hamerly, Carsten
  Langrock, Shuhei Tamate, Takahiro Inagaki, Hiroki Takesue, Shoko Utsunomiya,
  Kazuyuki Aihara, Robert~L. Byer, M.~M. Fejer, Hideo Mabuchi, and Yoshihisa
  Yamamoto.
\newblock A fully programmable 100-spin coherent {Ising} machine with
  all-to-all connections.
\newblock \emph{Science}, 354\penalty0 (6312):\penalty0 614--617, 2016.
\newblock \doi{10.1126/science.aah5178}.

\bibitem[Inagaki et~al.(2016)Inagaki, Haribara, Igarashi, Sonobe, Tamate,
  Honjo, Marandi, McMahon, Umeki, Enbutsu, Tadanaga, Takenouchi, Aihara,
  Kawarabayashi, Inoue, Utsunomiya, and Takesue]{inagaki2016}
Takahiro Inagaki, Yoshitaka Haribara, Koji Igarashi, Tomohiro Sonobe, Shuhei
  Tamate, Toshimori Honjo, Alireza Marandi, Peter~L. McMahon, Takeshi Umeki,
  Koji Enbutsu, Osamu Tadanaga, Hirokazu Takenouchi, Kazuyuki Aihara, Ken-ichi
  Kawarabayashi, Kyo Inoue, Shoko Utsunomiya, and Hiroki Takesue.
\newblock A coherent {Ising} machine for 2000-node optimization problems.
\newblock \emph{Science}, 354\penalty0 (6312):\penalty0 603--606, 2016.
\newblock \doi{10.1126/science.aah4243}.

\bibitem[Hua et~al.(2025)Hua, Divita, Yu, Peng, Roques-Carmes, Su, Chen, Bai,
  Zou, Zhu, Xu, Lu, Di, Chen, Jiang, Wang, Ou, Zhang, Chen, Zhang, Zhu, Kuang,
  Wang, Meng, Steinman, and Shen]{hua2025}
Shiyue Hua, Erwan Divita, Shanshan Yu, Bo~Peng, Charles Roques-Carmes, Zhan Su,
  Zhang Chen, Yanfei Bai, Jinghui Zou, Yunpeng Zhu, Yelong Xu, Cheng-kuan Lu,
  Yuemiao Di, Hui Chen, Lushan Jiang, Lijie Wang, Longwu Ou, Chaohong Zhang,
  Junjie Chen, Wen Zhang, Hongyan Zhu, Weijun Kuang, Long Wang, Huaiyu Meng,
  Maurice Steinman, and Yichen Shen.
\newblock An integrated large-scale photonic accelerator with ultralow latency.
\newblock \emph{Nature}, 640\penalty0 (8058):\penalty0 361--367, 2025.
\newblock \doi{10.1038/s41586-025-08786-6}.

\bibitem[{Q.ANT GmbH}(2024)]{qant2024}
{Q.ANT GmbH}.
\newblock {Q.ANT} launches first commercial photonic processor -- for
  energy-efficient high-performance computing and real-time {AI} applications.
\newblock Press release, 19 November 2024,
  \url{https://qant.com/press-releases/q-ant-launches-first-commercial-photonic-processor-for-energy-efficient-high-performance-computing-and-real-time-ai-applications/},
  2024.
\newblock Accessed 15 November 2026.

\bibitem[Zhang et~al.(2022)Zhang, Lau, Wan, Shi, Shi, Cai, Luo, Lo, Lee, Kwek,
  and Liu]{zhang2023}
Hui Zhang, Jonathan Wei~Zhong Lau, Lingxiao Wan, Liang Shi, Yuzhi Shi, Hong
  Cai, Xianshu Luo, Guo-Qiang Lo, Chee-Kong Lee, Leong~Chuan Kwek, and Ai~Qun
  Liu.
\newblock Molecular property prediction with photonic chip-based machine
  learning.
\newblock \emph{Laser \& Photonics Reviews}, 17\penalty0 (3):\penalty0 2200698,
  2022.
\newblock \doi{10.1002/lpor.202200698}.

\bibitem[Mo et~al.(2022)Mo, Li, Zhao, Zhang, Shi, Li, and Liu]{mo2022}
Pinghui Mo, Chang Li, Dan Zhao, Yujia Zhang, Mengchao Shi, Junhua Li, and Jie
  Liu.
\newblock Accurate and efficient molecular dynamics based on machine learning
  and non von neumann architecture.
\newblock \emph{npj Computational Materials}, 8\penalty0 (1):\penalty0 107,
  2022.
\newblock \doi{10.1038/s41524-022-00773-z}.

\bibitem[Santos et~al.(2024)Santos, Moore, Oppelstrup, Sharifian, Sharapov,
  Thompson, Kalchev, Perez, Schreiber, Pakin, Leon, Laros, James, and
  Rajamanickam]{santos2024cerebras}
Kylee Santos, Stan Moore, Tomas Oppelstrup, Amirali Sharifian, Ilya Sharapov,
  Aidan Thompson, Delyan~Z. Kalchev, Danny Perez, Robert Schreiber, Scott
  Pakin, Edgar~A. Leon, James~H. Laros, Michael James, and Sivasankaran
  Rajamanickam.
\newblock Breaking the molecular dynamics timescale barrier using a wafer-scale
  system.
\newblock In \emph{SC24: International Conference for High Performance
  Computing, Networking, Storage and Analysis}, pages 1--13, 2024.
\newblock \doi{10.1109/sc41406.2024.00014}.

\bibitem[Krajewski and Parrinello(2006)]{krajewski2006}
Florian~R. Krajewski and Michele Parrinello.
\newblock Linear scaling electronic structure calculations and accurate
  statistical mechanics sampling with noisy forces.
\newblock \emph{Physical Review B}, 73\penalty0 (4):\penalty0 041105, 2006.
\newblock \doi{10.1103/physrevb.73.041105}.

\bibitem[Attaccalite and Sorella(2008)]{attaccalite2008}
Claudio Attaccalite and Sandro Sorella.
\newblock Stable liquid hydrogen at high pressure by a novel \textit{Ab Initio}
  molecular-dynamics calculation.
\newblock \emph{Physical Review Letters}, 100\penalty0 (11):\penalty0 114501,
  2008.
\newblock \doi{10.1103/physrevlett.100.114501}.

\bibitem[Rahimi and Recht(2007)]{rahimi2007}
Ali Rahimi and Benjamin Recht.
\newblock Random features for large-scale kernel machines.
\newblock In \emph{Advances in Neural Information Processing Systems 20}, 2007.
\newblock URL
  \url{https://proceedings.neurips.cc/paper_files/paper/2007/hash/013a006f03dbc5392effeb8f18fda755-Abstract.html}.

\bibitem[Marx et~al.(1999)Marx, Tuckerman, Hutter, and Parrinello]{marx1999}
Dominik Marx, Mark~E. Tuckerman, J{\"u}rg Hutter, and Michele Parrinello.
\newblock The nature of the hydrated excess proton in water.
\newblock \emph{Nature}, 397\penalty0 (6720):\penalty0 601--604, 1999.
\newblock \doi{10.1038/17579}.

\bibitem[Deiseroth et~al.(2008)Deiseroth, Kong, Eckert, Vannahme, Reiner,
  Zaiß, and Schlosser]{deiseroth2008}
Hans-J{\"o}rg Deiseroth, Shiao-Tong Kong, Hellmut Eckert, Julia Vannahme,
  Christof Reiner, Torsten Zaiß, and Marc Schlosser.
\newblock {Li$_{6}$PS$_{5}$X}: A class of crystalline {Li}-rich solids with an
  unusually high {Li$^{+}$} mobility.
\newblock \emph{Angewandte Chemie International Edition}, 47\penalty0
  (4):\penalty0 755--758, 2008.
\newblock \doi{10.1002/anie.200703900}.

\bibitem[Bart{\'o}k et~al.(2013)Bart{\'o}k, Kondor, and Cs{\'a}nyi]{bartok2013}
Albert~P. Bart{\'o}k, Risi Kondor, and G{\'a}bor Cs{\'a}nyi.
\newblock On representing chemical environments.
\newblock \emph{Physical Review B}, 87\penalty0 (18):\penalty0 184115, 2013.
\newblock \doi{10.1103/physrevb.87.184115}.

\bibitem[Zhou et~al.(2025)Zhou, Neubert, Koide, Zhang, Vuong, Schl{\"o}der,
  Dehnen, and Friederich]{zhou2025pal}
Chen Zhou, Marlen Neubert, Yuri Koide, Yumeng Zhang, Van-Quan Vuong, Tobias
  Schl{\"o}der, Stefanie Dehnen, and Pascal Friederich.
\newblock {PAL} -- parallel active learning for machine-learned potentials.
\newblock \emph{Digital Discovery}, 4\penalty0 (7):\penalty0 1901--1911, 2025.
\newblock \doi{10.1039/d5dd00073d}.

\bibitem[Rasch et~al.(2023)Rasch, Mackin, Le~Gallo, Chen, Fasoli, Odermatt, Li,
  Nandakumar, Narayanan, Tsai, Burr, Sebastian, and Narayanan]{rasch2023}
Malte~J. Rasch, Charles Mackin, Manuel Le~Gallo, An~Chen, Andrea Fasoli,
  Fr{\'e}d{\'e}ric Odermatt, Ning Li, S.~R. Nandakumar, Pritish Narayanan,
  Hsinyu Tsai, Geoffrey~W. Burr, Abu Sebastian, and Vijay Narayanan.
\newblock Hardware-aware training for large-scale and diverse deep learning
  inference workloads using in-memory computing-based accelerators.
\newblock \emph{Nature Communications}, 14\penalty0 (1):\penalty0 5282, 2023.
\newblock \doi{10.1038/s41467-023-40770-4}.

\bibitem[Hamerly et~al.(2019)Hamerly, Bernstein, Sludds, Solja{\v{c}}i{\'c},
  and Englund]{hamerly2019}
Ryan Hamerly, Liane Bernstein, Alexander Sludds, Marin Solja{\v{c}}i{\'c}, and
  Dirk Englund.
\newblock Large-scale optical neural networks based on photoelectric
  multiplication.
\newblock \emph{Physical Review X}, 9\penalty0 (2):\penalty0 021032, 2019.
\newblock \doi{10.1103/physrevx.9.021032}.

\bibitem[Mardirossian and Head-Gordon(2016)]{mardirossian2016}
Narbe Mardirossian and Martin Head-Gordon.
\newblock $\omega$b97m-v: A combinatorially optimized, range-separated hybrid,
  meta-{GGA} density functional with {VV10} nonlocal correlation.
\newblock \emph{The Journal of Chemical Physics}, 144\penalty0 (21):\penalty0
  214110, 2016.
\newblock \doi{10.1063/1.4952647}.

\bibitem[Weigend and Ahlrichs(2005)]{weigend2005}
Florian Weigend and Reinhart Ahlrichs.
\newblock Balanced basis sets of split valence, triple zeta valence and
  quadruple zeta valence quality for {H} to {Rn}: Design and assessment of
  accuracy.
\newblock \emph{Physical Chemistry Chemical Physics}, 7\penalty0 (18):\penalty0
  3297, 2005.
\newblock \doi{10.1039/b508541a}.

\bibitem[Yamaguchi et~al.(1988)Yamaguchi, Jensen, Dorigo, and
  Houk]{yamaguchi1988}
K.~Yamaguchi, F.~Jensen, A.~Dorigo, and K.N. Houk.
\newblock A spin correction procedure for unrestricted {Hartree}-{Fock} and
  {M{\o}ller}-{Plesset} wavefunctions for singlet diradicals and polyradicals.
\newblock \emph{Chemical Physics Letters}, 149\penalty0 (5-6):\penalty0
  537--542, 1988.
\newblock \doi{10.1016/0009-2614(88)80378-6}.

\bibitem[Leimkuhler and Matthews(2013)]{leimkuhler2013}
Benedict Leimkuhler and Charles Matthews.
\newblock Robust and efficient configurational molecular sampling via
  {Langevin} dynamics.
\newblock \emph{The Journal of Chemical Physics}, 138\penalty0 (17):\penalty0
  174102, 2013.
\newblock \doi{10.1063/1.4802990}.

\bibitem[Hjorth~Larsen et~al.(2017)Hjorth~Larsen, J{\o}rgen~Mortensen,
  Blomqvist, Castelli, Christensen, Du{\l}ak, Friis, Groves, Hammer, Hargus,
  Hermes, Jennings, Bjerre~Jensen, Kermode, Kitchin, Leonhard~Kolsbjerg, Kubal,
  Kaasbjerg, Lysgaard, Bergmann~Maronsson, Maxson, Olsen, Pastewka, Peterson,
  Rostgaard, Schi{\o}tz, Sch{\"u}tt, Strange, Thygesen, Vegge, Vilhelmsen,
  Walter, Zeng, and Jacobsen]{larsen2017ase}
Ask Hjorth~Larsen, Jens J{\o}rgen~Mortensen, Jakob Blomqvist, Ivano~E Castelli,
  Rune Christensen, Marcin Du{\l}ak, Jesper Friis, Michael~N Groves, Bj{\o}rk
  Hammer, Cory Hargus, Eric~D Hermes, Paul~C Jennings, Peter Bjerre~Jensen,
  James Kermode, John~R Kitchin, Esben Leonhard~Kolsbjerg, Joseph Kubal,
  Kristen Kaasbjerg, Steen Lysgaard, J{\'o}n Bergmann~Maronsson, Tristan
  Maxson, Thomas Olsen, Lars Pastewka, Andrew Peterson, Carsten Rostgaard,
  Jakob Schi{\o}tz, Ole Sch{\"u}tt, Mikkel Strange, Kristian~S Thygesen, Tejs
  Vegge, Lasse Vilhelmsen, Michael Walter, Zhenhua Zeng, and Karsten~W
  Jacobsen.
\newblock The atomic simulation environment---a {Python} library for working
  with atoms.
\newblock \emph{Journal of Physics: Condensed Matter}, 29\penalty0
  (27):\penalty0 273002, 2017.
\newblock \doi{10.1088/1361-648x/aa680e}.

\bibitem[Kumar et~al.(1992)Kumar, Rosenberg, Bouzida, Swendsen, and
  Kollman]{kumar1992wham}
Shankar Kumar, John~M. Rosenberg, Djamal Bouzida, Robert~H. Swendsen, and
  Peter~A. Kollman.
\newblock The weighted histogram analysis method for free-energy calculations
  on biomolecules. {I}. the method.
\newblock \emph{Journal of Computational Chemistry}, 13\penalty0 (8):\penalty0
  1011--1021, 1992.
\newblock \doi{10.1002/jcc.540130812}.

\bibitem[Torrie and Valleau(1977)]{torrie1977}
G.M. Torrie and J.P. Valleau.
\newblock Nonphysical sampling distributions in {Monte} {Carlo} free-energy
  estimation: Umbrella sampling.
\newblock \emph{Journal of Computational Physics}, 23\penalty0 (2):\penalty0
  187--199, 1977.
\newblock \doi{10.1016/0021-9991(77)90121-8}.

\end{thebibliography}
